\documentclass[10pt,reqno]{amsart}
\usepackage[utf8]{inputenc}
\usepackage[T1]{fontenc}

\usepackage{enumerate}
\usepackage{mhequ,wasysym,stmaryrd}
\usepackage{tikz}
\usetikzlibrary{matrix}
\usepackage[all]{xy}
\usepackage{amssymb,url,color,booktabs,nccmath,amsmath,amsthm}

\usepackage{bm}
\usepackage[left=2.7cm,right=2.7cm,top=3.3cm,bottom=3.2cm]{geometry}
\usepackage{mathrsfs}
\usepackage{dsfont}
\usepackage[shortlabels]{enumitem}
\usepackage{float}
\usepackage{longtable}
\usepackage{xcolor}
\usepackage[colorlinks=true,linkcolor=cyan,citecolor=purple,filecolor=blue,urlcolor=cyan]{hyperref}
\usepackage{esint}
\usepackage{cite}
\usepackage{verbatim}
\usepackage{times}
\usepackage{mathtools}
\usepackage{tikz-cd}
\usepackage{caption}
\usepackage{nicematrix}
\usepackage{accents}
\allowdisplaybreaks

\definecolor{darkblue}{RGB}{0,0,139}
\definecolor{brown}{RGB}{150,75,0}

\numberwithin{equation}{section}

\newtheorem{theorem}{Theorem}[section]
\newtheorem{lemma}[theorem]{Lemma}
\newtheorem{proposition}[theorem]{Proposition}
\newtheorem{remark}[theorem]{Remark}

\newtheorem{corollary}[theorem]{Corollary}
\newtheorem{assumption}{Assumption}

\theoremstyle{definition}

\newcommand{\Rnum}[1]{\uppercase\expandafter{\romannumeral #1\relax}}

\newcommand{\norms}[1]{{\left\vert\kern-0.25ex\left\vert\kern-0.25ex\left\vert #1
		\right\vert\kern-0.25ex\right\vert\kern-0.25ex\right\vert}}

\newcommand{\normord}[1]{\mathopen{:}#1\mathclose{:}}
\newcommand{\supp}{\operatorname{supp}}

\def\N{{\mathbb{N}}}

\def\tr{{\mathrm{Tr}}}
\def\eps{{\varepsilon}}
\def\gF{{\mathfrak{F}}}
\def\gS{{\mathfrak{S}}}
\def\cH{{\mathcal{H}}}
\def\dif{{\mathrm{d}}}
\def\cN{{\mathcal{N}}}
\def\cU{{\mathcal{U}}}
\def\bbZ{{\mathbb{Z}}}
\def\bbW{{\mathbb{W}}}

\def\bx{{\mathbf{x}}}
\def\by{{\mathbf{y}}}
\def\cW{{\mathcal{W}}}
\def\cM{{\mathcal{M}}}
\def\cR{{\mathcal{R}}}
\def\cX{{\mathcal{X}}}
\def\cK{{\mathcal{K}}}
\def\R{{\mathbb{R}}}
\def\bbM{{\mathbb{M}}}

\def\cJ{{	\mathcal J}}
\def\cZ{{\mathcal{Z}}}
\def\bbH{{\mathbb{H}}}

\def\ren{{\mathrm{ren}}}
\def\ts{{\mathrm{ts}}}
\newcommand{\gH}{\mathfrak{H}}
\newcommand{\la}{\lambda}
\newcommand{\lan}{\langle}
\newcommand{\ran}{\rangle}
\newcommand{\Pois}{\mathrm{Pois}}
\newcommand{\cC}{\mathcal C}
\AtBeginDocument{%
	\let\OriginalBibitem\bibitem
	\renewcommand{\bibitem}[2][]{\OriginalBibitem{#2}}%
}

\usepackage{etoolbox}

\makeatletter

\renewcommand{\l@section}{%
	\@tocline{1}{0.2em}{0pt}{}{\bfseries}}

\renewcommand{\l@subsection}{%
	\@tocline{2}{0pt}{1.5em}{2.5em}{\mdseries}}

\renewcommand{\tocsection}[3]{%
	\indentlabel{\@ifnotempty{#2}{\ignorespaces#1 #2\quad}}#3}

\renewcommand{\tocappendix}[3]{%
	\indentlabel{#1\@ifnotempty{#2}{ #2}\quad}#3}

\renewcommand{\@tocpagenum}[1]{\hss#1}

\patchcmd{\@tocline}
{\hfil}
{\ifnum#1=1\relax
	\hfill
	\else
	\hspace{0.5em}%
	\leaders\hbox{\normalfont\kern.3em.\kern.3em}\hfill
	\fi}
{}
{\PackageWarning{tocstyle}{Failed to update the contents style}}

\makeatother

\usepackage{anyfontsize}

\makeatother
\begin{document}
	
	\title[Focusing Hartree Gibbs measures from quantum Bose gases]{Focusing Hartree Gibbs Measures from Grand-Canonical Bose Gases in Two and Three Dimensions}
	\author{Lin L\"u}  
	\address[L. L\"u]{Department of Mathematics, LMU Munich, Theresienstrasse 39, 80333 Munich, Germany and School of Mathematics and Statistics, Beijing Institute of Technology, Beijing 100081, China}
	\email{lyu@math.lmu.de, linlv@bit.edu.cn}

	\begin{abstract} 
In this paper, we study the high-temperature limit of grand-canonical bosonic Gibbs states with attractive two-body interactions on the torus in dimensions two and three. We derive the focusing Hartree Gibbs measures by proving convergence of the relative partition function and all fixed-order reduced density matrices. This extends the two- and three-dimensional defocusing results of Lewin--Nam--Rougerie~(2021) and
Fr\"ohlich--Knowles--Schlein--Sohinger~(2022) to attractive interactions, and the one-dimensional focusing derivations of Rout--Sohinger~(2023, 2025) and the author, Nam, and R.~Zhu~(2026) to higher dimensions. The rescaled quantum particle number diverges in higher dimensions, so we use a
 renormalized particle-number cutoff and relate it to the classical Wick-mass cutoff. To carry out the variational proof, we establish uniform exponential moment bounds for the quantum focusing interaction. For the free-energy lower bound, we introduce a vanishing superquadratic stabilizer to control the classical focusing exponential outside the Wick-mass cutoff. For the upper bound, we use the coherent-state decomposition to construct a trial state with the full renormalized particle-number cutoff. This reduces the problem to comparing the expectations of the quantum and classical focusing weights on a common probability space with Gaussian and conditionally Poisson variables.

	\end{abstract}
	
	\subjclass[2020]{Primary 81V70; Secondary 35Q55, 35Q40.}
	\keywords{Many-body quantum Gibbs states, Focusing Gibbs measure, Variational methods, Classical-field limit}
	\maketitle
	\tableofcontents
	\section{Introduction}\label{sec:intro}
	\noindent\textbf{Focusing Hartree Gibbs measures.}
Nonlinear Gibbs measures describe the equilibrium statistics of classical fields. The rigorous construction of these measures began in constructive quantum field theory \cite{GJ87,Nel73,Nel74,Sim74}. In this paper, we consider the focusing case, where the interaction enters the exponent of the Gibbs weight with a positive sign. For $d=2,3$, we study the focusing Hartree Gibbs measure on the torus $\mathbb T^d$, formally given by
\begin{align}\label{intro:focusing:hartree}
	\dif\mu(u)	=\frac1{\mathscr Z}	\exp \Big(\frac12\iint_{\mathbb T^d\times\mathbb T^d} \normord{|u(x)|^2} 	w(x-y) \normord{|u(y)|^2}\, \dif x\dif y\Big)	g \big( \normord{\|u\|^2_{L^2}} \big) \, \dif\mu_0(u).
\end{align}
Here $w$ is an interaction kernel of positive type, $\mathscr Z$ is the normalization constant, and $\mu_0$ is the centered complex Gaussian measure with covariance $h^{-1}=(1-\Delta)^{-1}$. We formally write the Wick-ordered density relative to $\mu_0$ as $\normord{|u(x)|^2} = |u(x)|^2- \lan |u(x)|^2\ran_{\mu_0}$. The Wick-ordered mass is $\normord{\|u\|^2_{L^2}}  = \int_{\mathbb T^d} \normord{|u(x)|^2}\, \dif x$. We use a nonzero $g\in C^1_c(\R;[0,\infty) )$ supported in $[-K,K]$ for a finite $K>0$. We give rigorous definitions in Section~\ref{sec:setting:result}.

Lebowitz, Rose, and Speer \cite{LRS88} first studied one-dimensional focusing Gibbs measures with a mass cutoff and predicted a phase transition at a critical mass for the focusing $\Phi^6_1$	measure. Oh, Sosoe, and Tolomeo \cite{OST22} resolved the endpoint question by proving that the partition function is finite at the critical mass. In two dimensions, Brydges and Slade \cite{BS96} proved that the local focusing $\Phi^4_2$ measure is not normalizable even with Wick renormalization and a Wick-ordered mass cutoff; see also \cite{OST24} for a variational proof. For the Bessel interactions $\widehat{w}(k)=(1+|k|^2)^{-\beta/ 2 }$, Bourgain \cite{Bou97} proved that the focusing Hartree Gibbs measure is  normalizable for $\beta>0$ in dimension two and $\beta>2$ in dimension three, for every finite $K>0$.\footnote{Bourgain used a one-sided indicator cutoff on the Wick mass. In \eqref{intro:focusing:hartree}, we use a two-sided continuously differentiable cutoff for convenience in the derivation from quantum Gibbs states.} For the same Bessel kernels in three dimensions, Oh, Okamoto, and Tolomeo \cite{OOT24} showed non-normalizability for $1<\beta<2$. At the critical value $\beta=2$, they showed that the renormalized partition function is finite when the coefficient of the focusing Hartree interaction is sufficiently small and infinite when it is sufficiently large.

	\medskip
	\noindent\textbf{The quantum derivation problem.}
   We aim to derive the focusing Hartree measure \eqref{intro:focusing:hartree} from grand-canonical quantum Gibbs states in the high-temperature limit. For $n$ bosons on $\mathbb T^d$, we consider the Hamiltonian
	\begin{align}\label{intro:physical:hamiltonian}
		H_{\la,n}	=\sum_{j=1}^n(-\Delta_{x_j} + 1)
		-\la\sum_{1\leq i<j\leq n}w(x_i-x_j) -\nu_\la n+E_\la,
	\end{align}
	on the symmetric subspace $L^2_{\mathrm{sym}}((\mathbb T^d)^n)$ of
	$L^2((\mathbb T^d)^n)$. Here $\lambda>0$ is the two-body coupling constant, $\nu_\lambda$ is the chemical potential, and $E_\lambda$ is a constant energy shift. We assume that $w$ is real and even, with nonnegative, summable Fourier coefficients. To recover the Wick-ordered interaction in \eqref{intro:focusing:hartree}, we adjust $\nu_\la$ and $E_\la$ so that the sum of the two-body term and the counterterms in \eqref{intro:physical:hamiltonian} can be rewritten in renormalized density-square form (see Subsection~\ref{sec:quantum:model}).

	The minus sign before the two-body term in the Hamiltonian corresponds to an attractive interaction. This interaction can contribute a negative term of order $n^2$ to the energy, so the grand-canonical partition function may diverge. We introduce a renormalized particle-number cutoff to stabilize the ensemble. Let $\overline n_\tau$ be the mean particle number in the free grand-canonical Gibbs state at temperature $\tau>0$. As $\tau \to \infty$, $\overline n_\tau$ is of order $\tau \log \tau$ in dimension two and $\tau^{3/2}$ in dimension three (see \cite[Lemma B.1]{LNR21}) and the particle-number variance is of order $\tau^{2}$ (see \cite[Lemma 5.11]{LNR21}). We renormalize the particle number by subtracting the diverging mean $\overline n_\tau$. As $\tau \to \infty$, $(n-\overline n_\tau)/\tau$ converges in distribution to the Wick mass $\normord{\|u\|^2_{L^2}}$ of the Gaussian field (see Appendix~\ref{sec:appendix A}). We therefore use the cutoff $g ((n-\overline n_\tau) / \tau )$ with the same $g$ as in \eqref{intro:focusing:hartree}. This restricts the ensemble to sectors with $|n-\overline n_\tau|  \leq K \tau $.

	On the bosonic Fock space $\bigoplus_{n\geq0}L^2_{\mathrm{sym}}((\mathbb T^d)^n)$, we define the interacting grand-canonical Gibbs state at temperature $\tau>0$ by
	\begin{align}\label{intro:quantum:state}
		\Gamma^g_{\la,\tau}=\frac1{\cZ^g_{\la,\tau}}  \bigoplus_{n\geq0}
		e^{-H_{\la,n}/ \tau} g ((n-\overline n_\tau) / \tau ),
	\end{align}
	where $\cZ^g_{\la,\tau}$ is the partition function and $g ((n-\overline n_\tau) / \tau )$ is the renormalized particle-number cutoff. We rescale the field operators by $\tau^{-1/2}$, so their commutators vanish as $\tau \to \infty$. The quartic term in the Gibbs exponent then has coefficient $\la\tau$. We choose $\tau=\la^{-1}$ and take the semiclassical limit $\la\downarrow 0$ (see \cite[Section 1]{LNR21}). With this scaling, we write $\Gamma^g _\la=	\Gamma^g_{\la,\tau}$, $\cZ^g_\la = \cZ^g_{\la,\tau} $ and $\overline n_\tau = \overline n_{\la^{-1}}$. Let $ \cZ_0$ denote the free partition function. We then have
	\begin{align*}
		\cZ^g_\la =\sum_{n\geq0}\tr_{L^2_{\mathrm{sym}}((\mathbb T^d)^n)}		\big[e^{-\la H_{\la,n}} g (\la ( n-\overline n_{\la^{-1}})) \big], \qquad \cZ_0 =\sum_{n\geq0}\tr_{L^2_{\mathrm{sym}}((\mathbb T^d)^n)} \big[ 	e^{-\la H_{0,n}}  \big].
	\end{align*}
	Here $H_{0,n}:=\sum_{j=1}^n (-\Delta_{x_j}+1)$ is the free $n$-particle Hamiltonian. Both partition functions are finite for fixed $\lambda>0$. Our first result proves the convergence of the relative partition function,
	\begin{align}\label{intro:partition:limit}
		\frac{\cZ^g_\la}{\cZ_0}\longrightarrow \mathscr Z , 
		\qquad \la\downarrow0,
	\end{align}
where $ \mathscr Z$ is the partition function of the focusing Hartree measure in \eqref{intro:focusing:hartree}. We also prove the convergence of the reduced density matrices. For every fixed $r\geq1$, we have
	\begin{align}\label{intro:rdm:limit}
		\frac{\la^r}{\cZ^g_\la}	\sum_{n\geq r}  \frac{n!}{(n-r)!} \tr_{r+1\to n}
		\big[e^{-\la H_{\la,n}}	g(\la ( n-\overline n_{\la^{-1}})  )\big] \longrightarrow\int|u^{\otimes r}\ran\lan u^{\otimes r}|\dif\mu(u),
		\qquad    \text{in }\gS^2.
	\end{align}
	Here $\tr_{r+1\to n}$ traces out the last $n-r$ variables, and we interpret the classical integral as the spectral limit in \eqref{front:classical:correlations}. The Hilbert--Schmidt topology is natural since the free covariance $h^{-1}$ belongs to $ \gS^2 \setminus \gS^1$. The convergences \eqref{intro:partition:limit} and \eqref{intro:rdm:limit} show that classical fields describe the equilibrium correlations of quantum Bose gases at high temperature. We thus obtain the first derivation of focusing Gibbs measures from many-body quantum Gibbs states in dimensions two and three.

		\medskip
	\noindent\textbf{Main difficulties in 2D and 3D.} 
	The main obstacle in adapting the variational methods in \cite{LNR21, LNZ26} is that the focusing interaction contributes a nonnegative term $\bbW_\la $ to the quantum Gibbs exponent and the rescaled mean particle number diverges. We write $\cN$ for the number operator and $\lan \cdot  \ran_0 $ for the expectation in the free state. In one dimension, we use the cutoff $ \la  \cN  \leq K$ to obtain a uniform pointwise bound on $e^{\bbW_\la}$. In two and three dimensions, the renormalized particle-number cutoff imposes $| \la (\cN -\lan \cN \ran_0)| \leq K$. On its support, we have $ \la \cN  \geq \la \lan \cN \ran_0 -K  \to \infty$ as $\la \downarrow 0$. The pointwise estimate based on $\la \cN $ therefore loses uniformity. We need uniform exponential moment bounds for the focusing interaction.
	
	 For the free-energy lower bound, we need to compare the integrals of the focusing exponential weight against the free lower symbol and the projected cutoff Gaussian measure. However, the unbounded focusing weight may not be integrable against the free lower symbol (see Subsection~\ref{sec:outline:of:proof} below). If we use the tail argument as in \cite[Lemma 3.9]{LNZ26} to reduce the comparison to masses below a threshold $R$, we need $R>\la \lan \cN \ran_0 +K $. For such a threshold, the pointwise bound $e^{CR^2} $ on the focusing weight grows faster than any power of $\la^{-1}$. We cannot control the weighted error using only a polynomial bound on the $L^1$ distance between the two measures.
	 
	 For the free-energy upper bound, the relative entropy estimate in \cite[Proposition 3.3]{LNZ26} requires comparing the full particle-number cutoff with the low-mode cutoff under the weight $e^{\bbW_{\la,P}}$, where $\bbW_{\la,P}$ is the quantum interaction on the low modes. In one dimension, the low-mode particle number $\cN_P$ satisfies $\la \cN_P \leq \la \cN \leq K$ on the support of the full cutoff. In two and three dimensions, the renormalized low- and high-mode particle-number fluctuations can cancel, so we may have $|\la (\cN_P -\lan \cN_P\ran_0)| >K\geq |\la (\cN-\lan \cN \ran_0)| $. On these sectors, only $g(\la (\cN-\lan \cN \ran_0)) $ can be nonzero. This cutoff alone does not bound $e^{\bbW_{\la,P}}$ uniformly, so the one-dimensional argument cannot eliminate the relative entropy comparison error.

	\medskip
\noindent\textbf{New ingredients of the proof.} 
To overcome these difficulties, we develop the following estimates and constructions.
\begin{itemize}[leftmargin=0.9em,labelsep=0.3em,
	topsep=1.5pt,partopsep=0pt]	
	\item 	For every finite $q>0$, we prove the following exponential moment bound
	\begin{align*}
		\sup_{0< \la \leq 1}	\lan g(\la (\cN -\lan \cN \ran_0))e^{q \bbW_\la } \ran_0<\infty .
	\end{align*}
	To obtain this bound, we first estimate the squared renormalized densities $| Y_\la(e_k) |^2$ in $\bbW_\la$, where $Y_\la(A)=\la \dif \Gamma(A) - \lan \la \dif  \Gamma(A)\ran_0 $. For a bounded nonnegative one-body operator $A$, we bound the exponential moments of the squared negative part of $Y_\la(A)$ uniformly. Our key observation is that the cutoff bound $|Y_\la(1)| \leq K$ can turn these one-sided fluctuation estimates into two-sided estimates (see \eqref{negative:part} below). We thus obtain the uniform bound $\lan g(\la (\cN -\lan \cN \ran_0))e^{q|Y_\la (e_k) |^2} \ran_0<\infty $. We sum over the Fourier modes and use Jensen's inequality to obtain the exponential moment bound for the full interaction. To estimate the reduced density matrices, we use the same one-sided fluctuation bounds in the Feynman--Kac representation to control the interacting kernels pointwise by the corresponding free kernels.

	\item  To make the focusing weight integrable against the free lower symbol, we introduce a superquadratic Wick-mass stabilizer in the classical exponent
	\begin{align*}
		\widetilde{\cW}_{P}(u)=\cW_P(u) -a_\la	\big| \normord{\|P u\|_{L^2}^2}\big|^\sigma,
	\end{align*}
	where $	\cW_P$ is the classical interaction on the low modes (see \eqref{front:classical:interaction} below), $\sigma>2$, and $a_\la \downarrow 0$. We choose $a_\la$ to vanish slowly enough that the second moment of $e^{\widetilde{\cW}_{P}}$ under the free lower symbol grows more slowly than any power of $\la^{-1}$ (see \eqref{integrability:lowersymbol} below). Combining this moment bound with the polynomially small $L^1$ distance between the free lower symbol and the projected cutoff Gaussian measure, we show that the difference between the stabilized integrals vanishes (see \eqref{strategy:lower-gaussian} below). To obtain the classical stabilizer $a_\la	| \normord{\|P u\|_{L^2}^2} |^\sigma$, we subtract a quantum stabilizer $\widetilde{a}_\la |\la(\cN- \lan \cN \ran_0)|^{\sigma}$ from the quantum Gibbs exponent, with $\widetilde{a}_\la  \downarrow 0$. After localizing the quantum stabilizer to the low modes, we use the lower symbol to compare it with the classical stabilizer. On the support of the renormalized cutoff, we have $\widetilde{a}_\la |\la(\cN- \lan \cN \ran_0)|^{\sigma}\leq \widetilde{a}_\la K^\sigma \to 0$ as $\la \downarrow 0$. Thus, the quantum stabilizer does not change the limiting relative free energy, and we obtain the lower bound for the original model.

	\item To prove the free-energy upper bound, we use the coherent-state decomposition of the free Gibbs state to construct a trial state. In this decomposition, we expand the coherent state into each particle-number sector and obtain a joint law $\mathbb{P}_{0,\la}$ with Gaussian and conditionally Poisson variables $(u,n)$. We then incorporate the full renormalized cutoff $g(\la (n - \langle \cN \rangle_0))$ into $\mathbb{P}_{0,\la}$ to obtain a probability measure $\mathbb{P}_{0,\la}^g$. Thus, the truncated free Gibbs state $\Gamma_0^g$ can be expressed as an integral of projectors onto product states against $\mathbb{P}_{0,\la}^g$ (see \eqref{Gamma0g:strategy} below). By changing the weights in this integral, we construct the trial state 
	\begin{align*}
\Gamma_\ts	=\frac{1}{\mathscr Z_\la^g }\int
|v_u^{\otimes n}\ran \lan v_u^{\otimes n}| e^{\lan v_u^{\otimes n},\bbW_{\la }v_u^{\otimes n}\rangle}	\dif\mathbb P_{0,\la}^g(u,\{n\}), \qquad v_u= \frac{u}{\|u\|_{L^2}} \quad (u\neq 0),
\end{align*}
where $\mathscr Z_\la^g$ is the normalization constant. Applying the second Berezin--Lieb inequality to the integral representations of $\Gamma_{\ts}$ and $\Gamma_0^g$, we obtain $\cH(\Gamma_\ts,\Gamma_0^g)\leq\cH_{\mathrm{cl}}(\mathbb Q_\la^g,\mathbb P_{0,\la}^g)$, where $ \mathbb Q_\la^g = \frac{1}{\mathscr Z_\la^g } e^{\lan v_u^{\otimes n},\bbW_{\la }v_u^{\otimes n}\rangle} 	\mathbb P_{0,\la}^g$. This gives the entropy bound without replacing the full cutoff by a low-mode cutoff. We compute the classical relative entropy explicitly and find that the interaction expectation cancels the interaction term in the variational functional (see \eqref{relative:entropy:strategy} below). We thus reduce the upper bound to comparing $\mathscr Z_\la^g$ with the classical partition function as expectations on the same probability space.

\end{itemize}

	\noindent\textbf{Relevant literature discussion.}
 The first derivation of nonlinear Gibbs measures from quantum Gibbs states for repulsive interactions was obtained in	\cite{LNR15}. Their proof is based on a variational argument and the quantum de Finetti theorem, and covers both local and nonlocal two-body interactions in one dimension. For repulsive interactions in 2D and 3D, where Wick renormalization is needed, Lewin, Nam, and Rougerie \cite{LNR21} and Fr\"ohlich, Knowles, Schlein, and Sohinger \cite{FKSS22} derived the corresponding Gibbs measures independently using different methods (see also \cite{FKSS17} for earlier results for regularized states and \cite{Soh22} for an extension of the method in \cite{FKSS17} to positive, unbounded interactions). The local defocusing $\Phi^4_2$ theory was first derived in \cite{FKSS25}; see also \cite{ JR26, NZZ25} for more singular interaction regimes and \cite{CKRTG26} for an extension to the inhomogeneous setting. The $P(\Phi)_2$ theory from quantum models was obtained in \cite{NYZ26}, and the Gibbs measure with fractional Bessel interaction in two dimensions was derived in \cite{NZZ26a}. The local $\Phi^4_3$ theory was derived by  Nam, R.~Zhu, and X.~Zhu \cite{NZZ25}, which requires renormalization beyond Wick ordering. Recently, Liang \cite{Lia26a, Lia26b} used the upper-symbol method to derive classical Hartree measures with repulsive two- and three-body interactions. The stability of the KMS condition for 1D defocusing Bose gases was also studied in \cite{AFPR26}. For the related dynamical problem, \cite{FKSS19} derived the time-dependent correlations of the one-dimensional nonlinear Schr\"odinger equation (NLS), and \cite{NZZ26b} obtained the corresponding limit for the renormalized Hartree NLS in 2D and 3D.

		For attractive interactions, Rout and Sohinger \cite{RS23,RS25} obtained the first derivations of focusing Gibbs measures. They derived focusing $\Phi^4_1$ and $\Phi^6_1$ measures from grand-canonical quantum systems with two- and three-body interactions. In the canonical ensemble, Dinh and Rougerie \cite{DR26} studied the one-dimensional Bose gas in a superharmonic trap, including attractive two-body
		interactions. They derived the limiting Gibbs measure conditioned on the $L^2$ mass. More recently, the author, Nam, and R.~Zhu \cite{LNZ26} derived the focusing $\Phi^6_1$ measure in the optimal mass regime; see also \cite{FR26} for a different proof. In \cite{LNZ26}, we provide an explicit convergence rate relating the temperature to the interaction range and establish the quantum phase transition at the same mass threshold. All these focusing derivations are one-dimensional.

	On the classical side, Bourgain \cite{Bou94,Bou96} used the invariance of Gibbs measures under the NLS flow to construct global solutions with rough random initial data. For further work in this direction, we refer to \cite{ARS26, BB14a,BB14b,BS25,BTT13,Den12, DNY21,DNY24,OT18,Tzv08, BDNY24,Bri22,Bri24,BT07,BT08a,BT08b,DNY22, OP16,OT20}.	For recent results on the construction and phase transitions of focusing Gibbs measures, see \cite{BSS26, DRTW23, FHT26, GLLOW25, GOTT25, OOT25,OST24, RSTW25,TW26}, which are based on the variational method of Barashkov and Gubinelli \cite{BG20}.

	\noindent\textbf{Organization of the paper.}
In Section~\ref{sec:setting:result}, we introduce the quantum and classical models, present our main results, and outline the proof strategy. In Section~\ref{sec:Key:estimates}, we prove the key quantum estimates, including exponential integrability of the interaction and high-momentum correlation bounds. We then establish the lower and upper bounds on the relative free energy in Sections~\ref{sec:lower bound} and~\ref{sec:upper:bound} separately. We prove partition-function convergence in Subsection~\ref{sec:5.1}, and establish convergence of the density matrices in Subsections~\ref{subsec:trial:rdm:convergence}--\ref{sec:density:matrix:convergence}. We collect auxiliary estimates in Appendix~\ref{app:auxilary}, treat the cutoff free state in Appendix~\ref{sec:appendix A}, and give the classical measure construction in Appendix~\ref{sec:appendix:B}.
	
	\section{Setting and main results}\label{sec:setting:result}
	We define the quantum and classical models and state the convergence
	results that relate them.
	
	\subsection{One-particle space and assumptions}\label{sec:one-particle}
	For $d\in\{2,3\}$, we equip the torus $\mathbb T^d=(\mathbb R/\mathbb Z)^d$ with the Lebesgue measure of total mass one. The \textit{one-particle space} is $\gH=L^2(\mathbb T^d;\mathbb C)$. The inner product $\lan \cdot, \cdot \ran $ on $\gH$ is linear in the second variable. We write $\tr$ for the trace on the Hilbert space under consideration. We define the \textit{one-body operator} $h=1-\Delta$, which is a positive, self-adjoint, densely defined operator on $\gH$.
	The spectral decomposition of $h$ is
	\begin{align*}
		h=\sum_{k\in \mathbb{Z}^d} \lambda_k  |e_k\rangle  \langle e_k|,
	\end{align*}
	where the eigenvalues $\lambda_k$ and the corresponding normalized eigenfunctions $e_k$ are 
	\begin{align*}
		\lambda_k=1+ 4\pi^2|k|^2, \qquad e_k(x)=e^{2\pi i k\cdot x}, \qquad k\in\mathbb Z^d.
	\end{align*}
	We also use $e_k$ for multiplication by this function. We write
	$\gS^p$ for the Schatten class of order $p$. Since
	$\tr(h^{-p})<\infty$ for $p>d/2$, we have $h^{-1}\in\gS^2$ and
	$h^{-1}\notin\gS^1$ in both dimensions. For $N\geq1$, define the
	spectral projection
	\begin{align}\label{def:spectral:projec}
		P_N=\sum_{|k|\leq N}|e_k\rangle\langle e_k|.
	\end{align}
	We often write $P=P_N$ and $Q=1-P$. For an integrable function $f$, our Fourier convention is
	$\widehat f(k)=\int_{\mathbb T^d}f(x)e^{-2\pi i k\cdot x}\dif x$.
	\begin{assumption}\label{assum:on:w}
		Let $w:\mathbb T^d\to\mathbb R$ be an even function satisfying
		\begin{align*}
			\widehat w(k)\geq0\quad\text{for all }k\in \bbZ^d,
			\qquad \sum_{k\in \bbZ^d}\widehat w(k)<\infty.
		\end{align*}
	\end{assumption}
	\noindent 
	Its Fourier coefficients are summable, so $w$ is bounded. We allow $w$ to change sign. In our proof, we use an $L^\infty$ bound on the first derivative of the cutoff to compare the full and low-mode particle-number cutoffs and pass from the quantum cutoff to the classical Wick-mass cutoff (see Lemma~\ref{lemma:L1:norm:lowersymbol/Gaussian}, \eqref{comparison:Llambdag-Lg} and Proposition~\ref{lemma:non-interacting}). Consequently,	we make the following assumption.
	\begin{assumption}\label{assum:cutoff}
		For any fixed $\cK>0$, let $g\in C_c^1(\mathbb R;[0,\infty))$ be nonzero and satisfy
		$\supp g\subset[-\cK,\cK]$.
	\end{assumption}
	\noindent
	Both $w$ and $g$ are independent of $\lambda$. We do not impose any smallness restriction on $\cK$ or on $\sum_k\widehat w(k)$. Our estimates hold uniformly in $\lambda$ and the spectral cutoff, with constants that may depend on $d,w,g,\cK$, and the correlation order.
	
	The \textit{bosonic $n$-particle space} $\gH^{\otimes_s n}$ is the
	symmetric subspace of $\gH^{\otimes n}$,
	\begin{align}\label{def:n-particle:space}
		\gH^{\otimes_s n}=\{u\in \gH^{\otimes n}: u(x_1,\dots ,x_n)=u(x_{\sigma(1)},\dots ,x_{\sigma(n)}), \,  \text{for a.e.} \, (x_1,\dots,x_n) \in (\mathbb{T}^d)^n, \, \forall \sigma \in S_n \},
	\end{align} 
	where $S_n$ is the permutation group on $\{1,\dots, n\}$.
	We use the following convention for the symmetric tensor product
	in $\gH^{\otimes_s n}$:
	\begin{align*}
		f_1 \otimes_s \cdots \otimes_s f_n:= \frac{1}{\sqrt{n!}} \sum_{\sigma \in S_n}   f_{\sigma(1)} \otimes \cdots \otimes f_{\sigma(n)} ,
	\end{align*}
	for $f_1,\dots,f_n \in \gH$. A bounded operator $\xi$ on $\gH^{\otimes_s n}$ can be identified with its distributional Schwartz kernel, denoted by $\xi(x_1,\dots,x_n; y_1,\dots,y_n)$; see, for example, \cite[Corollary V.4.4]{RS80}. If $\xi$ is Hilbert--Schmidt, its kernel belongs to $L^2((\mathbb T^d)^{2n})$ and is symmetric separately in $\bx=(x_1,\ldots,x_n)$ and $\by=(y_1,\ldots,y_n)$. It satisfies 
	\begin{align}\label{def:integral:kernel}
		(\xi f)(\bx)=\int_{(\mathbb T^d)^n}\xi(\bx;\by)f(\by)\,\dif\by,
		\qquad f\in\gH^{\otimes_s n}.
	\end{align}
	We denote by $\mathds{1}$ the identity operator on $\gH$. For a measurable set $A$, $\mathds{1}_A$ denotes its indicator function. We write $\mathbb N:=\{1,2,3,\dots\}$ and $\mathbb N_0:=\mathbb N\cup\{0\}$. We write $a \lesssim  b$ if $a\leq cb$ for some constant $c>0$. We denote by $C$ a generic positive constant whose value may change from line to line.

	\subsection{Gaussian field and focusing Hartree measure}\label{sec:classical:model}
	Consider the product probability space
	\begin{align*}
		\Omega=\mathbb C^{\mathbb Z^d},\qquad
		\nu=\bigotimes_{j\in\mathbb Z^d}\nu_j,\qquad
		\dif\nu_j(z)=\frac1\pi e^{-|z|^2}\dif z,
	\end{align*}
	where $\dif z$ denotes Lebesgue measure on
	$\mathbb C\simeq\mathbb R^2$. The coordinate mappings
	$g_j(\omega):=\omega(j)$, $j\in\mathbb Z^d$, are independent
	standard complex Gaussian random variables satisfying
	$\mathbb E_\nu|g_j|^2=1$. Define the random field
	\begin{align}\label{define:GFF}
		\phi(\omega)=\sum_{j\in \bbZ^d}	\frac{g_j(\omega)}{\sqrt{\la_j}}e_j .
	\end{align}
   The series converges in $L^2 (\Omega ; H^s(\mathbb T^d)) $ for every $s<1-d/2 $, since $\mathbb E_{\nu} [\|\phi\|^2_{H^s(\mathbb T^d)} ] = \sum_{j \in \bbZ^d} \la_j^{s-1}<\infty$. Its law $\mu_0 =\phi_\#\nu$ is a complex Gaussian measure on $H^s(\mathbb T^d)$ with covariance $h^{-1}$. We use $u$ for the field under $\mu_0$ and write
	$\alpha_j=\widehat u(j)$ for its Fourier coefficients, so that
	$\alpha_j \circ  \phi=\la_j^{-1/2}g_j$	$\nu$-almost surely. Set
	$\lan \cdot \ran_{\mu_0}=\mathbb E_{\mu_0}(\cdot)$ and $u_N=P_Nu$. Define the truncated Wick-ordered density and mass by 
	\begin{align*}
		\normord{|u_N(x)|^2} =|u_N(x)|^2-\lan|u_N(x)|^2\ran_{\mu_0},\qquad 
		\mathcal M_N(u):=	\normord{\|u_N\|_{L^2}^2}
		=\int_{\mathbb T^d}\normord{|u_N(x)|^2} \, \dif x.
	\end{align*}
	Since $\sum_{j \in \bbZ^d} \la_j^{-2}<\infty$, Gaussian moment estimates
	give the limit
	\begin{align}\label{front:wick:mass}
		\mathcal M(u):=	\normord{\|u\|_{L^2}^2} =\lim_{N\to\infty}
		\normord{\|u_N\|_{L^2}^2} 	\qquad\text{in }L^q(\mu_0)
	\end{align}
	for every $1\leq q<\infty$; see Appendix~\ref{sec:appendix:B}. The truncated Hartree interaction is
	\begin{align}\label{front:classical:interaction}
		\cW_N(u)=\frac12\iint_{\mathbb T^d\times \mathbb T^d}
		w(x-y)\normord{|u_N(x)|^2} \normord{|u_N(y)|^2} \, \dif x\dif y.
	\end{align}
	The nonnegativity of $\widehat w$ implies that $\cW_N\geq0$.
	Under Assumption~\ref{assum:on:w}, there exists a nonnegative
	random variable $\cW$ such that
	\begin{align*}
		\cW_N\longrightarrow\cW
		\qquad\text{in }L^q(\mu_0)
	\end{align*}
	for every $1\leq q<\infty$. Moreover, for every finite $q>0$,
	\begin{align*}
		\sup_{N\geq1}\int
		\mathds1_{\left\{
			|\cM_N(u) |
			\leq\cK
			\right\}}
		e^{q\cW_N(u)}\dif\mu_0(u)<\infty.
	\end{align*}
	These two properties allow us to construct the focusing Gibbs measure. For more singular Hartree interactions, convergence of the renormalized interaction and uniform integrability of the focusing densities were proved in \cite[Theorem~1.16 and Remark~1.17]{OOT24}. In Appendix~\ref{sec:appendix:B}, we give a shorter proof of these estimates under Assumption~\ref{assum:on:w}.
	As in Subsection~\ref{sec:one-particle}, let $g$ satisfy
	Assumption~\ref{assum:cutoff}. By continuity of $g$, the $L^q$ convergence of $\cW_N$ and
	$\mathcal M_N$ implies convergence in probability of
	the unnormalized densities $e^{\cW_N(u)}
	g(\cM_N(u) )$ to $e^{\cW(u)}
	g(\cM(u) )$. Since $g$ is bounded and supported in $[-\cK,\cK]$, the
	preceding exponential estimate, with any $q>1$, also gives
	uniform integrability of these densities. We then obtain the convergence:
	\begin{align*}
		\mathscr Z	:=\int e^{\cW(u)}		g\big(\cM(u) \big)\dif\mu_0(u)
		=\lim_{N\to\infty}		\int e^{\cW_N(u)} 		g \big(\cM_N(u)  \big)\dif\mu_0(u).
	\end{align*}
	By $\cW\geq0$ and \eqref{lower:bound:for:integral:g(Pu)}, we have $\mathscr Z>0$. We can define the focusing Gibbs measure
	\begin{align}\label{front:classical:measure}
		\dif\mu(u)	:=\mathscr Z^{-1}e^{\cW(u)}	g\big(\cM(u)\big) \dif \mu_0(u).
	\end{align}

	\subsection{Quantum model and reduced density matrices}\label{sec:quantum:model}
	The \textit{bosonic Fock space} is
	\begin{align*}
		\gF=\gF(\gH)=\bigoplus_{n=0}^{\infty}\gH^{\otimes_s n},
	\end{align*}
	where $\gH^{\otimes_s n}$ is the $n$-particle symmetric subspace defined in \eqref{def:n-particle:space}, with $\gH^{\otimes_s0}=\mathbb C$.
	For every bounded self-adjoint operator $A_n$ on $\gH^{\otimes_s n}$, the \textit{second quantization} of $A_n$ is defined by
	\begin{align*}
		\mathbb{A}_n=0\oplus \cdots \oplus 0 \oplus \bigoplus_{k=n}^\infty \bigg( \sum_{1 \leq i_1 < \dots< i_n \leq k} (A_n)_{i_1,\dots,i_n} \bigg) .
	\end{align*}
	For a one-body operator $A$ on $\gH$, its second quantization satisfies $\dif\Gamma(A)|_{\gH^{\otimes_s n}}=\sum_{j=1}^nA_j$.
	In particular, the \textit{number operator} and \textit{quantum free Hamiltonian} are
	\begin{align*}
		\cN=\dif\Gamma(\mathds{1}_{\gH}):= 0\oplus\bigoplus_{n=1}^\infty n\mathds{1}_{\gH^{\otimes_s n}} , \qquad  	\mathbb{H}_0=\dif \Gamma(h):= 0 \oplus \bigoplus_{n=1}^\infty   \bigg(\sum_{j=1}^n h_j\bigg).
	\end{align*}
	For inverse temperature $\lambda>0$, the free Gibbs state is defined by 
	\begin{align}\label{def:free:Gibbs:state}
		\Gamma_0:= \frac{1}{ \cZ_{0}}e^{-\la \mathbb{H}_{0}}, \qquad \cZ_{0}:= \tr_{\gF} \big( e^{-\la \mathbb{H}_0} \big).
	\end{align}
	The partition function is finite for any fixed $\la>0$.
	The dependence of $\Gamma_0$ and $\cZ_0$ on $\lambda$ is omitted
	from the notation. Let $\lan \cdot \ran_0=\tr(\cdot \,\Gamma_0)$
	denote free expectations. We have
	$\langle\dif\Gamma(e_k)\rangle_0=\delta_{k=0}\langle\cN\rangle_0$.
	Under Assumption~\ref{assum:on:w}, define the \textit{quantum renormalized interaction}
	\begin{align}\label{def:interactionWren}
		\bbW^{\ren}		:=\frac12\sum_{k\in\mathbb Z^d}\widehat w(k)
		\big|\dif\Gamma(e_k)-\langle\dif \Gamma(e_k)\rangle_0\big|^2.
	\end{align}
   On the $n$-particle sector, the series defines a nonnegative bounded operator. We can separate
	the two-body interaction and the counterterms as follows:
	\begin{align*}
		\bbW_n^{\ren}	=\sum_{1\leq i<j\leq n}w(x_i-x_j)
		+\Big( \frac12 \sum_{k \in \bbZ^d}  \widehat w(k)-\widehat w(0)\lan \cN\ran_0\Big)n
		+\frac{\widehat w(0)}2\lan\cN\ran_0^2.
	\end{align*}
	The counterterms in \eqref{intro:physical:hamiltonian} are therefore $\nu_\la = \la ( \frac12 \sum_{k \in \bbZ^d}  \widehat w(k)-\widehat w(0)\lan \cN\ran_0)$ and $E_\la = - \frac{\widehat w(0)}2\la  \lan \cN\ran_0^2$. The \textit{quantum interacting Hamiltonian} is
	\begin{align*}
		\bbH_\la:= \bbH_{\la,0} - \mathbb{W}_{\la}:= \la \mathbb{H}_{0} -\la^2 \bbW^{\ren}.
	\end{align*}
	To define the interacting state, we introduce a particle-number cutoff with the renormalized number operator
	\begin{align*}
		\cN^c=\cN-\lan \cN \ran_0, \qquad \lan \cN \ran_0=\tr_{\gF}(\cN \Gamma_0).
	\end{align*}
 The interacting Gibbs state and partition function are
	\begin{align}\label{def:interacting:gibbs_state}
		\Gamma_\la^g=\frac{1}{\cZ_\la^g} e^{-\bbH_\la}g(\la\cN^c), \qquad \cZ_\la^g=\tr_{\gF}\big[e^{-\bbH_\la}g(\la\cN^c)\big].
	\end{align}
	The cutoff commutes with both Hamiltonians and keeps only finitely many sectors for each fixed $\la$. By \eqref{lower:bound:for:tr(Gamma_0g(N))}, we have $	\cZ_\la^g >0 $ for all sufficiently small $\la>0$.
	
	A state $\Gamma$ commuting with $\cN$ has a block-diagonal
	decomposition $\Gamma=\bigoplus_{n\geq0}\Gamma_n$. We define the
	$r$-body \textit{reduced density matrix} of $\Gamma$ by the partial trace
	\begin{align}\label{def:density:matrix}
		\Gamma^{(r)}:=\sum_{n\geq r}\binom nr \tr_{r+1\to n}[\Gamma_n],
		\qquad r\geq1.
	\end{align}
 The binomial factor counts the choices of particles in each sector. We also have the following equivalent characterization of the density matrix. For every bounded self-adjoint operator $A_n$ on $\gH^{\otimes_s n}$,
	\begin{align}\label{characterization:second:quan}
		\tr\big[ A_n \Gamma^{(n)} \big] =	\tr\big[ \mathbb{A}_n \Gamma \big] ,
	\end{align}
	where $\mathbb{A}_n$ is the second quantization of $A_n$.
	\subsection{Main results}\label{sec:main:result}
Before presenting our main results, we need to define the classical correlation operator for the focusing Hartree Gibbs measure. Since $u \notin \gH$ for $\mu$-almost every $u$, we cannot directly define the average of rank-one operators $|u^{\otimes r}\rangle\langle u^{\otimes r}|$ on $\gH^{\otimes_s r}$. For each integer $r\geq1$, we define the classical correlation by spectral approximation in the Hilbert--Schmidt norm:
	\begin{align}\label{front:classical:correlations}
		\gamma_\mu^{(r)}		:=\lim_{L\to\infty}\int
		|(P_Lu)^{\otimes r}\ran \lan (P_Lu)^{\otimes r}|\dif\mu(u)
		\quad\text{in }\gS^2(\gH^{\otimes_s r}).
	\end{align}
	 In Proposition~\ref{prop:classical:density:S2:focusing}, we prove that this limit exists and the finite-mode integral equals $P_L^{\otimes r} \gamma_\mu^{(r)} P_L^{\otimes r}$. With the meaning specified by \eqref{front:classical:correlations}, we also use the notation
	$\gamma_\mu^{(r)}=\int|u^{\otimes r}\ran \lan u^{\otimes r}|\dif\mu(u)$.
	
	\begin{theorem}\label{main:thm}
		Let $d\in\{2,3\}$, and suppose that Assumptions~\ref{assum:on:w} and~\ref{assum:cutoff} hold. Let $\Gamma^g_\la$ be the interacting Gibbs state with cutoff $g$ defined in \eqref{def:interacting:gibbs_state}. Then, as $\lambda \to 0$,
		\begin{align}\label{convergence:partition:functions}
			\frac{\cZ_\lambda^g}{\cZ_0}
			\longrightarrow\mathscr Z
			=\int e^{\cW(u)}g\big(\normord{\|u\|_{L^2}^2}\big)\dif\mu_0(u).
		\end{align}
		Moreover, for every fixed integer $r\geq1$,
		\begin{align}\label{convergence:density:matrix}
			\bigg\|r!\la^r(\Gamma_\la^g)^{(r)}
			-\int|u^{\otimes r}\ran \lan u^{\otimes r}|\dif\mu(u) \bigg\|_{\gS^2(\gH^{\otimes_s r})}	\longrightarrow0.
		\end{align}
	\end{theorem}
	Theorem~\ref{main:thm} gives the first derivation of focusing Gibbs measures from many-body quantum Gibbs states in two and three dimensions. It 	extends the defocusing results in \cite{LNR21,FKSS22} to attractive interactions and the one-dimensional focusing results \cite{RS23,RS25,LNZ26} to higher dimensions. The interaction assumption is weaker than the weighted condition $\sum_{k\in\mathbb Z^d}(1+|k|^2)\widehat w(k)<\infty$ in the homogeneous result of \cite[Theorem~3.1]{LNR21}. The unweighted condition $\sum_k\widehat w(k)<\infty$ also appears in the defocusing quadratic case of \cite[Remark~3.1]{Lia26a}. 
	
	\begin{remark}
		 	Assumption~\ref{assum:on:w} includes Bessel interactions with $\widehat w(k)=(1+|k|^2)^{-\beta/2}$ for $\beta>d$ (in particular, the potential $w(x)$ is bounded uniformly in $x$). Classical focusing measures are also known	to exist for more singular kernels: Bourgain \cite{Bou97} constructed them for $\beta>0$ in dimension two and $\beta>2$ in dimension three. When $\beta\leq d$, the sum $\sum_k\widehat w(k)$ diverges. Writing the two-body interaction as a renormalized density square will introduce a divergent self-energy proportional to $(\sum_k\widehat w(k))\cN$, so we cannot directly use the formula \eqref{def:interactionWren}. The quantum derivation for these more singular kernels is beyond the scope of this paper. We refer to \cite{NZZ26a} for a derivation of the defocusing Gibbs measure in dimension two for Bessel interactions with $3/2<\beta\leq2$.
	\end{remark}

	\begin{remark}\label{rem:indicator:cutoff}
	The convergences	\eqref{convergence:partition:functions} and
		\eqref{convergence:density:matrix} also hold when the cutoff in the limiting focusing Gibbs measure is the indicator 	$\mathds1_{\{|\normord{\|u\|_{L^2}^2}|\leq\cK\}}$. As in \cite{LNZ26}, we only need to approximate $\mathds1_{[-\cK,\cK]}$ by smooth cutoffs $g_\alpha$ in the quantum model and choose $\alpha=\alpha(\la )\downarrow0$ sufficiently slowly as $\lambda\downarrow0$. Since the Hartree measure is normalizable for every finite $\cK>0$ and no cutoff threshold arises as in 1D, the distinction between smooth and indicator cutoffs is not essential for our purposes. We omit the	details of the approximation.
	\end{remark}

	The proof of Theorem~\ref{main:thm} also implies the  trace class convergence of the relative one-body density matrix.
	\begin{corollary}\label{cor:relative:trace}
		Under the assumptions of Theorem~\ref{main:thm}, $\gamma_\mu^{(1)}-h^{-1} \in \gS^1(\gH)$ and as $\la \to 0$,
		\begin{align}\label{convergence:relative:trace}
			\big\| \la \big((\Gamma_\la^g)^{(1)}-\Gamma_0^{(1)}\big) -\big(
			\gamma_\mu^{(1)}-h^{-1}\big) \big\|_{\gS^1(\gH)} 	\longrightarrow0.
		\end{align}
	\end{corollary}
	We take the trace in \eqref{convergence:relative:trace} to obtain $	\la (\tr[\cN\Gamma_\la^g] -\tr[\cN\Gamma_0] ) \to \int \normord{\|u\|_{L^2}^2  } \dif\mu (u)$.
	Although the rescaled mean particle numbers in the interacting and free states diverge, their difference tends to the classical limit. This indicates how the interaction and the	number cutoff change the mean particle number. For $r\geq2$, the difference $\la^r ((\Gamma_\la^g)^{(r)}-\Gamma_0^{(r)} ) $ may not remain bounded in trace class as $\la \to 0$; see \cite[Remark 11.6]{LNR21} for the defocusing case. Higher-order convergence requires Wick-ordered density matrices, as in \cite[Theorem~1.7]{FKSS22}, which we do not study here.
	
	The second corollary concerns the density-matrix kernels. With the
	convention in \eqref{def:integral:kernel}, write
	$(\Gamma_\lambda^g)^{(r)}(\bx;\by)$ and
	$\gamma_\mu^{(r)}(\bx;\by)$ for the quantum and classical kernels.
	The Hilbert--Schmidt convergence in \eqref{convergence:density:matrix}
	is equivalent to $L^2$ convergence of the rescaled kernels. We also have the following $L^q$ convergence.
	\begin{corollary}\label{cor:kernel:Lq}
		Under the assumptions of Theorem~\ref{main:thm}, the integral kernels satisfy, for every fixed integer $r\geq1$,
		\begin{align}\label{convergence:kernel:Lq}
			r!\lambda^r(\Gamma_\lambda^g)^{(r)}(\cdot;\cdot)
			\longrightarrow\gamma_\mu^{(r)}(\cdot;\cdot)
			\qquad\text{in }L^q\big((\mathbb T^d)^{2r}\big),
		\end{align}
		as $\lambda \to 0$, for every $1\leq q<\infty$ when $d=2$, and every $1\leq q<3$ when $d=3$.
	\end{corollary}
	These $L^q$ integrability ranges are already optimal at the one-body level. Near the diagonal, the Green kernel $h^{-1}(x,y)$ behaves like $\log(1/|x-y|)$ in dimension two and $|x-y|^{-1}$ in dimension three. By Corollary~\ref{cor:relative:trace} and translation invariance of $\gamma_\mu^{(1)}-h^{-1}$, we know that its kernel has absolutely summable Fourier coefficients and is continuous.
	Thus, $\gamma_\mu^{(1)}$ retains these singularities, and we cannot include the endpoints $q=\infty$ in dimension two and $q=3$ in dimension three. We refer to \cite[Theorem~1.3]{FKSS22} for a more detailed discussion of these optimal ranges.
	
	\begin{remark}
	Let $w^\eps$ be a smooth periodic approximation of the Dirac function, and choose the Wick renormalization and interaction counterterms to be consistent with the local model. In dimension two, \eqref{convergence:partition:functions} and the
		non-normalizability of the local focusing $\Phi^4_2$ measure
		\cite[Theorem~1.4]{OST24} suggest that the quantum
		relative partition functions diverge when $\eps=\eps(\la)$ tends to zero sufficiently slowly	as $\la\to0$ (see \cite[Theorem~2.8]{LNZ26} for a one-dimensional analogue). For the focusing quartic Gibbs measures considered in \cite[Theorem 1.1]{GOTT25}, the nonlinear coupling constant tends to zero. At weak coupling, the measures converge to the Gaussian measure, while at strong coupling the partition functions diverge. This motivates studying the joint high-temperature and short-range limit of attractive Bose gases with microscopic coupling constant $\kappa(\varepsilon)\to0$. The aim is to determine the critical scaling of $\kappa(\varepsilon)$ and characterize the quantum phase transition between weak and strong coupling. We plan to study this problem in subsequent work.
	\end{remark}

	\subsection{Strategy of the proof}\label{sec:outline:of:proof}
	We now outline the proof of Theorem~\ref{main:thm} and present the main ideas for overcoming the difficulties mentioned in Section~\ref{sec:intro}. In the variational proof, we use a free reference state with the same cutoff as the interacting state:
	\begin{align}\label{def:cutoff:free:Gibbs:state}
		\Gamma_0^g= \frac{e^{-\la \bbH_0}g(\lambda\cN^c)}{\cZ_0^g},
		\qquad \cZ_0^g=\tr_{\gF}\big[e^{-\lambda\bbH_0}g(\lambda\cN^c)\big].
	\end{align}
	The corresponding classical reference measure is
	\begin{align}\label{def:truncated:Gaussian:measure}
		\dif\mu_0^g(u)
		:=\frac{g(\normord{\|u\|_{L^2}^2})\dif\mu_0(u)}{\int g(\normord{\|v\|_{L^2}^2})\dif\mu_0(v)}.
	\end{align}
	Its denominator is strictly positive by Appendix~\ref{sec:appendix A}. Moreover, Proposition~\ref{lemma:non-interacting} gives $
	\frac{\cZ_0^g}{\cZ_0}\to \int g(\normord{\|u\|_{L^2}^2})\dif\mu_0(u)$ as $\la \to 0$.
	Thus \eqref{convergence:partition:functions} is equivalent to
	\begin{align*}
		-\log\frac{\cZ_\lambda^g}{\cZ_0^g}
		\longrightarrow-\log \bigg(\int e^{\cW(u)}\dif\mu_0^g(u) \bigg).
	\end{align*}
	We recall the relative entropies used in the Gibbs variational principle.
	For states $\Gamma$ and $\Gamma'$, the quantum relative entropy is
	\begin{align*}
		\cH(\Gamma,\Gamma')=
		\begin{cases}
			\tr\big[\Gamma(\log\Gamma-\log\Gamma')\big], & \supp \Gamma \subset \supp \Gamma',
			\\ +\infty , &\mathrm{otherwise}.
		\end{cases}
	\end{align*}	
	For two probability measures $\nu$ and $\nu'$, the classical relative entropy is
	\begin{align*}
		\cH_{\mathrm{cl}}(\nu,\nu')=
		\begin{cases}
			\int\log(\dif\nu/\dif\nu')\dif\nu , & \nu \ll \nu',
			\\ +\infty , &\mathrm{otherwise}.
		\end{cases}
	\end{align*}
	The quantum Gibbs variational principle \cite[(4.15)]{LNR21} gives
	\begin{align}\label{variational:principle:quantum}
		-\log\frac{\cZ_\lambda^g}{\cZ_0^g}
		=\inf_{\substack{\Gamma\geq0\\ \tr\Gamma=1} }
		\left\{\cH(\Gamma,\Gamma_0^g)-\tr(\bbW_\lambda\Gamma)\right\},
	\end{align}
	whose unique minimizer is $\Gamma_\lambda^g$. The classical counterpart \cite[(4.16)]{LNR21} reads
	\begin{align}\label{variational principle classical}
		-\log \bigg( \int e^{\cW(u)}\dif\mu_0^g(u)  \bigg)
		=\inf_{\substack{\nu \ll \mu_0^g\\\nu \text{ probability measure}}}
\bigg\{\cH_{\mathrm{cl}}(\nu,\mu_0^g)-\int\cW(u)\dif\nu(u)\bigg\},
	\end{align}
	with unique minimizer $\mu$. We split the main proof into four steps.

\noindent
\emph{Step 1: Exponential bounds and localization.}
	 The quantum uniform exponential integrability is a key bound used throughout the proof. In Proposition~\ref{Quantum:exp:inte}, we show that for every finite $q>0$,
	\begin{align}\label{overview:exponential:integrability}
		\sup_{0<\la\leq1}\tr \big[	\Gamma_0\mathds 1_{\{|\la \cN^c|\leq\cK\}}
		e^{q\bbW_\la}\big]<\infty.
	\end{align}
	To obtain this bound, we first estimate the square of the renormalized density in each Fourier mode. For a bounded one-body operator $A$, let $Y_\la(A)=\la(\dif\Gamma(A)-\lan \dif\Gamma(A)\ran_0)$. When $A\geq0$, we use the quasi-free trace identity and the spectral argument to bound $\lan e^{q |Y_\la (A)_-|^2 } \ran_0$ uniformly in $\la$. On the support of the renormalized cutoff $| \la \cN^c| \leq \cK$, we have, for $f_k \in \{ \cos (2\pi k \cdot x) , \sin (2\pi k \cdot x) \}$,
	\begin{align}\label{negative:part}
		 \pm Y_\la(f_k)= Y_\la(1) - Y_{\la}(1\mp f_k) \leq \cK + Y_{\la}(1\mp f_k)_{-} .
	\end{align}
	Since $0\leq 1\pm f_k \leq 2$, we can apply the above one-sided moment bound to these negative parts $Y_{\la}(1\mp f_k)_{-}$. This gives uniform exponential moments of the squared Fourier renormalized densities $\lan \mathds 1_{\{|\la \cN^c|\leq\cK\}} e^{q |Y_\la (f_k)|^2 } \ran_0 <\infty$. We then use Jensen's inequality and the summability of $\widehat w$ to obtain \eqref{overview:exponential:integrability}.
	By convexity of the log partition function and the Gibbs variational principle \eqref{variational:principle:quantum}, it follows from  \eqref{overview:exponential:integrability} that (see Proposition~\ref{Uni:rela:entr} below)
	\begin{align*}
		\tr\big(\bbW_\la\Gamma_\la^g\big)\leq C, \qquad \cH(\Gamma_\la^g,\Gamma_0)\leq C.
	\end{align*}
	To carry out the localization of the interaction in the lower-bound argument, we require second-order correlation estimates at high momenta.
	 In Proposition~\ref{prop:high-momentum}, we prove that for $P=P_N$ and $N=\la^{-1/8}$, 
	\begin{align}\label{overview:correlation}
		\sup_{k\in \bbZ^d} \tr \big[ |Y_\la(e_k-Pe_kP)|^2\Gamma_\la^g\big] 	\leq C|\log\la|^{-1/3}.
	\end{align}
	To obtain this estimate, we use the entropy inequality. For a bounded self-adjoint operator $A$ and $q>0$, we have
   \begin{align*}
q \tr \big[  \Gamma_\la^g  |Y_\la(A)|^2 \big]\leq    	\cH( \Gamma_\la^g ,\Gamma_0) +\log\tr \big[ \Gamma_0 e^{ q  \mathds{1}_{\{|\la \cN^c| \leq \cK\}}|Y_\la(A)|^2 }  \big] .
   \end{align*}
     We apply this inequality with $A=f-PfP$ for $f\in \{ \cos (2\pi k \cdot x) , \sin (2\pi k \cdot x) \}$. We then use the small free state variance $\lan |Y_\la(f-PfP)|^2 \ran_0$ to derive the bound \eqref{eq:high:exponential:smallness} below. With $q= C_1|\log\la|^{1/3} $ and $C_1$ small, we bound the exponential moment uniformly in $\la$.  We then obtain \eqref{overview:correlation} by the above relative entropy bound. Here the estimate is also uniform in $k\in \bbZ^d$. Hence, we only need the summability of $\widehat w(k)$ to eliminate the localization error. This provides a simplified proof compared with the correlation inequality arguments from \cite[Theorem~7.1]{LNR21} and \cite[Theorem~2]{DNN25}. 

	\noindent
	\emph{Step 2: Lower bound and stabilization.}
	For the lower bound, we localize the variational problem to $P\gH$. We use the first Berezin--Lieb	inequality to bound the quantum relative entropy from below by the classical relative entropy of the corresponding lower symbols. By \eqref{overview:correlation}, the interaction localization error tends to zero. We then arrive at a classical variational problem with the free lower symbol $\mu_{P,0}^\la$ as reference measure. However, using only $L^1$ closeness between $\mu_{P,0}^\la$ and $\mu^g_{0,P}$ cannot control the unbounded focusing weights. Indeed, the localized free state with cutoff has positive vacuum weight since all particles can occupy a single mode outside of $P\gH$. Its lower-symbol density is bounded from below by a positive multiple of $e^{-\|Pu\|_{L^2}^2/\la}$. If the quartic part of $\cW_P$ is nonzero, its growth dominates the Gaussian decay. As a result, $e^{\cW_P}$ is not integrable with respect to $\mu_{P,0}^\la$, even for fixed $\la>0$. To overcome this obstacle, we introduce the stabilized interaction:
	\begin{align}\label{subtract:classical}
		\widetilde{\cW}_{P}(u)=\cW_P(u) -a_\la	\big| \normord{\|P u\|_{L^2}^2}\big|^\sigma,
	\end{align}
	with a fixed exponent $\sigma>2$ and $a_\la \downarrow 0$.
	We use the mass-penalty estimate in the construction of the focusing Gibbs measure (see Proposition~\ref{pro:uniform:exponential} below) to obtain, for a sufficiently large fixed $A$,
	\begin{align}\label{integrability:lowersymbol}
		\int e^{2 \widetilde{\cW}_P}\dif \mu_{P,0}^\la \leq C e^{C_A a_\la^{-2/(\sigma-2)}} 	\int e^{2\cW_P-A|\normord{\|P u\|_{L^2}^2}|^2}\dif\mu_{0,P}\leq C e^{C_Aa_\la^{-2/(\sigma-2)}}.
	\end{align}
    Letting $a_\la $ decay slowly enough can ensure the second moment of the weight grows more slowly than any power of $\la^{-1}$. We then combine the Cauchy--Schwarz inequality with polynomial $L^1$-comparison in Lemma~\ref{lemma:L1:norm:lowersymbol/Gaussian} to obtain
    \begin{align}\label{strategy:lower-gaussian}
    		\int   e^{ \widetilde{\cW}_P  }  \dif \mu_{P,0}^\lambda 
    	&  \leq  	\int    e^{ \widetilde{\cW}_P} \dif   \mu^g_{0,P}+ 	\bigg[ \int    e^{ 2 \widetilde{\cW}_P  } | \dif   \mu_{P,0}^{\lambda}-  \dif   \mu^g_{0,P}|  \bigg]^{\frac12}  \|\mu_{P,0}^{\lambda}-   \mu^g_{0,P} \|_{L^1}^{\frac12} \leq  	\int    e^{ \cW_P} \dif   \mu^g_{0,P} +  \lambda^{\alpha} ,
    \end{align}
    for some $\alpha>0$.
    To obtain the stabilizer $a_\la	| \normord{\|P u\|_{L^2}^2} |^\sigma$ from the quantum side, we subtract $\widetilde{a}_\la |\la \cN^c|^\sigma$ from $-\bbH_\la$, with $\widetilde{a}_\la \downarrow 0$. We localize the quantum stabilizer to low modes and compare it with the classical stabilizer using the lower symbol (see \eqref{variational:principle:lower:bound1} below). Note that $\widetilde{a}_\la |\la \cN^c|^\sigma$ commutes with the Hamiltonian $\bbH_\la$ and is bounded by $\widetilde{a}_\la \cK^\sigma$ on the support of $g(\la \cN^c)$. Thus, it does not change the limiting relative free energy. We can remove the quantum stabilizer and obtain the free-energy lower bound in Proposition~\ref{prop:lower bound} below.

	\noindent
	\emph{Step 3: Upper bound and the trial state.}
	We expand the coherent states in the representation of the free Gibbs state into particle-number sectors. We then apply the full renormalized cutoff to express the truncated free Gibbs state $\Gamma_0^g$ as an integral of projectors onto product states,
	\begin{align}\label{Gamma0g:strategy}
		\Gamma_0^g		=\int_{\gH\times \N_0}	|v_u^{\otimes n}\ran \lan v_u^{\otimes n}|	\dif \mathbb P_{0,\la}^g(u,\{n\}),	\qquad v_u=\frac{u}{\|u\|_{L^2}}\quad(u\neq0).
	\end{align}
	Here each projector acts on $\gH^{\otimes_s n}$ and is extended by zero to the other sectors, and $ \mathbb P_{0,\la}^g = \frac{g(\la(n-\lan \cN\ran_0))  \mathbb P_{0,\lambda}}{\int g(\la(n-\lan \cN\ran_0))\dif  \mathbb P_{0,\lambda}}$ is a probability measure on $L^2(\mathbb T^d) \times \N_0$. Under the joint distribution $\mathbb{P}_{0,\la}$, $u$ represents a centered complex Gaussian field with covariance $\la(e^{\la h}-1)^{-1}$ and, given $u$, the particle number $n$ has a Poisson distribution with mean $\|u\|_{L^2}^2/\la$. For every fixed $\la>0$, $\tr[\la(e^{\la h}-1)^{-1}]<\infty$. As	$\la\to0$,	$\|\la (e^{\la h}-1)^{-1} - h^{-1}\|_{\gS^2} \to 0$. The mass and Hartree interaction of the regularized field are well-defined on $\gH$.	We adjust the mixing measure $\mathbb P_{0,\la}^g$ by the exponential of the product-state interaction expectation. Let $\bbW_{\la,n}$ be the restriction of $\bbW_\la$ to $\gH^{\otimes_s n}$ and define
	\begin{align*} 
		\dif\mathbb Q_\la^g(u,\{n\})=\frac{1}{\mathscr Z_\la^g} e^{\lan v_u^{\otimes n},\bbW_{\la ,n}v_u^{\otimes n}\rangle} \dif \mathbb P_{0,\la }^g(u,\{n\}). 
	\end{align*}
Here $\mathscr Z_\la^g$ is the normalization constant. We keep the same product states as in $\Gamma_0^g$ and use this measure to construct the trial state:
	\begin{align*}
		\Gamma_\ts	&=\int_{\gH\times\mathbb N_0}
		|v_u^{\otimes n}\ran \lan v_u^{\otimes n}|	\dif\mathbb Q_\la^g(u,\{n\}).
	\end{align*}
	The second Berezin--Lieb inequality in	Lemma~\ref{lemma:upper-symbol:relative-entropy} then implies
	\begin{align*}
		\cH(\Gamma_{\mathrm{ts}},\Gamma_0^g)\leq\cH_{\mathrm{cl}}(\mathbb Q_\lambda^g,\mathbb P_{0,\la}^g)=-\log\mathscr Z_\la^g	 +\int_{\gH\times\mathbb N_0}
		\langle v_u^{\otimes n},\bbW_{\lambda,n}v_u^{\otimes n}\rangle
		\dif\mathbb Q_\lambda^g(u,\{n\}) =-\log\mathscr Z_\lambda^g+\tr(\bbW_\lambda\Gamma_{\mathrm{ts}}).
	\end{align*}
	We insert the entropy bound into \eqref{variational:principle:quantum} and cancel the interaction term. This gives the upper bound without localizing the relative entropy,
	\begin{align}\label{relative:entropy:strategy}
		-\log\frac{\cZ_\la^g}{\cZ_0^g}\leq\cH(\Gamma_{\mathrm{ts}}, \Gamma_0^g)	-\tr(\bbW_\la \Gamma_\ts)
		\leq-\log\mathscr Z_\la^g.
	\end{align}
	We compare $\mathscr Z_\lambda^g$ with
	$\int e^{\cW(u)}\dif\mu_0^g(u)$ by a semiclassical analysis analogous to that in the proof of \cite[Proposition~3.3]{LNZ26}. We use the same Gaussian coordinates for the regularized and limiting fields, together with the conditional Poisson variable, to express both integrals as expectations on a common Gaussian--Poisson space. On the support of the full renormalized particle-number cutoff, we use Poisson estimates to compare the interaction expectation in the product states with the classical interaction of the regularized Gaussian field (see Lemma~\ref{WlaUla-WUla}). We then remove the Gaussian regularization and control the cutoff error using the Poisson fluctuation and the difference between the regularized and limiting Wick masses. The uniform exponential bounds \eqref{overview:exponential:integrability} and \eqref{uniform:cutoff:bound} give convergence of the weighted integrals, which proves Proposition~\ref{prop:upper:bound}. Together with Proposition~\ref{prop:lower bound}, we obtain
	the partition-function convergence \eqref{convergence:partition:functions}.
	
	\noindent
	\emph{Step 4: Convergence of correlations.}
Since $\tr(h^{-2})<\infty$, independent Gaussian fields have well-defined Hilbert--Schmidt  pairings even if they do not belong to $\gH$. For the $r$-body density matrix of the trial state, a factorial Poisson identity shifts the particle number in the weight by $r$. We extend the Gaussian--Poisson estimates from the upper bound argument to prove convergence and uniform integrability of the shifted weights. We compute Hilbert--Schmidt pairings using two independent copies of the Gaussian--Poisson variables to show that the rescaled trial-state density matrices are Cauchy. We identify their limit by finite Fourier projections. Thus, Proposition~\ref{prop:trial:rdm:S2} gives, for every fixed $r\geq1$ and all sufficiently small $\la$,
	\begin{align*}
	\| 	r! \la^r \Gamma_\ts^{(r)} -\gamma_\mu^{(r)} \|_{\gS^2} \longrightarrow 0,	\qquad 	\|\la^r\Gamma_\ts^{(r)}\|_{\gS^2}\leq C_r .
	\end{align*}
   From the free-energy bounds, it  follows that
	$\cH(\Gamma_\ts,\Gamma_\la^g)\to0$. Pinsker's inequality then implies $\|\Gamma_\ts - \Gamma_\la^g\|_{\gS^1}\to 0$. For the interacting state, we use Feynman--Kac representations of the partition functions and reduced density matrices. We fix the open paths and average the cutoff focusing weight over the free loops. For a nonnegative one-body observable, particles on the open paths can only reduce the negative part of its renormalized fluctuation. On the cutoff support, we apply \eqref{negative:part} to each sine and cosine mode $f$ on the loops and open paths. Combining these two facts, we bound the exponential moments of $|Y_\la(f)|^2$ using just those of $|Y_\la(1\pm f)_-|^2$ on the closed loops (see \eqref{eq:loop:buffer:single:mode}). The free state moment bounds from Step~1 and Jensen's inequality then control the loop expectation of the focusing weight uniformly in the open paths. This replaces the interaction monotonicity used in \cite[Appendix~D.3]{Lia26a} and gives the pointwise bound of Proposition~\ref{lemma:ginibre:domination},
	\begin{align*}
		0\leq(\Gamma_\la^g)^{(r)}(\bx;\by)
		\leq C_r\Gamma_0^{(r)}(\bx;\by).
	\end{align*}
	Hence, we have $\|\la^r(\Gamma_\la^g)^{(r)}\|_{\gS^2} \leq C_r  \|\la^r \Gamma_0^{(r)}\|_{\gS^2}\leq C $ at every fixed order. With these bounds and trace-norm convergence,
		\cite[Lemma~11.4]{LNR21} gives $	\| r! \la^r (\Gamma_\la^g)^{(r)} -r! \la^r \Gamma_\ts^{(r)} \|_{\gS^2} \to 0$. We then obtain \eqref{convergence:density:matrix}.

	\section{Key estimates for quantum models}\label{sec:Key:estimates}
	In this section, we establish the quantum estimates required throughout the proof. In Subsection~\ref{sec:Key:estimates1}, we derive quantum exponential integrability. We use this bound to control the first moment of the renormalized interaction and the relative entropy uniformly in $\la$. In Subsection~\ref{sec:correlation:ineq}, we prove that the high-momentum second moments tend to zero as $\la \to 0$, uniformly in the Fourier mode.
	Our proof combines the free state exponential bound with the entropy inequality. This gives an alternative to the second-order correlation inequalities in \cite[Theorem~7.1]{LNR21} and \cite[Theorem~2]{DNN25} and simplifies the argument.

\subsection{Uniform quantum exponential integrability and relative entropy bounds}\label{sec:Key:estimates1}
Recall that the free state and its one-body density matrix are given by 
\begin{align*}
	\Gamma_0=\cZ_0^{-1}e^{-\la \dif\Gamma(h)},\qquad
	\gamma_0:=\Gamma_0^{(1)}=\frac{1}{e^{\la h}-1 }.
\end{align*}
Let $\langle \cdot \rangle_0$ denote the expectation against $\Gamma_0$. 
For a bounded one-body operator $A$, set the rescaled renormalized observable
\begin{align*}
	Y_\lambda(A):=\lambda\big(\dif\Gamma(A)-\langle\dif\Gamma(A)\rangle_0\big).
\end{align*}
For self-adjoint
$A$, the negative part is $Y_\lambda(A)_-=\max\{-Y_\lambda(A),0\}$. First, we control downward fluctuations in the non-negative one-body observables. Subsequently, the particle-number cutoff enables control of two-sided fluctuations.
\begin{proposition}\label{tail:positive:channel4}
Let $A$ be a bounded self-adjoint operator satisfying $0\leq A\leq a$ for some $a>0$. We have, uniformly in $0<\lambda\le1$, with constants $C,c>0$, independent of $\lambda$, $A$, and $a$:
\begin{equation}\label{tail:positive:channel1}
	 \log \tr \big[  e^{- \theta Y_\la(A)/ a} \Gamma_0 \big] \leq 
	 C \theta^{3/2}, \qquad \theta >0,
\end{equation}
and
\begin{equation}\label{tail:positive:channel}
	 \tr \big[ \Gamma_0 \mathds{1}_{\{ Y_\la(A)_- /a \geq r\}} \big] \leq e^{-cr^3}, \qquad r\geq 0.
\end{equation}
	In particular, for every finite $q>0$, we have uniformly in $0<\la \leq 1$,
	\begin{equation}\label{tail:positive:channel3}
		 \tr\big[ e^{q|Y_\la(A)_-|^2/a^2 } \Gamma_0 \big] \leq C_q <\infty.
	\end{equation}
\end{proposition}
\begin{proof}
For the Laplace transform \eqref{tail:positive:channel1}, we adapt the scalar reduction argument in \cite[(6.7)--(6.11)]{Lia26a} to any bounded positive one-body operator. The quasi-free trace identity \cite[Lemma~C.1]{Lia26a} gives
	\begin{align*}
		\log \tr \big[ e^{-\theta Y_{\la}(A)/a} 	\Gamma_{0}   \big] =\frac{ \la \theta}{a} \tr \big[\dif \Gamma(A) \Gamma_{0} \big]  -  \tr \log  \Big[ 1+ \gamma_{0}^{1/2}  (1- e^{-\la \theta  A /a})  \gamma_{0}^{1/2} \Big]  .
	\end{align*}
	Since $1- e^{-\la \theta x} \geq (1- e^{-\la \theta } )x$ for any $ x \in [0,1]$ and $0\leq A/a \leq 1$, we have
	\begin{align*}
		\gamma_{0}^{1/2}  (1- e^{-\la \theta  A /a})  \gamma_{0}^{1/2} \geq 	  (1- e^{-\la \theta })  \gamma_{0}^{1/2} \frac{A}{a} 	  \gamma_{0}^{1/2}.
	\end{align*}
	Operator monotonicity of $x \mapsto \log (1+x)$ therefore gives
	\begin{align*}
		\log \tr \big[ e^{-\theta Y_{\la}(A)/a} 	\Gamma_{0}   \big] &  \leq   \la \theta \tr \Big[ \gamma_{0}^{1/2}\frac{A}{a} \gamma_{0}^{1/2}   \Big] - \tr \log  \Big[ 1+ (1- e^{-\la \theta })  \gamma_{0}^{1/2} \frac{A}{a} 	  \gamma_{0}^{1/2} \Big] 
		\\ & = \sum_{j \geq 1} \big[ \la \theta \tilde{\gamma}_{0}(j) - \log \big(1+ (1-e^{-\la \theta}) \tilde{\gamma}_{0}(j) \big)\big],
	\end{align*}
	where $\{ \tilde{\gamma}_{0}(j) \}_{j\geq 1}$ are the eigenvalues of $\gamma_{0}^{1/2} \frac{A}{a} 	  \gamma_{0}^{1/2}$, counted with multiplicity and arranged in non-increasing order. Since $x \mapsto \la \theta x - \log (1+ (1-e^{-\la \theta}) x)$ is increasing on $x\geq 0$, the quadratic form inequality $ 0\leq \gamma_{0}^{1/2} \frac{A}{a} 	  \gamma_{0}^{1/2}  \leq   \gamma_{0}$
	and the min--max principle give
	\begin{align}\label{tail:positive:channel1:proof}
		\log \tr \Big[ e^{-\theta Y_{\la}(A)/a} 	\Gamma_{0}   \Big]  \leq  \sum_{j \geq 1} \big[ \la \theta \gamma_{0} (j) - \log \big(1+ (1-e^{-\la \theta}) \gamma_{0}(j) \big)\big],
	\end{align}
	where $\gamma_{0}(j)=(e^{\la h(j)}-1)^{-1}$ are the eigenvalues of $\gamma_{0}$ and $\{ h(j)\}_{j\geq 1}$ is the sequence of eigenvalues of $h$, again counted with multiplicity and arranged in non-decreasing order. The following scalar bound holds for every $x\geq0$:
	\begin{align*}
		\la \theta x - \log (1+ (1-e^{-\la \theta})x) \leq \min \Big\{ \la \theta x , \frac{(\la \theta)^2}{2} x(x+1) \Big\}.
	\end{align*}
	Using $(e^{x}-1)^{-1}\leq x^{-1}$ for $x>0$, we obtain
	\begin{align*}
		\la \theta \gamma_{0} (j) \leq \frac{  \theta}{h(j)} .
	\end{align*}
	Similarly, $x\leq 2\sinh (x/2)$ for $x\geq0$ gives
	\begin{align*}
		\frac{(\la \theta)^2}{2}  \gamma_{0} (j)(1+\gamma_{0} (j))  =\frac{\theta^2}{2h(j)^2} \Big( \frac{\la h(j)}{2  \sinh(\la h(j)/2)}\Big)^2 \leq  \frac{\theta^2}{2h(j)^2} .
	\end{align*}
	Substituting these two bounds into \eqref{tail:positive:channel1:proof} and using the lattice-sum estimate \eqref{lattice:sum}, we obtain for any $\theta>0$,
	\begin{align*}
		\log 	\tr \big[ e^{-\theta Y_{\la}(A)/a} 	\Gamma_{0}   \big]   \leq \sum_{j \geq 1}  \min \Big\{ \frac{ \theta }{h(j)} ,  \frac{\theta^2}{h(j)^2} \Big\} = \sum_{j \in \bbZ^d}  \min \Big\{ \frac{ \theta }{\la_j} ,  \frac{  \theta^2}{\la_j^2} \Big\}  \leq C\theta^{3/2}.
	\end{align*}
	To derive the exponential moment bound, we use the integral formula $e^{qy^2} =1+\int_0^\infty 2qr e^{qr^2} \mathds 1_{\{r\leq y\}} \dif r$, valid for $y\geq0$, and functional calculus. It follows that
	\begin{align}\label{tail:positive:channel2}
		\tr\Big[ e^{q|Y_{\la}(A)_{-}|^2/a^2} 	\Gamma_{0} \Big] & =1 + \int_0^\infty 2qr e^{qr^2}	\tr \big[\mathds 1_{\{ Y_{\la}(A)_{-}/a\geq r\}}\Gamma_{0} \big] \dif r.
	\end{align}
	For $r>0$ and $\theta>0$, the spectral calculus gives
	\begin{align*}
		\mathds 1_{\{Y_{\la}(A)_{-}/a\geq r\}} =	\mathds 1_{\{Y_{\la}(A)/a\leq - r\}}\leq e^{-\theta r} e^{-\theta Y_{\la}(A)/a}.
	\end{align*}
	Then, it follows from \eqref{tail:positive:channel1} that
	\begin{align*}
		\tr \big[	\mathds 1_{\{Y_{\la}(A)_{-}/a\geq r\}}\Gamma_{0} \big] \leq e^{-\theta r}  	\tr\big[ e^{-\theta Y_{\la}(A)/a} 	\Gamma_{0} \big] \leq e^{ -\theta r + C\theta^{3/2}  } .
	\end{align*}
	Choosing $\theta=\big(\frac{2r}{3C}\big)^2$, we obtain for $r>0$
	\begin{align*}
		\tr \big[	\mathds 1_{\{(Y_{\la}(A))_{-}/a\geq r\}}\Gamma_{0} \big] \leq e^{-\frac{4r^3}{27C^2}}.
	\end{align*}
	When $r=0$, it also holds since both sides equal one. This proves \eqref{tail:positive:channel} with $c=4/(27C^2)$. We insert this cubic tail bound into	\eqref{tail:positive:channel2} to obtain
	\begin{align*}
		\tr\big[ e^{q|Y_{\la}(A)_{-}|^2/a^2} 	\Gamma_{0} \big] \leq  1 +2q  \int_0^\infty r e^{qr^2- \frac{4r^3}{27C^2}} \dif r<\infty ,
	\end{align*}
	uniformly in $0<\la \leq 1$. This proves \eqref{tail:positive:channel3}. 
\end{proof}
Next, we combine the upper bounds for each Fourier mode to estimate the full renormalized interaction $\bbW_\la$. This provides the quantum counterpart to the uniform integrability estimate in the classical focusing Gibbs measure.
\begin{proposition}\label{Quantum:exp:inte}
	For every finite $q>0$ and $\cK>0$, we have
	\begin{align*}
\sup_{0<\la \leq 1}	\tr \big[   e^{q\bbW_\la}  \Gamma_{0}  \mathds 1_{\{| \la \cN^c| \leq \cK\}}  \big] <\infty.
	\end{align*}
\end{proposition}
\begin{proof}
	We first consider a single Fourier mode. Set  $	c_k(x)=\cos(2\pi k \cdot x)$ and $ s_k(x)=\sin(2\pi k \cdot x)$. Since $	Y_{\la}(c_k)=\la \cN^c - 	Y_{\la}(1-c_k)$ and $	-Y_{\la}(c_k)=\la \cN^c - 	Y_{\la}(1+c_k)$,
	we have on the cutoff event $|\la \cN^c|\leq \cK$ that
	\begin{align*}
		|	Y_{\la}(c_k) | \leq \cK+Y_{\la}(1+c_k)_{-}+ Y_{\la}(1-c_k)_{-}.
	\end{align*}
	The observables $Y_\lambda(1+c_k)$ and $Y_\lambda(1-c_k)$ commute with each other and with the number cutoff. Schatten H\"older's inequality implies, for every finite $q>0$, uniformly in $0<\lambda\leq1$,
	\begin{align*}
		\tr \big[ \Gamma_{0}  \mathds 1_{\{|\la \cN^c| \leq \cK\}} e^{q |	Y_{\la}(c_k) |^2 } \big] 
		& \leq e^{3q\cK^2} 	\tr \big[ \Gamma_{0}  \mathds 1_{\{|\la \cN^c| \leq \cK\}} e^{3q |	Y_{\la}(1+c_k)_{-} |^2 } e^{3q |	Y_{\la}(1-c_k)_{-} |^2 } \big]
		\\ &\leq  e^{3q\cK^2}  	 \prod_{\epsilon\in\{\pm1\}}
		\Big( \tr\big[\Gamma_0 e^{6q|Y_\lambda(1+\epsilon c_k)_-|^2}\big]\Big)^{1/2} \leq C_{q,\cK} .
	\end{align*}
	In the last inequality, we bound both expectations uniformly by applying Proposition~\ref{tail:positive:channel4} to $1+c_k$ and	$1-c_k$ with $a=2$. The same argument applies to $s_k$. Using $e_k=c_k+is_k$, the complex
	linearity of $Y_\lambda$, and the commutativity of the multiplication
	operators, we obtain, for $k\in\mathbb Z^d$,
	\begin{align*}
		|Y_{\la}(e_k)|^2=(Y_{\la}(c_k)- i Y_{\la}(s_k))(Y_{\la}(c_k)+i Y_{\la}(s_k)) = |Y_{\la}(c_k)|^2+|Y_{\la}(s_k)|^2.
	\end{align*} 
	Applying Schatten H\"older's inequality once more gives, for every finite $q>0$, uniformly in $k\in\bbZ^d$ and $0<\lambda\leq1$,
	\begin{align}\label{expon:integr:k:mode}
		& \tr \big[ \Gamma_{0}  \mathds 1_{\{|\la \cN^c| \leq \cK\}} e^{q |	Y_{\la}(e_k) |^2 } \big]
		\\ &\qquad  \leq 	\Big(\tr \big[ \Gamma_{0}   \mathds 1_{\{|\la \cN^c| \leq \cK\}}  e^{2q |	Y_{\la}(c_k)|^2 } \big]\Big)^{1/2}  \Big(\tr \big[ \Gamma_{0}   \mathds 1_{\{|\la \cN^c| \leq \cK\}}  e^{2q |	Y_{\la}(s_k)|^2 } \big]\Big)^{1/2} \leq C_{q,\cK}. \nonumber 
	\end{align}
	We now turn to the full interaction $\bbW_\la$.
	On the $n$-particle space, we have $\bbW_{\la,n}=\frac12 \sum_{k\in \bbZ^d} \widehat{w}(k) |	Y_{\la}(e_k)_n |^2 $, which is understood as a multiplication operator:
	\begin{align*}
		Y_{\la}(e_k)_n =\la  \sum_{j=1}^n e_k(x_j) -\delta_{k=0}\langle \la \cN \rangle_0.
	\end{align*}
	 If $\sum_k\widehat w(k)= 0 $, then $\bbW_\lambda=0$ and the conclusion holds. We may assume $L_w:=\sum_k\widehat w(k)>0$ and
	 set $\iota(k)=L_w^{-1}\widehat w(k)$. Then $\iota$ is a probability measure on $\bbZ^d$.  For $(x_1,\dots,x_n)\in (\mathbb T^d)^n $, we apply Jensen's inequality to the convex function $t \mapsto e^t$ to obtain
	\begin{align*}
	e^{\frac{q}{2} \sum_{k\in \bbZ^d} \widehat{w}(k) |	Y_{\la}(e_k)_n |^2  }= e^{\frac{qL_w}{2}\int_{\mathbb Z^d} |	Y_{\la}(e_k)_n |^2 \dif \iota (k) }   \le\sum_{k \in \bbZ^d}\iota(k) e^{\frac{qL_w}{2} |	Y_{\la}(e_k)_n |^2}.
	\end{align*}
Observe that both sides are multiplication operators on the $n$-particle sector. The pointwise bound can be upgraded to the following operator inequality
	\begin{align*}
		e^{q\bbW_{\la,n}} \leq  \sum_{k\in \bbZ^d} \iota(k)  e^{\frac{qL_w}{2} |	Y_{\la}(e_k)_n |^2}.
	\end{align*}
 Since $\Gamma_0$ commutes with the number operator $\cN$, we write $\Gamma_{0,n}$ for the restriction of $\Gamma_0$ to the $n$-particle sector. We sum the traces over these sectors to obtain
	\begin{align*}
		\tr \big[  \Gamma_{0}  \mathds{1}_{\{|\la \cN^c| \leq \cK\}} e^{q\bbW_\la} \big] &=\sum_{n=0}^\infty	\tr \Big[ \Gamma_{0,n}  \mathds{1}_{\{|\la n - \langle \la \cN \rangle_0 | \leq \cK \}} e^{q\bbW_{\la,n}} \Big]  
		\\&\leq  \sum_{n=0}^\infty	\tr \bigg[ \Gamma_{0,n}  \mathds{1}_{\{|\la n - \langle \la \cN \rangle_0 | \leq \cK\}}  \sum_{k\in \bbZ^d} \iota(k)  e^{\frac{qL_w}{2} |	Y_{\la}(e_k)_n |^2} \bigg]  
		\\ & \leq  \sum_{k\in \bbZ^d} \iota(k)   \sum_{n=0}^\infty	\tr \Big[ \Gamma_{0,n}  \mathds{1}_{\{|\la n - \langle \la \cN \rangle_0 | \leq \cK \}}   e^{ \frac{qL_w}{2} |	Y_{\la}(e_k)_n |^2} \Big]
		\\ & =   \sum_{k\in \bbZ^d} \iota(k)    \tr \big[ \Gamma_{0}  \mathds{1}_{\{|\la \cN^c| \leq \cK\}} e^{\frac{qL_w}{2}  |	Y_{\la}(e_k) |^2 } \big] \leq C_{q,w,\cK}   \sum_{k\in \bbZ^d} \iota(k)  = C_{q,w,\cK}.
	\end{align*}
	In 	the third line, we interchanged the sums over $n$
	and $k$ since all terms are nonnegative.
	In the last line, we used \eqref{expon:integr:k:mode} to control each $k$-mode trace uniformly by $C_{q,w,\cK}$. Using $\sum_k\iota(k)=1$ proves the claim.
\end{proof}
In the next subsection, we will use the following bounds on the interaction moment and relative entropy to estimate second-order correlations.
\begin{proposition}\label{Uni:rela:entr}
	There exists a constant $C>0$ such that, for all sufficiently small $\la>0$,
	\begin{align}\label{Uniform interaction moment and relative entropy bound}
		\tr \big(\bbW_\la \Gamma_{\la}^g\big) \leq C ,\qquad  \cH(\Gamma_{\la}^g , \Gamma_0)\leq C.
	\end{align}
\end{proposition}
\begin{proof}
We use the convexity of the log-partition function to control the interaction moment. The relative entropy is then bounded by the variational principle. Define a Gibbs state and its log-partition function
	\begin{align*}
		\Gamma_{\la}^g(s):=  \frac{e^{-\la \bbH_0+ s\bbW_\la} g(\la \cN^c)}{\tr [e^{-\la  \bbH_0+ s\bbW_\la} g(\la \cN^c)]}, \quad \Phi(s) =\log \tr \big( e^{-\la \bbH_0+ s\bbW_\la} g(\la \cN^c) \big), \qquad s\geq 0.
	\end{align*}
Note $\Gamma_\la^g(1)=\Gamma_\la^g$ and
	$\Gamma_\la^g(0)=\Gamma_0^g$. Since $g(\lambda\cN^c)$ commutes with both $\dif\Gamma(h)$ and $\bbW_\la$, Duhamel's formula and cyclicity of the trace give
	\begin{align*}
		\Phi'(s) &=\tr  \big(\bbW_\la \Gamma_{\la}^g(s)\big) \geq 0,
		\\ \Phi''(s)&= \int_0^1   \tr \Big[ \big( \bbW_\la-\tr [ \bbW_\la \Gamma_{\la}^g(s) ] \big)  (\Gamma_{\la}^g(s))^{1-r}\big( \bbW_\la-\tr [  \bbW_\la \Gamma_{\la}^g(s) ] \big) (\Gamma_{\la}^g(s))^r \Big]  \dif r\geq 0.
	\end{align*}
	Thus, $\Phi$ is convex and increasing. The Golden--Thompson inequality (see, e.g., \cite[Section 8.1]{Sim79}) and Proposition~\ref{Quantum:exp:inte} give
	for fixed $\delta \in (0,1)$,
	\begin{align*}
		\Phi(1+\delta)-  \Phi(0) = \log \frac{\tr[ g(\la \cN^c) e^{-\la  \bbH_0+(1+\delta)\bbW_\la}] }{\tr[g(\la \cN^c) e^{-\la  \bbH_0}]}  \leq  \log \frac{\tr[ \Gamma_{0} g(\la \cN^c) e^{(1+\delta)\bbW_\la}] }{\tr[\Gamma_{0} g(\la \cN^c)]} \leq C.
	\end{align*}
	In the last inequality, \eqref{lower:bound:for:tr(Gamma_0g(N))} ensures that the cutoff normalization is bounded away from zero. Convexity and monotonicity of $\Phi$ now imply
	\begin{align*}
		\tr  \big(\bbW_\la \Gamma_{\la}^g\big)=		  \Phi'(1)\leq \frac{  \Phi(1+\delta)-  \Phi(1) }{\delta}\leq \frac{  \Phi(1+\delta)-  \Phi(0) }{\delta} \leq C.
	\end{align*}
	Applying the variational principle \eqref{variational:principle:quantum} and using the monotonicity of $\Phi$, we obtain
	\begin{align*}
		\cH(\Gamma_{\la}^g , \Gamma_{0}^g)= 	 \tr  \big(\bbW_\la \Gamma_{\la}^g\big) - \Phi(1)+ \Phi(0) \leq C.
	\end{align*}
	Finally, we express the relative entropy with respect to the free
	state without the cutoff. In the following identity, we take $\log g(\lambda\cN^c)$ only on the support of the cutoff. For all sufficiently small $\lambda>0$,
	\begin{align*}
		\cH(\Gamma_{\la}^g , \Gamma_{0}) & =	 \cH(\Gamma_{\la}^g , \Gamma_{0}^g)+\tr \big[ \Gamma_{\la}^g \log g(\la \cN^c) \big] - \log \tr \big[ \Gamma_{0} g(\la \cN^c) \big]
		\\ & \le C+\log\|g\|_{L^{\infty}}-\log\tr[\Gamma_0g(\lambda\cN^c)]\le C.
	\end{align*} 
	The last line follows from the boundedness of $g$ and \eqref{lower:bound:for:tr(Gamma_0g(N))}.		
\end{proof}

For the high-momentum estimate, we need a bound for both tails that
keeps track of the exponential parameter. The following lemma allows
this parameter to grow at the rate $|\log\lambda|^{\frac13}$ under
the number cutoff.

\begin{lemma}\label{cutoff:square:moment-growth}
	Let  $A$ be a self-adjoint one-body operator with $\|A\|\le2$.
	For every $\cK<\infty$, there exists a constant $C=C_{\cK}>0$ such that uniformly in $0<\lambda\le1$,
	\begin{align*}
		\tr \big[ \Gamma_0 	e^{q\mathds{1}_{\{|\la \cN^c| \leq \cK\}}|Y_\la(A)|^2 } \big] \leq e^{Cq^3}, \qquad q\geq 1.
	\end{align*}
\end{lemma}
\begin{proof}
Note that $Y_\lambda(2\pm A)=2\lambda\cN^c\pm Y_\lambda(A)$, and these
	observables commute with $\cN$. On $\{|\lambda\cN^c|\le\cK\}$,
	the event $Y_\lambda(A)>r$ implies $Y_\lambda(2-A)<2\cK-r$.
	Similarly, $Y_\lambda(A)<-r$ implies
	$Y_\lambda(2+A)<2\cK-r$. Since $0\le2\pm A\le4$, applying
	\eqref{tail:positive:channel} with $a=4$ gives, for $r\ge4\cK$,
	\begin{align*}
		\tr\big[\Gamma_0 \mathds{1}_{\{|\la \cN^c| \leq \cK\}}\mathds1_{\{|Y_\la(A)|>r\}} \big]& \leq 	\tr\big[\Gamma_0 \mathds1_{\{Y_\lambda(2-A) <2\cK -r \}}\big] +  \tr\big[\Gamma_0 \mathds1_{\{Y_\lambda(2+A) < 2\cK -r \}} \big] 
		\\ & \leq \tr\big[\Gamma_0 \mathds1_{\{Y_\lambda(2-A) /4 < -r/8 \}}\big] +  \tr\big[\Gamma_0 \mathds1_{\{Y_\lambda(2+A) /4 < -r/8 \}} \big] \leq 2 e^{-cr^3}.
	\end{align*}
	For $0\le r\le4\cK$, the trivial probability bound gives
	\begin{align*}
		\tr\big[\Gamma_0\mathds{1}_{\{|\la \cN^c| \leq  \cK\}}\mathds1_{\{|Y_\la(A)|>r\}} \big]\leq 1 \leq e^{c(4\cK)^3 -cr^3} \leq C_{\cK} e^{-cr^3}.
	\end{align*}
	After increasing $C_{\cK}$ if necessary, the two estimates combine into the uniform cubic tail bound
	\begin{align}\label{eq:cutoff:cubic:tail}
		\tr\big[\Gamma_0\mathds{1}_{\{|\la \cN^c|\leq \cK\}}\mathds1_{\{|Y_\la(A)|>r\}}\big]
		\le C_{\cK}e^{-cr^3}, \qquad r\geq 0.
	\end{align}
	Since $\mathds{1}_{\{|\la \cN^c| \leq \cK\}}$ commutes with $Y_\la(A)$, we have for any $q\geq 1$,
	\begin{align*}
		e^{q\mathds{1}_{\{|\la \cN^c| \leq \cK\}}|Y_\la(A)|^2 } =  \mathds{1}_{\{|\la \cN^c| \leq \cK\}}	e^{q|Y_\la(A)|^2 }  +\mathds{1}_{\{|\la \cN^c| > \cK\}}.
	\end{align*} 
	Then the tail-integral formula \eqref{tail:positive:channel2}, together with \eqref{eq:cutoff:cubic:tail}, yields for any $q\geq 1$,
	\begin{align*}
		\tr \big[ \Gamma_0 	e^{q \mathds{1}_{\{|\la \cN^c| \leq \cK\}}|Y_\la(A)|^2 } \big] & =1 + \int_0^\infty2qr e^{qr^2}
		\tr\big[\Gamma_0\mathds{1}_{\{|\la \cN^c| \leq \cK\}} \mathds1_{\{|Y_\la(A)|>r\}}\big] \dif r
		\\ & \leq  1 + 2qC_{\cK} \int_0^\infty r e^{qr^2-cr^3} \dif r\leq e^{Cq^3}.
	\end{align*}
	For the last inequality, we used $qr^2\le \frac c2 r^3+Cq^3$.
	The integral of $r e^{-cr^3/2}$ is finite. We absorb the factor in
	$q$ into $e^{Cq^3}$ by increasing $C$, since $q\ge1$.
\end{proof}

\subsection{Second-order correlation estimates for the quantum renormalized interaction}\label{sec:correlation:ineq}
We combine Lemma~\ref{cutoff:square:moment-growth} with the property that the variance is small at high momenta in the free state. We choose an exponential parameter of order $|\log\lambda|^{1/3}$, at which the free exponential moment remains bounded. By the entropy inequality, we obtain the second-moment bound of order $|\log\lambda|^{-1/3}$. The resulting estimate holds uniformly for all Fourier modes. Let $P=P_N$ be the spectral projection as in \eqref{def:spectral:projec}. We set $Q=\mathds{1}_{\gH}-P$, $e_k^-=Pe_kP$ and $e_k^+=e_k-e_k^-$.

\begin{proposition}\label{prop:high-momentum}
Let $N = \la^{-1/8}$. For all sufficiently small $\la > 0$, we have
	\begin{align}\label{control:high-momentum}
	\sup_{k \in \bbZ^d}	\la^2 \tr_{\gF(\gH)} \big(  | \dif \Gamma(e_k^+) -\lan  \dif \Gamma(e_k^+) \ran_0  |^2  	\Gamma^g_\la \big) \leq C| \log \la|^{-\frac13} .
	\end{align}
\end{proposition}

\begin{proof}
For any bounded operator $A$ and fixed $\la$, $q\mathds{1}_{\{|\la \cN^c|\le\cK\}}|Y_\la(A)|^2$ is bounded. Nonnegativity of relative entropy and the Golden--Thompson inequality imply that for a bounded self-adjoint operator $A$ and $q>0$,
	\begin{align}\label{eq:entropy:observable}
		0&\leq \cH \bigg( \Gamma_\la^g , \frac{e^{\log \Gamma_0+q\mathds{1}_{\{|\la \cN^c| \leq \cK\}}|Y_\la(A)|^2 }  }{\tr[ e^{\log \Gamma_0+q\mathds{1}_{\{|\la \cN^c| \leq \cK\}}|Y_\la(A)|^2 }  ]}\bigg)
		\\ &= \tr \big[  \Gamma_\la^g (\log  \Gamma_\la^g -\log  \Gamma_0) \big]-q \tr \big[  \Gamma_\la^g  \mathds{1}_{\{|\la \cN^c| \leq \cK\}}|Y_\la(A)|^2 \big]+\log\tr\big[e^{\log \Gamma_0+q\mathds{1}_{\{|\la \cN^c| \leq \cK\}}|Y_\la(A)|^2 }  \big] \nonumber
		\\ &\leq \cH( \Gamma_\la^g ,\Gamma_0) - q \tr \big[  \Gamma_\la^g  |Y_\la(A)|^2 \big]+\log\tr \big[ \Gamma_0 e^{q\mathds{1}_{\{|\la \cN^c| \leq \cK\}}|Y_\la(A)|^2 }  \big] .\nonumber 
	\end{align}
	In the last line, we used
	$\Gamma_\lambda^g\mathds{1}_{\{|\lambda\cN^c|\le\cK\}}=\Gamma_\lambda^g$
	to remove the cutoff from the expectation. We also applied the
	Golden--Thompson inequality to the exponential trace. We will choose
	$q=q_\lambda$ so that the last logarithmic term is bounded uniformly
	in $\lambda$ and $k$.
	
	We now let $A=f_k^+:=f_k-Pf_kP$, with $f_k\in\{c_k,s_k\}$. The variance of $Y_\la(f_k^+)$ in the free state tends to zero. Indeed, the canonical commutation relations and Wick's theorem (see, e.g., \cite[Lemma~5.11]{LNR21}) imply
	\begin{align*}
		\tr \big[ | Y_\la(f_k^+) |^2\Gamma_0 \big] & = \la^2 \tr \big[ |f_k^+|^2  \gamma_0 \big] +\la^2 \tr \big[ f_k^+ \gamma_0 f_k^+ \gamma_0 \big] \leq 4 \la^2 \tr[ \gamma_0]+ \la^2 \big\| \gamma_0^{\frac12}  f_k^+  \gamma_0^{\frac12}  \big\|_{\gS^2}^2
		\\ & \leq 4 \la \lan \la \cN \ran_0 + \big\| (\la h\gamma_0)^{\frac12} h^{-\frac12}  f_k^+ h^{-\frac12} (\la h\gamma_0)^{\frac12}  \big\|_{\gS^2}^2 \leq C\la^\frac12 + \big\|  h^{-\frac12}  f_k^+ h^{-\frac12}  \big\|_{\gS^2}^2.
	\end{align*}
	For the last inequality, we used \eqref{expected:particle:number} and the operator bound $\| \la h (e^{\la h}-1)^{-1}\|\leq 1$.
	It remains to control the Hilbert--Schmidt term uniformly in $k$. For the complex Fourier multiplication operator $e_k$, a direct computation in the Fourier basis gives
	\begin{align*}
		&\big\|h^{-\frac12}e_k^+h^{-\frac12}\big\|_{\gS^2}^2 =\sum_{j \in \bbZ^d}  	\big\|h^{-\frac12}(e_k-Pe_kP)h^{-\frac12}e_j\big\|_{L^2}^2
		\\&=\sum_{j \in \bbZ^d}  	\big\|(1- \mathds 1_{\{|j|\leq N,|j+k|\leq N\}}) \lambda_j^{-\frac12} \la_{j+k}^{-\frac12} e_{k+j}\big\|_{L^2}^2 =\sum_{\substack{j\in\bbZ^d \\ \max\{|j| , |j+k|\} >N }}
		\frac{1}{\lambda_j\lambda_{j+k}} \lesssim N^{-1} .\nonumber
	\end{align*}
	The $N^{-1}$ bound follows from the discrete convolution estimates \eqref{eq:classical-density-tail}--\eqref{eq:classical-density-tail1}.
	Since $f_k^+$ is a linear combination of $e_k^+$ and $e_{-k}^+$,
	the triangle inequality gives the same bound for the real and
	imaginary parts, uniformly in $k$. With $N=\lambda^{-1/8}$,
	we obtain
	\begin{align}\label{first:moment:perturbed:state}
		\tr \big[ | Y_\la(f_k^+) |^2\Gamma_0 \big] \le C(\lambda^{1/2}+N^{-1})\le C\lambda^{1/8}.
	\end{align}
	
	To combine Lemma~\ref{cutoff:square:moment-growth} with \eqref{first:moment:perturbed:state}, we apply the scalar inequality
$	e^{qx}-1\le\sqrt{qx}\,e^{qx} $ for $q,x\ge0$. Since $\mathds{1}_{\{|\la \cN^c|\le\cK\}}$ commutes with $Y_\la (f_k^+)$, we take $x=\mathds{1}_{\{|\la \cN^c|\le\cK\}} |Y_\la (f_k^+)  |^2 $ and combine functional calculus with the Cauchy--Schwarz inequality to obtain, for $q\ge1$,
	\begin{align}\label{eq:high:exponential:smallness}
		\tr\big[\Gamma_0 & \big(e^{q \mathds{1}_{\{|\la \cN^c| \leq \cK\}} |Y_\la(f_k^+)|^2 }  -1\big)\big]  \leq \sqrt{q} \tr \big[ \Gamma_0 |Y_\la(f_k^+)| e^{q \mathds{1}_{\{|\la \cN^c| \leq \cK\}} |Y_\la(f_k^+)|^2 } \big]
		\\ & \leq  \sqrt{q} \Big(	\tr \big[ | Y_\la(f_k^+) |^2\Gamma_0 \big]    \Big)^{\frac12 } \Big(	\tr \big[ \Gamma_0 e^{2 q \mathds{1}_{\{|\la \cN^c| \leq \cK\}} |Y_\la(f_k^+)|^2 }  \big]    \Big)^{\frac12 } \leq C   \sqrt{q}  \la^{\frac{1}{16}}  e^{Cq^3} . \nonumber
	\end{align}
	Choose $q_\lambda=C_1|\log\lambda|^{1/3}$, where $C_1>0$ is sufficiently small that $CC_1^3<1/32$. Then $q_\lambda\ge1$ for small $\lambda$, and the right-hand side of \eqref{eq:high:exponential:smallness} is bounded by $C|\log\lambda|^{1/6}\lambda^{1/32}$. This tends to zero uniformly in $k$, so that, for all sufficiently small $\lambda$,
	\begin{align*}
		\tr\big[\Gamma_0 e^{q_\la \mathds{1}_{\{|\la \cN^c| \leq \cK\}} |Y_\la(f_k^+)|^2 }  \big]  \leq 2.
	\end{align*}
Combining this bound with the relative entropy estimate \eqref{Uniform interaction moment and relative entropy bound},	we apply \eqref{eq:entropy:observable} with $A=f_k^+$ and $q=q_\lambda$ to obtain
	\begin{align*}
		\tr \big[  \Gamma_\la^g  |Y_\la(f_k^+)|^2 \big]  \leq C_2 |\log\lambda|^{- \frac13} .
	\end{align*}
	Using the operator inequality $	|Y_\la(e_k^+)|^2
	\le2|Y_\la(c_k-Pc_kP)|^2+2|Y_\la(s_k-Ps_kP)|^2$
then proves \eqref{control:high-momentum}.
\end{proof}

\begin{remark}\label{rmk:second:original}
		For all conclusions of the main theorem, we may also use the bound
	\begin{align}\label{eq:second:original}
		\la^2 \tr_{\gF(\gH)}\big(	|\dif\Gamma(e_k^+)-\lan\dif\Gamma(e_k^+)\ran_0 |^2		\Gamma_\la^g\big)	\leq \min\{ C_1\la^{1/16}(1+|k|^2) , C_2\},
	\end{align}
		for some constants $C_1,C_2$ independent of $\la$ and $k$. We obtained \eqref{eq:second:original} by adapting the second-order correlation inequality of \cite[Theorem~2]{DNN25} to the focusing setting and using the first-moment estimates for perturbed states and commutator estimates. Combining \eqref{eq:second:original} with dominated convergence, we find that	the interaction localization error (see \eqref{intreraction:W-WP1} below) tends to zero 
     	under the assumption $\sum_{k} \widehat w(k) <\infty$. It suffices to derive the main theorem, without a quantitative rate. The advantage of the estimate in \eqref{control:high-momentum} is that it is uniform in $k$ and would allow us to obtain the convergence rate as well. To keep the exposition concise, we do not track the rate explicitly in this paper.
\end{remark}

To localize the superquadratic particle-number stabilizer, we bound the third moment of the high-momentum part of the zero Fourier mode. Using \eqref{control:high-momentum} with interpolation, we can control the intermediate powers. The third moment needs only to remain bounded. It does not need to satisfy any decay rate conditions.
\begin{proposition}\label{prop:zero-mode:third-moment}
	Set $\cN_Q^c=\dif\Gamma(Q)-\langle\dif\Gamma(Q)\rangle_0$. Under the assumptions of Proposition~\ref{prop:high-momentum}, we have for all sufficiently small $\lambda>0$,
	\begin{align}\label{eq:zero-mode:third-moment}
		\tr\big[|\lambda\cN_Q^c|^3 \Gamma_\la^g  \big]\le C.
	\end{align}
\end{proposition}
\begin{proof}
	Since $Q$ is a spectral projection of $h$,
	the operators $\Gamma_0$, $|\lambda\cN_Q^c|^3$, and
	$\mathds{1}_{\{|\lambda\cN^c|\le\cK\}}$ commute. For each fixed
	$\lambda$, the cutoff observable
	$\mathds{1}_{\{|\lambda\cN^c|\le\cK\}}|\lambda\cN_Q^c|^3$ is
	bounded. Thus, nonnegativity of relative
	entropy gives for $\varepsilon>0$, 
	\begin{align*}
		0&\leq \cH \bigg( \Gamma_\la^g , \frac{\Gamma_0e^{\eps \mathds{1}_{\{|\la \cN^c| \leq \cK\}} |\lambda\cN_Q^c |^3}  }{\tr[\Gamma_0 e^{\eps \mathds{1}_{\{|\la \cN^c| \leq \cK\}} |\lambda\cN_Q^c |^3}   ]}\bigg)
		=\cH( \Gamma_\la^g ,\Gamma_0) - \eps \tr \big[  \Gamma_\la^g  |\lambda\cN_Q^c |^3 \big]+\log\tr \big[\Gamma_0 e^{\eps \mathds{1}_{\{|\la \cN^c| \leq \cK\}}|\lambda\cN_Q^c |^3 }  \big] .
	\end{align*}
	Here we used $\Gamma_\lambda^g\mathds{1}_{\{|\lambda\cN^c|\le\cK\}}=\Gamma_\lambda^g$. For $0<\varepsilon<c$, we apply the tail-integral formula and \eqref{eq:cutoff:cubic:tail} with $A=Q$ to deduce 
	\begin{align*}
		\tr\big[\Gamma_0e^{\eps \mathds{1}_{\{|\la \cN^c| \leq \cK\}} |\lambda\cN_Q^c |^3} \big]
		&=1+\int_0^\infty3\varepsilon r^2e^{\varepsilon r^3}
		\tr\big[\Gamma_0 \mathds{1}_{\{|\la \cN^c| \leq \cK\}} \mathds1_{\{|\lambda\cN_Q^c |>r\}}\big] \dif r\\
		&\le1+3C_{\cK}\varepsilon\int_0^\infty r^2e^{-(c-\varepsilon)r^3} \dif r	=1+\frac{C_{\cK}\varepsilon}{c-\varepsilon}\le C. 
	\end{align*}
	We fix $\varepsilon=c/2$ and insert this bound into the above entropy inequality. By \eqref{Uniform interaction moment and relative entropy bound}, we obtain $\varepsilon\tr[\Gamma_\lambda^g|\lambda\cN_Q^c|^3]\le C$. This proves \eqref{eq:zero-mode:third-moment}.
\end{proof}

The arguments in Propositions~\ref{prop:high-momentum} and~\ref{prop:zero-mode:third-moment} apply to any states supported within the set $\{|\lambda\cN^c|\leq\cK\}$ that have uniformly bounded relative entropy with respect to $\Gamma_0$. The constants remain uniform in both $\lambda$ and $k$.

\section{Free-energy lower bound}\label{sec:lower bound}
We prove a quantitative lower bound on the relative free energy.
We first localize the quantum state to the low modes and then use
its lower symbol. The estimate involves two classical quantities,
which we now define. For $N\geq1$, let $P=P_N$ be the spectral
projection in \eqref{def:spectral:projec}. Under
Assumption~\ref{assum:on:w}, the projected renormalized interaction is
\begin{align}\label{projected:interaction:WP}
	\cW_P (u)	:= \frac12 \iint_{\mathbb{T}^d \times \mathbb T^d}    w(x-y)  \, \normord{|Pu(x)|^2} \normord{|Pu(y)|^2} \, \dif x \dif y .
\end{align}
The corresponding projected Gaussian measure with Wick-mass cutoff $g$ is
\begin{align}\label{truncated Gaussian measure}
	\dif \mu^{g}_{0,P}(u):=\frac{1}{\int  g(\normord{ \|Pu\|_{L^2}^2})\dif  \mu_{0,P}(u) }g(\normord{ \|Pu\|_{L^2}^2}) \dif \mu_{0,P}(u).
\end{align} 
For all sufficiently large $N$, the denominator is strictly positive by \eqref{int:f(u)-f(Pu)} and \eqref{lower:bound:for:integral:g(Pu)}.
The main result of this section is the following lower bound.
\begin{proposition}\label{prop:lower bound}
	For $\lambda>0$, set $N=\lambda^{-1/8}$ and $P=P_N$. Let $\cZ_\lambda^g$ and $\cZ_0^g$ be the interacting and free partition functions defined in \eqref{def:interacting:gibbs_state} and \eqref{def:cutoff:free:Gibbs:state}, with the cutoff $g$ satisfying Assumption~\ref{assum:cutoff}. For all sufficiently small $\lambda>0$,
	\begin{align}\label{ineq:lower bound}
		-\log  \frac{\cZ^g_{\la}}{\cZ^g_{0}} \geq -\log \Big( \int e^{ \cW_P(u) } \dif \mu^g_{0,P} (u)\Big) -O(|\log\la |^{-1/64} ),
	\end{align}
	where $\cW_P$ and $\mu^g_{0,P}$ are defined in \eqref{projected:interaction:WP} and \eqref{truncated Gaussian measure}.
\end{proposition}

The main difficulty lies in comparing the integrals of the unbounded focusing weight with respect to the free lower symbol and the projected cutoff Gaussian measure. The quantum particle-number cutoff does not impose a classical Wick-mass cutoff on the lower symbol. Therefore, deriving only an $L^1$-bound on the difference between the measures is insufficient. To control the exponential weights over the entire low-mode space, we add a small superquadratic penalty term proportional to 
$|\normord{\|Pu\|_{L^2}^2}|^\sigma$.
The corresponding quantum penalty is
$|\lambda\cN^c|^\sigma$. More precisely, we define the stabilized Hamiltonian
\begin{align*}
	\widetilde{\bbH}_\la:= \bbH_\la +|\log \la|^{-\frac{1}{64}}  | \la \cN^c|^{\sigma} = \la\bbH_0 - \la^2 \bbW^\ren +  |\log \la|^{-\frac{1}{64}}  | \la \cN^c|^{\sigma}.
\end{align*}
We take $\sigma=\frac{33}{16}>2$ throughout the proof. With these choices, the stabilized weight has a second moment bounded by $e^{C | \log \la |^{1/2}}$. This ensures the polynomially small $L^1$ error still tends to zero after weighting. The stabilized Gibbs state and its partition function are
\begin{align}\label{def:stabilized:state}
	\widetilde{\Gamma}_{\la}^{g}:=\frac{1}{\widetilde{\cZ}^{g}_\la} e^{- \widetilde{\bbH}_\la} g( \la \cN^c ), \qquad \widetilde{\cZ}^{g}_\la
	:=\tr_{\gF(\gH)} \big( e^{- \widetilde{\bbH}_\la} g( \la \cN^c ) \big).
\end{align}
Since $[\bbH_\la,\cN]=0$ and $|\la\cN^c|\leq\cK$ on the support of $g(\lambda\cN^c)$, we have
\begin{align*}
	e^{-|\log \la|^{-1/64} \cK^\sigma} e^{-\bbH_\la} g(\la\cN^c)
	\leq e^{-\bbH_\la-|\log\la|^{-1/64}  |\la\cN^c|^\sigma}g(\la\cN^c)
	\leq e^{-\bbH_\la}g(\la\cN^c).
\end{align*}
Taking traces and then logarithms, we obtain
\begin{align}\label{eq:partition:stabilizer:comparison}
 -|\log \la |^{-1/64}  \cK^\sigma +\log \cZ_\la^g  \leq  \log \widetilde{\cZ}_\la^g \leq \log \cZ_\la ^g.
\end{align}
The stabilized and original relative free energies differ by at most
$O(|\log\lambda|^{-1/64})$. We only prove the lower bound
for $\widetilde\Gamma_\lambda^g$ and then remove the stabilizer using
\eqref{eq:partition:stabilizer:comparison}.

We first recall the localization and lower symbol in Subsection~\ref{subsec:fock}. The proof then has four steps. In Subsection~\ref{subsec:4.1}, we localize the variational free energy to the low modes and use the second-order correlation estimates to control high-momentum errors. In Subsection~\ref{subsec:4.2}, we compare the quantum localized interaction and stabilizer with their classical counterparts. In Subsection~\ref{subsec:4.3}, we prove a quantitative
$L^1$-comparison between the free lower symbol and the
cutoff Gaussian measure. Finally, in Subsection~\ref{subsec:4.4}, we combine this bound with exponential moment estimates to compare the integrals of
the focusing weight and complete the proof.

\subsection{Fock-space localization and lower-symbol estimates}\label{subsec:fock} 
We first recall the creation and annihilation operators. On the finite-particle subspace of $\gF$, write
$\Psi=(\Psi^{(n)})_{n\in\mathbb N_0}$.
For $f\in\gH$, they are defined by
\begin{align*}
	(a^\dagger(f)\Psi)^{(n)}(x_1,\dots,x_n)&=\frac{1}{\sqrt{n}} \sum_{i=1}^n f(x_i)  \Psi^{(n-1)}(x_1,\dots,x_{i-1},x_{i+1},\dots,x_n), \, n\geq 1 ,\quad 	(a^\dagger(f)\Psi)^{(0)} =0,
	\\(a(f)\Psi)^{(n)}(x_1,\dots,x_n)&=\sqrt{n+1} \int_{\mathbb T^d } \overline{f(x)}\Psi^{(n+1)}(x,x_1,\dots,x_n) \dif x ,\quad n\geq 0.
\end{align*}
They satisfy the canonical commutation relations for all $f,g\in \gH$:
\begin{align*}
	[a(f),a^\dagger(g)]= \langle f,g\rangle \mathds{1}_{\gF(\gH)}, \qquad [a^\dagger(f),a^\dagger(g)]=[a(f),a(g)]=0.
\end{align*}
In particular, for each $k\in \mathbb{Z}^d$, we write
$a^\dagger_k=a^\dagger(e_k)$ and $a_k=a(e_k)$.
Moreover, the $r$-particle density matrix of $\Gamma$, defined in \eqref{def:density:matrix}, satisfies
\begin{align*}
	\big\langle f_1 \otimes_s \cdots \otimes_s f_r, \Gamma^{(r)}  g_1 \otimes_s \cdots \otimes_s g_r \big\rangle =\tr \left(  a^\dagger(g_1) \cdots a^\dagger(g_r) a(f_1) \cdots a(f_r) \Gamma  \right).
\end{align*}

Let $P$ be a nonzero finite-rank orthogonal projection on $\mathfrak H$ and set $Q=\mathds1_{\gH}-P$. The decomposition $\mathfrak H=P\mathfrak H\oplus Q\mathfrak H$ induces the unitary equivalence $	\gF =\gF ((P\gH)\oplus (Q\mathfrak{H}))   \simeq  \mathfrak{F}(P\mathfrak{H})\otimes 	\mathfrak{F}(Q\mathfrak{H})$ and a unitary map
\begin{align}\label{def:unitary}
	\cU : \gF ( P\gH \oplus Q\gH) \to \gF(P\gH) \otimes \gF (Q\gH).
\end{align}
 It acts on creation operators according to $\cU a ^\dagger( f ) \cU ^*  = a ^\dagger(Pf) \otimes  \mathds{1} +  \mathds{1} \otimes a^\dagger(Q f) $.
The analogous identity holds for annihilation operators. For a state $\Gamma$ on $\gF$ and an orthogonal projection $P$, we define its localization to $P\gH$ by taking the partial trace over $\gF(Q\gH)$:
\begin{align*}
	\Gamma_P:= \tr_{\gF(Q\gH)}\left[ \cU \Gamma \cU^* \right].
\end{align*}
Its reduced density matrices satisfy
\begin{align*}
	(\Gamma_P)^{(k)}=P^{\otimes k}\Gamma^{(k)}P^{\otimes k},\qquad \forall k\geq1.
\end{align*}
To pass from the localized state to a measure on $P\gH$, we use coherent states, namely Weyl translates of the Fock vacuum $|0\rangle$:
\begin{align*}
	\xi(u):=W(u) |0\rangle := \exp(a^\dagger(u)-a(u))  |0\rangle = e^{-\|u\|^2/2} \exp\left(a^\dagger(u)\right)  |0\rangle = e^{-\|u\|^2/2} \bigoplus_{n \ge 0} \frac{1}{\sqrt{n!}} u^{\otimes n},
\end{align*}
where the Weyl operator $W(u)$ translates creation and annihilation operators as follows:
\begin{equation*}
	W(f)^* a^\dagger(g) W(f)=a^\dagger(g) + \langle f,g \rangle, \quad W(f)^* a(g) W(f)=a(g) + \langle g,f \rangle.
\end{equation*}
Coherent states give the resolution of the identity (see, e.g.,~\cite[(6.3)]{LNR15})
\begin{equation}
	\pi^{-\tr(P)} \int_{P\gH} |\xi(u)\rangle \langle \xi (u)| \dif u = \pi^{-\tr(P)} \left( \int_{P\gH} e^{-\|u\|^2} \dif u \right)   \mathds{1}_{\gF(P\gH)} =  \mathds{1}_{\gF(P\gH)}.
	\label{eq:resolution_coherent}
\end{equation}
The resolution of the identity shows that the lower symbol is a
probability measure. We recall its definition and a formula for its
moments in terms of the density matrices from \cite[Lemma 6.2]{LNR15}.
\begin{lemma}\label{Quantitative quantum de Finetti}
	For a state $\Gamma$ on $\gF$ and a scale $\varsigma>0$, define its \emph{lower symbol} (or \emph{Husimi function}) on $P\gH$ by
	\begin{equation} \label{eq:Husimi}
		\dif \mu_{P,\Gamma}^{\varsigma}(u):=(\varsigma\pi)^{-\tr(P)}\langle \xi(u/\sqrt{\varsigma}),\Gamma_P \xi(u/\sqrt{\varsigma})\rangle_{\gF(P\gH)} \dif u.
	\end{equation}
	Here $\dif u$ denotes Lebesgue measure on $P\gH\simeq\mathbb C^{\tr(P)}$.
	For every $k\geq1$ such that
	$\tr(\cN_P^k\Gamma_P)<\infty$, one has
	\begin{equation}\label{eq:Chiribella}
		\int_{P\gH}|u^{\otimes k}\rangle \langle u^{\otimes k}| \, \dif \mu^\varsigma_{P,\Gamma}(u) = k!\varsigma^k\Gamma^{(k)}_P + k! \varsigma ^k \sum_{\ell = 0} ^{k-1} \binom{k}{\ell} \Gamma_P^{(\ell)} \otimes_s \mathds{1}_{\otimes_s ^{k-\ell} P\gH}.
	\end{equation}
	Here we use the convention $\Gamma_P^{(0)}=1$.
\end{lemma}
Finally, we recall the first Berezin--Lieb inequality from \cite[Theorem 7.1]{LNR15}, which bounds the classical relative entropy of lower symbols by the quantum relative entropy.
\begin{lemma}\label{thm:rel-entropy}
	Let $\Gamma$ and $\Gamma'$ be states on $\gF$, and let $\mu_{P,\Gamma}^{\varsigma}$ and $\mu_{P,\Gamma'}^{\varsigma}$ be their lower symbols as in \eqref{eq:Husimi}. Then
	\begin{equation}
		\cH(\Gamma,\Gamma') \geq \cH(\Gamma_P,\Gamma'_P) \geq \cH_{\mathrm{cl}}(\mu_{P,\Gamma}^{\varsigma}, \mu_{P,\Gamma'}^{\varsigma}).
		\label{eq:Berezin-Lieb}
	\end{equation}
\end{lemma}

\subsection{Localization of the variational free energy}\label{subsec:4.1}
We apply the quantum variational principle to the stabilized Gibbs
state and separate the low- and high-mode terms.
The first Berezin--Lieb inequality bounds the entropy. 
We then use the high-momentum estimates in Propositions~\ref{prop:high-momentum} and \ref{prop:zero-mode:third-moment} to eliminate the localization errors from the interaction and the particle-number stabilizer. Let $\mu^\la_{P,\la}$ and $\mu^\la_{P,0}$ be the lower symbols of $(\widetilde \Gamma^g_\la )_P$ and $(\Gamma^g_0)_P$.
Applying \eqref{variational:principle:quantum} to the stabilized
Hamiltonian and then using \eqref{eq:Berezin-Lieb}, we obtain
\begin{align}\label{lower:variational}
	-\log  \frac{\widetilde{\cZ}^{g}_{\la}}{\cZ^g_{0}}  &=\cH( \widetilde{\Gamma}_\la^g ,\Gamma^g_{0}) -  \la^2 \tr_{\gF(\gH)} \big( \bbW^\ren \widetilde{\Gamma}_\la^g \big) +|\log \la |^{-1/64}  \tr_{\gF(\gH)} \big[ |\la \cN^c|^{\sigma} \widetilde{\Gamma}_\la^g  \big] 
	\\ &\geq \cH_{\mathrm{cl}} (\mu_{P,\la}^{\la}, \mu_{P,0}^{\la})- \la^2\tr_{\gF(\gH)} \big( \bbW^\ren_P \widetilde{\Gamma}_\la^g  \big) +|\log\la|^{-1/64} \tr_{\gF(\gH)} \big[|\la \cN_P^c|^{\sigma} \widetilde{\Gamma}_\la^g \big] \nonumber
	\\& \qquad 	-  \la^2\tr_{\gF(\gH)} \big( (\bbW^\ren-\bbW^\ren_P) \widetilde{\Gamma}_\la^g \big) +|\log\la |^{-1/64} \tr_{\gF(\gH)} [ ( |\la \cN^c|^{\sigma}-|\la \cN_P^c|^{\sigma} ) \widetilde{\Gamma}_\la^g ].\nonumber
\end{align}
Here $\cN_P=\dif\Gamma(P)$, $\cN_Q=\dif\Gamma(Q)$, and $\cN_P^c=\cN_P-\langle\cN_P\rangle_0$, $\cN_Q^c=\cN_Q-\langle\cN_Q\rangle_0$. Thus $\cN^c=\cN_P^c+\cN_Q^c$. The localized interaction is defined by
\begin{align}\label{def:interactionWrenP}
	\bbW_P^{\ren}:= \frac12 \sum_{k\in \bbZ^d}\widehat{w}(k) \big| \dif \Gamma(e_k^-) -\langle  \dif \Gamma(e_k^-) \rangle_0  \big|^2, \qquad e_k^-=Pe_kP .
\end{align}
The second line of \eqref{lower:variational} contains the low-mode
terms. The last line contains the localization errors for the
interaction and the stabilizer. We first bound the interaction error
by Cauchy--Schwarz and the high-momentum second-moment estimate.
For brevity, set $E_k^+=\dif\Gamma(e_k^+)-\langle\dif\Gamma(e_k^+)\rangle_0$ and $E_k=\dif\Gamma(e_k)-\langle\dif\Gamma(e_k)\rangle_0$.
By the definitions \eqref{def:interactionWren} and \eqref{def:interactionWrenP}, we have
\begin{align}\label{intreraction:W-WP1}
	\lambda^2 \tr_{\gF(\gH)} (  (\bbW^\ren-  \bbW^\ren_P 	 ) \widetilde{\Gamma}_\lambda^g ) &=\frac{\lambda^2}{2} \sum_{k \in \bbZ^d} \widehat{w}(k)  \tr_{\gF(\gH)} \big(  | E_k|^2\widetilde{\Gamma}_\lambda^g - | E_k-E^+_k |^2  \widetilde{\Gamma}_\lambda^g\big)
	\\ &=\frac{\lambda^2}{2} \sum_{k \in \bbZ^d} \widehat{w}(k)  \tr_{\gF(\gH)} \big(  \big( E_k^* E^+_k  + (E^+_k )^* E_k -|E^+_k |^2\big) \widetilde{\Gamma}_\lambda^g \big). \nonumber
\end{align}
For every $\delta>0$, the operator Cauchy--Schwarz inequality gives
\begin{align*}
	\pm 	\big(E_k^* E^+_k  + (E^+_k )^* E_k\big) \leq \delta  (E^+_k)^* (E^+_k)+\delta^{-1}    E_k^* E_k=  \delta |E^+_k|^2+ \delta^{-1}    |E_k|^2.
\end{align*} 
Since $\widetilde{\Gamma}_\lambda^g \geq0$, taking the expectation yields
\begin{align*}
	& \big|\tr_{\gF(\gH)} \big[ \big((E^+_k)^*E_k + E_k^* E^+_k \big) \widetilde{\Gamma}_\lambda^g \big]\big| 
	\leq \delta  \tr_{\gF(\gH)} \big( |E^+_k|^2 \widetilde{\Gamma}_\lambda^g \big) +   \delta^{-1}  \tr_{\gF(\gH)} \big( |E_k|^2 \widetilde{\Gamma}_\lambda^g \big) .
\end{align*}
Optimizing over $\delta>0$,  we find
\begin{align*}
	\big|\tr_{\gF(\gH)} \big[ 	\big(E_k^* E^+_k  + (E^+_k )^* E_k\big)   \widetilde{\Gamma}_\lambda^g \big]\big|  \leq 2 \big[ \tr_{\gF(\gH)} \big( |E^+_k|^2 \widetilde{\Gamma}_\lambda^g \big) \tr_{\gF(\gH)} \big( |E_k|^2\widetilde{\Gamma}_\lambda^g  \big)\big]^{1/2}.
\end{align*}
Inserting this estimate into \eqref{intreraction:W-WP1} and applying Cauchy--Schwarz to the sum over $k$, we obtain
\begin{align*}
	& \lambda^2\big| \tr_{\gF(\gH)} \big(  (\bbW^\ren-  \bbW^\ren_P 	 ) \widetilde{\Gamma}_\lambda^g \big) \big|
	\\ &\leq \la^2 \sum_{k \in \bbZ^d} \widehat{w}(k)\big[ \tr_{\gF(\gH)} \big( |E^+_k|^2\widetilde{\Gamma}_\lambda^g \big) \tr_{\gF(\gH)} \big( |E_k|^2\widetilde{\Gamma}_\lambda^g \big)\big]^{1/2} \nonumber
	+ \frac{\lambda^2}{2} \sum_{k \in \bbZ^d} \widehat{w}(k)   \tr_{\gF(\gH)} \big( |E^+_k|^2 \widetilde{\Gamma}_\lambda^g \big)
	\\ &\lesssim  \Big( \lambda^2 \sum_{k \in \bbZ^d} \widehat{w}(k)   \tr_{\gF(\gH)} \big( |E^+_k|^2 \widetilde{\Gamma}_\lambda^g \big)\Big)^{\frac12} \Big( \la^2 \tr_{\gF(\gH)}\big( \bbW^{\ren} \widetilde{\Gamma}_\lambda^g\big) \Big)^{\frac12}+ \lambda^2 \sum_{k \in \bbZ^d} \widehat{w}(k)   \tr_{\gF(\gH)} \big( |E^+_k|^2 \widetilde{\Gamma}_\lambda^g \big). \nonumber
\end{align*}
The interaction bound in Proposition~\ref{Uni:rela:entr} and the
high-momentum bound in Proposition~\ref{prop:high-momentum} also
hold for the stabilized state. To see this, set
$ f_\lambda(s)=g(s)e^{-|\log\lambda|^{-1/64} |s|^\sigma}$.
Since the stabilizer commutes with $\bbH_\lambda$, we can write
\begin{align*}
	\widetilde\Gamma_\lambda^g
	=\frac{e^{-\bbH_\lambda}f_\lambda(\lambda\cN^c)}
	{\tr[e^{-\bbH_\lambda}f_\lambda(\lambda\cN^c)]}.
\end{align*}
Moreover, $\supp f_\lambda\subset[-\cK,\cK]$ and
$\frac12g\leq f_\lambda\leq g$ for sufficiently small $\lambda$.
The cutoffs are therefore uniformly bounded, and their free
normalizing constants are uniformly bounded away from zero.
The proof of Proposition~\ref{Uni:rela:entr} gives the same bounds
with $g$ replaced by $f_\lambda$:
\begin{align*}
	\tr(\bbW_\la\widetilde\Gamma_\la^g)\le C,
	\qquad \cH(\widetilde\Gamma_\la^g,\Gamma_0)\le C.
\end{align*}
By the explanation following Proposition~\ref{prop:zero-mode:third-moment},
the high-momentum and third-moment bounds also apply to
$\widetilde\Gamma_\lambda^g$.
Therefore, the preceding Cauchy--Schwarz estimate yields
\begin{align}\label{intreraction:W-WP1:new}
	\lambda^2\big| \tr_{\gF(\gH)} \big(  (\bbW^\ren-  \bbW^\ren_P 	 ) \widetilde{\Gamma}_\lambda^g \big) \big| \leq C|\log \la|^{-\frac16} \Big(\sum_{k \in \bbZ^d} \widehat{w}(k)  \Big)^{\frac12} + C|\log \la|^{-\frac13} \sum_{k \in \bbZ^d} \widehat{w}(k)   \leq  C |\log \la|^{-\frac16}  ,
\end{align}
where we used summability of the Fourier coefficients in the last step.

We next deal with the particle-number stabilizers. We apply the scalar inequality $||x-y|^\sigma-|x|^\sigma |\leq C_\sigma(|y|^\sigma+ |y| |x|^{\sigma-1})$ to $\cN_P$ and $\cN_Q$, since they commute. Using $\cN_P^c=\cN^c-\cN_Q^c$ and the cutoff $|\lambda\cN^c|\le\cK$ on the support of $\widetilde\Gamma_\lambda^g$, we obtain
\begin{align}\label{N-NQ:stabilizer}
	\big|\tr_{\gF(\gH)} [ ( |\la \cN^c|^{\sigma}-|\la \cN_P^c|^{\sigma} ) \widetilde{\Gamma}_\lambda^g ] \big| &\lesssim_{\sigma} \tr_{\gF(\gH)} \big[ |\la \cN_Q^c|^{\sigma} \widetilde{\Gamma}_\lambda^g \big]+ \tr_{\gF(\gH)} \big[ |\la \cN_Q^c| |\la \cN^c|^{\sigma-1} \widetilde{\Gamma}_\lambda^g \big] \nonumber
	\\ & \lesssim_{\sigma ,\cK}  \tr_{\gF(\gH)} \big[ |\la \cN_Q^c|^{\sigma} \widetilde{\Gamma}_\lambda^g \big] + \tr_{\gF(\gH)} \big[ |\la \cN_Q^c| \widetilde{\Gamma}_\lambda^g \big] .
\end{align}
For $2<\sigma<5/2$, Schatten H\"older's inequality, together with Propositions~\ref{prop:high-momentum} and~\ref{prop:zero-mode:third-moment}, gives
\begin{align*}
	\tr \big[ |\la \cN_Q^c|^{\sigma} \widetilde{\Gamma}_\lambda^g \big] & = \tr \big[ |\la \cN_Q^c|^{3(\sigma-2)}   |\la \cN_Q^c|^{2(3-\sigma)}   \widetilde{\Gamma}_\lambda^g \big] 
	\\ &\leq  \Big(\tr \big[ |\la \cN_Q^c|^{3} \widetilde{\Gamma}_\lambda^g \big]\Big)^{\sigma- 2}   \Big(\tr \big[ |\la \cN_Q^c|^2 \widetilde{\Gamma}_\lambda^g \big]\Big)^{3-\sigma} \le C|\log\lambda|^{-(3-\sigma)/3} \leq C |\log \la|^{-\frac16}.
\end{align*}
Similarly, we have $	 \tr [ |\la \cN_Q^c|\widetilde{\Gamma}_\lambda^g ]  \leq   (\tr [ |\la \cN_Q^c|^2 \widetilde{\Gamma}_\lambda^g ])^{1/2} \leq C |\log \la|^{-1/6}$.
Inserting these two estimates into \eqref{N-NQ:stabilizer} gives
\begin{align*}
	\big|\tr_{\gF(\gH)} [ ( |\la \cN^c|^{\sigma}-|\la \cN_P^c|^{\sigma} ) \widetilde{\Gamma}_\lambda^g ] \big|    \leq C |\log \la|^{-\frac16}.
\end{align*}
Substituting this bound and \eqref{intreraction:W-WP1:new} into \eqref{lower:variational}, we obtain
\begin{align}\label{lower:variational:1}
	-\log  \frac{ \widetilde{\cZ}^g_{\lambda}}{\mathcal{Z}^g_{0}}  \geq \cH_{\mathrm{cl}} (\mu_{P,\lambda}^{\lambda}, \mu_{P,0}^{\lambda})- \lambda^2\tr_{\gF(\gH)} \big( \bbW^\ren_P \widetilde{\Gamma}^g_{\lambda} \big) + |\log\lambda|^{-1/64} \tr_{\gF(\gH)} \big( |\lambda \cN_P^c|^{\sigma} \widetilde{\Gamma}^g_{\lambda} \big) - O(|\log \la|^{-\frac16}  ).
\end{align}

\subsection{Lower-symbol estimates for the interaction and stabilizer}\label{subsec:4.2}
We now use the lower symbol to control the localized terms on the right-hand side of \eqref{lower:variational:1}. We first establish an exact anti-Wick identity to compare the quantum and classical interactions. Then we use a radial coherent-state calculation to transfer the quantum stabilizer to its classical counterpart. Finally, the variational principle gives a stabilized exponential integral against the free lower symbol.
\begin{lemma}\label{Anti-Wick quadratic identity}
	Let $\Gamma$ be a state on $\gF(\gH)$ and assume that $\tr(\cN^2\Gamma)<\infty$. Let $\mu^\varsigma_{P,\Gamma}$ be its lower symbol on $P\gH$. For any linear operator $A: P\gH \to P\gH$ and $c\in \mathbb C$, we have
	\begin{align*}
		&\int_{P\mathfrak{H}}
		\big|	\langle u,Au\rangle
		-\varsigma\left(c+\tr[A]\right)\big|^2
		\dif\mu^\varsigma_{P,\Gamma}(u)
		=	 	\varsigma^2\tr(
		|\mathrm{d}\Gamma(A)-c|^2\Gamma_P)+
		\varsigma^2\tr
		\left(\mathrm{d}\Gamma(AA^*)\Gamma_P\right)
		+\varsigma^2\tr(AA^*).
	\end{align*}
\end{lemma}
\begin{proof}
	 For a Borel function $F$ on
	$P\gH$, define the anti-Wick quantization 
	\begin{align*}
		\mathrm{Op}_{\varsigma}^{\mathrm{AW}}(F):=(\varsigma \pi)^{-\tr[P]} \int_{P\gH} F(u) |\xi(u/\sqrt{\varsigma}) \rangle  \langle \xi(u/\sqrt{\varsigma})| \dif u.
	\end{align*}
	Choose an orthonormal basis $\{u_j\}_{j=1}^{\tr[P]}$ of $P\gH$, and write $\alpha_j=\langle u_j,u\rangle$ and $A_{ij}=\langle u_i,Au_j\rangle$. Then $\langle u,Au\rangle=\sum_{i,j=1}^{\tr[P]}A_{ij}\overline\alpha_i\alpha_j$. Set $a^\dagger_j=a^\dagger(u_j)$ and $a_j=a(u_j)$. The coherent-state identities
	\begin{align*}
		a_j  |\xi(u/\sqrt{\varsigma}) \rangle =  \frac{\alpha_j}{\sqrt{\varsigma}} |\xi(u/\sqrt{\varsigma}) \rangle  ,\qquad 	   \langle \xi(u/\sqrt{\varsigma})|  a_i^{\dagger}  =  \frac{\overline{\alpha}_i}{\sqrt{\varsigma}}  \langle \xi(u/\sqrt{\varsigma})|,
	\end{align*}
	together with the resolution of the identity \eqref{eq:resolution_coherent}, give
	\begin{align}\label{OP:(alphaij)}
		\mathrm{Op}_{\varsigma}^{\mathrm{AW}}(\overline{\alpha}_i\alpha_j) &=\varsigma (\varsigma \pi)^{-\tr[P]} \int_{P\gH} \frac{\overline{\alpha}_i\alpha_j}{\varsigma}  |\xi(u/\sqrt{\varsigma}) \rangle  \langle \xi(u/\sqrt{\varsigma})| \dif u
		\\ &=\varsigma (\varsigma \pi)^{-\tr[P]} \int_{P\gH} a_j |\xi(u/\sqrt{\varsigma}) \rangle  \langle \xi(u/\sqrt{\varsigma})| a_i^{\dagger}\dif u = \varsigma  a_j a_i^{\dagger} .\nonumber
	\end{align}
	By the linearity of $ \mathrm{Op}_{\varsigma}^{\mathrm{AW}}(\cdot) $, we obtain
	\begin{align*}
		\varsigma^{-2}	\big|	 \mathrm{Op}_{\varsigma}^{\mathrm{AW}} \big( \langle u, Au \rangle \big)  \big|^2 = \bigg( \sum_{k,\ell=1}^{\tr[P]}  A_{k\ell} a_\ell a_k ^\dagger  \bigg)^*\bigg( \sum_{i,j=1}^{\tr[P]} A_{ij}  a_j a_i^\dagger \bigg)=  \sum_{i,j,k,\ell=1}^{\tr[P]} A_{ij} \overline{A}_{k\ell} a_k a_\ell^\dagger a_j a_i^\dagger .
	\end{align*}
	The canonical commutation relations $a_ja_i^\dagger=a_i^\dagger a_j+\delta_{i=j}$ also give
	\begin{align*}
		\mathrm{Op}_{\varsigma}^{\mathrm{AW}} \big( \langle u, Au \rangle \big)  =\varsigma  \sum_{i,j=1}^{\tr[P]} A_{ij}  a_j a_i^\dagger   = \varsigma  \sum_{i,j=1}^{\tr[P]}   	A_{ij} a_i^{\dagger} a_j +  \varsigma  \sum_{i=1}^{\tr[P]}   A_{ii} =\varsigma  \dif \Gamma(A) +\varsigma  \tr[A].
	\end{align*}
	The same calculation as in \eqref{OP:(alphaij)} yields $	\mathrm{Op}_{\varsigma}^{\mathrm{AW}}
	(\bar \alpha_i \alpha_j \alpha_k\bar \alpha_\ell)
	=\varsigma^2 a_j a_k a_i^\dagger a_\ell^\dagger$. Combining this with $	|\langle u,Au \rangle|^2= \sum_{i,j,k,\ell=1}^{\tr[P]} A_{ij} \overline{A}_{k\ell} \overline{\alpha}_i\alpha_j  \alpha_k \overline{\alpha}_\ell$, and using the relation $a_j a_k a_i^\dagger a_\ell^\dagger=  a_k a_\ell^\dagger a_j a_i^\dagger +\delta_{\ell=j} a_k a_i^\dagger $, we obtain
	\begin{align*}
		\varsigma^{-2} \mathrm{Op}_{\varsigma}^{\mathrm{AW}} \big(| \langle u, Au \rangle|^2 \big) & =  \sum_{i,j,k,\ell=1}^{\tr[P]} A_{ij} \overline{A}_{k\ell}  a_j a_k a_i^\dagger a_\ell^\dagger 
		= \sum_{i,j,k,\ell=1}^{\tr[P]} A_{ij} \overline{A}_{k\ell}  a_k a_\ell^\dagger  a_j  a_i^\dagger + \sum_{i,j,k=1}^{\tr[P]}  A_{ij}\overline{A_{kj}} a_k a_i^\dagger  
		\\ &= 	\varsigma^{-2}	\big|	 \mathrm{Op}_{\varsigma}^{\mathrm{AW}} \big( \langle u, Au \rangle \big)  \big|^2   + \sum_{i,k=1}^{\tr[P]}  (AA^*)_{ik} a_k a_i^\dagger  
		\\ &=\big| \dif \Gamma(A) + \tr[A]\big|^2   +\dif \Gamma(AA^*)+ \tr[AA^*]   .
	\end{align*}
	Using $	\mathrm{Op}_{\varsigma}^{\mathrm{AW}} \big(\overline{\lan u, A u\ran}\big) = \mathrm{Op}_{\varsigma}^{\mathrm{AW}} \big(\lan u, A u\ran\big)^*$ gives
	\begin{align*}
		\mathrm{Op}_{\varsigma}^{\mathrm{AW}}  \big( |	\langle u,Au\rangle
		-\varsigma (c+\tr[A])|^2 \big)= 	\varsigma^2 \big| \dif \Gamma(A)- c \big|^2 + 	\varsigma^2  \dif \Gamma(AA^*)+ 	\varsigma^2  \tr[AA^*] .
	\end{align*}
	Taking the trace against $\Gamma_P$ and using the definition of the lower symbol proves the identity.
\end{proof}
We next compare the low-momentum interaction with the classical
interaction. Since
$ \int  \langle u, e_k^- u \rangle \dif \mu_0(u) = \tr[e_k^- h^{-1}]$,
Lemma~\ref{Anti-Wick quadratic identity} with $A=e_k^-$ and
$c=\langle \dif \Gamma (e_k^-) \rangle_0$ gives
\begin{align*}
	\lambda^2 &  \tr \Big( \left| \dif \Gamma (e_k^-) - \big\langle \dif \Gamma (e_k^-) \big\rangle_0 \right|^2 \widetilde{\Gamma}_\lambda^g\Big)
	\\ & \leq  \int_{P\gH}    \Big| \langle u, e_k^- u \rangle -  \int  \langle u, e_k^- u \rangle \dif \mu_0(u)  +  (\tr[e_k^- h^{-1}] - \la \langle \dif \Gamma (e_k^-) \rangle_0 -\la \tr[e_k^-])\Big|^2  \dif \mu_{P,\lambda}^\lambda .
\end{align*}
In the Fourier basis, all three traces in the centering correction
vanish for $k\neq0$. We therefore only need to estimate the shift at
$k=0$. The elementary inequality \eqref{ineq:elementary} and the
Weyl bound \eqref{weyl:bound} give
\begin{align}\label{determi:central:deviation}
	\big|	\tr[Ph^{-1}] - \la \langle \dif \Gamma (P) \rangle_0 -\la \tr[P] \big| \leq  \sum_{|j|\leq N}\left( \frac{1}{\lambda_j} - \frac{\la}{e^{\la \la_j}-1}+\la \right) \leq \la \sum_{|j|\leq N} 2 \leq C \la N^3.
\end{align}
The cross term caused by this shift requires an $L^1$-bound under the interacting lower symbol. The first-moment identity \eqref{eq:Chiribella}, the cutoff on the total particle number, and \eqref{expected:particle:number} and \eqref{<||Pu||2>mu0} yield, for $k=0$,
\begin{align*}
	\int_{P\gH}\Big|\langle u,e_k^-u\rangle-\int\langle u,e_k^-u\rangle\dif\mu_0(u)\Big| & \dif\mu^\lambda_{P,\lambda}(u)\leq 
	\int_{P\gH}    \|Pu\|_{L^2}^2 \dif \mu_{P,\lambda}^\lambda + \tr[Ph^{-1}] \\ &\leq  \la \tr[\cN \widetilde{\Gamma}_\la^g] +\tr[Ph^{-1}]+\la \tr[P] \lesssim \la^{-\frac12} + N+ \la N^3 \lesssim \la^{-\frac12}.
\end{align*}
After expanding the square, we bound the cross term by the shift
times the preceding $L^1$-bound. Since
$\lambda N^3\lambda^{-1/2}=\lambda^{1/8}$ and the squared shift is
smaller, the total error is $O(\lambda^{1/8})$. For $k\neq0$,
there is no centering error. Thus, uniformly in $k\in\bbZ^d$,
\begin{align*}
	\lambda^2 & \tr \Big( \big| \dif \Gamma (e_k^-) - \langle \dif \Gamma (e_k^-) \rangle_0 \big|^2  \widetilde{\Gamma}_\lambda^g \Big) \leq  \int_{P\gH}  \Big| \langle u, e_k^- u \rangle -\int  \langle u, e_k^- u \rangle \dif \mu_0(u)\Big|^2  \dif \mu_{P,\lambda}^\lambda +O( \lambda^{\frac18}  ).
\end{align*}
Multiplying by $-\widehat w(k)/2$ and summing over $k$ gives:
\begin{align}\label{lower:WP}
	-\la^2\tr \big( \bbW^\ren_P \widetilde{\Gamma}^g_{\la} \big) & =	-\frac{\la^2}{2} \sum_{ k \in \bbZ^d} \widehat{w} (k) \tr \Big( \big| \dif \Gamma (e_k^-) - \langle \dif \Gamma (e_k^-) \rangle_0 \big|^2  \widetilde{\Gamma}_\la^g\Big)  \nonumber
	\\ & \geq    -\frac12 \sum_{ k \in \bbZ^d} \widehat{w} (k)   \int  \Big| \langle u, e_k^- u \rangle -\int  \langle u, e_k^- u \rangle \dif \mu_0(u)\Big|^2  \dif \mu_{P,\la}^\la- C \la^{\frac18}  \sum_{ k \in \bbZ^d} 	 \widehat{w}(k) \nonumber
	\\ &= - \int  \cW_P(u) \dif \mu_{P,\la}^\la  -O(\la^{\frac18}),
\end{align}
where we used summability of $\widehat w$ in the last step.

We next compare the quantum and classical mass stabilizers.
Since $\widetilde\Gamma_\lambda^g$ commutes with $\cN$, its localization
$(\widetilde\Gamma_\lambda^g)_P$ commutes with $\cN_P$.
We write $(\widetilde\Gamma_\lambda^g)_{P,n}$ for the restriction
of the localized state to the $n$-particle sector. Expanding the
coherent state over these sectors gives, for every nonnegative
measurable function $f$,
\begin{align*}
	\int_{P \gH} f(\|u\|_{L^2}^2) \dif \mu_{P,\lambda}^{\lambda}(u) &=   (\pi \la)^{-\tr[P]}  \sum_{n\geq 0}  \int _{P \gH}  f(\|u\|_{L^2}^2) \big\lan \xi(u/\sqrt{\la}), (\widetilde{\Gamma}_\lambda^g)_{P,n} \xi(u/\sqrt{\la})\big\ran \dif u
	\\ &=	(\pi \la)^{-\tr[P]} \sum_{n\geq 0} \int _{P \gH} f(\|u\|_{L^2}^2) \frac{e^{-\|u\|_{L^2}^2/\la}}{n! \la^n}\big\lan u^{\otimes n}, (\widetilde{\Gamma}_\lambda^g)_{P,n} u^{\otimes n} \big\ran  \dif u .
\end{align*}
Passing to polar coordinates $u=\sqrt{\la r} \omega$ with $\|\omega\|_{L^2}=1$, and using $
\dif u=\frac12 \lambda^{\tr[P]}
r^{\tr[P]-1}\dif r \dif S(\omega)
$, we find that the $n$-th term equals
\begin{align}\label{change:variables:n:part}
	\frac1{2\pi^{\tr[P]} n!}
	\int_{\|\omega\|_{L^2}=1}
	\big\langle\omega^{\otimes n},
	(\widetilde{\Gamma}_\lambda^g)_{P,n} \omega^{\otimes n}\big\rangle \dif S(\omega) \times 
	\int_0^\infty f(\lambda r)e^{-r}r^{n+\tr[P]-1}\dif r.
\end{align}
Setting $f\equiv 1$ and using the coherent-state resolution of the identity \eqref{eq:resolution_coherent}, we obtain
\begin{align*}
	&\frac1{2\pi^{\tr[P]} n!} 
	\int_{\|\omega\|=1}
	\big\langle\omega^{\otimes n},
	(\widetilde{\Gamma}_\lambda^g)_{P,n}  \omega^{\otimes n}\big\rangle \dif S(\omega) 
	\\ &\qquad = \frac{1}{	 \int_0^\infty e^{-r}r^{n+\tr[P]-1}\,\dif r} (\pi \la)^{-\tr[P]}   \int _{P \gH}  \big\lan \xi(u/\sqrt{\la}), (\widetilde{\Gamma}_\lambda^g)_{P,n}  \xi(u/\sqrt{\la})\big\ran \dif u 
	\\ & \qquad =\frac{1}{(n+\tr[P]-1)!}  \tr \big[  (\widetilde{\Gamma}_\lambda^g)_{P,n}  \big] .
\end{align*}
Substituting this identity into \eqref{change:variables:n:part} and summing over $n$ gives
\begin{align*}
	\int_{P \gH} f(\|u\|_{L^2}^2) \dif \mu_{P,\lambda}^{\lambda}(u) =  \sum_{n\geq 0}  \tr \big[  (\widetilde{\Gamma}_\lambda^g)_{P,n} \big]  	 \int_0^\infty f(\lambda r) \frac{e^{-r}r^{n+\tr[P]-1}}{(n+\tr[P]-1)!}  \,\dif r.
\end{align*}
Taking $f(s)=\left|s-\tr(Ph^{-1})\right|^{\sigma}$ gives the
classical stabilizer:
\begin{align}\label{n:particle:classical:stabilizer}
	\int _{P \gH}  \big|\normord{\|Pu\|_{L^2}^2} \big|^{\sigma}
	\dif \mu_{P,\la}^{\lambda}(u)  
	=	\sum_{n\geq 0} \tr \big[  (\widetilde{\Gamma}_\la^g)_{P,n}  \big] 
	\int_0^\infty	\big|\la r-\tr(Ph^{-1})\big|^{\sigma}
	\frac{e^{-r}r^{n+\tr[P]-1}}{(n+\tr[P]-1)!}\dif r.
\end{align}
The corresponding quantum stabilizer is constant on each particle-number sector. Since $(\widetilde\Gamma_\la^g)_P$ commutes with $\cN_P$, we have
\begin{align}\label{n:particle:quantum:stabilizer}
	\tr\big[|\la \cN_P^c|^{\sigma}\widetilde\Gamma_\la^g\big] = \sum_{n\geq 0}  \tr \big[  (\widetilde{\Gamma}_\la^g)_{P,n}  \big] \big| 
	\la n -\la \tr[ P (e^{\la h} -1)^{-1}]\big|^{\sigma} .
\end{align}
The particle-number cutoff makes both sums finite. On every contributing sector,
\eqref{expected:particle:number} and \eqref{weyl:bound} give
$n+\tr[P]\leq C_1\lambda^{-3/2}+C_2N^3\lesssim\lambda^{-3/2}$.
To compare the two stabilizers, we separate the Gamma fluctuation
from the deterministic difference between the centers:
\begin{align*}
	&\big[\la  r-\tr(Ph^{-1})\big]
	-\big[
	\lambda n-\lambda \tr(P(e^{\lambda h}-1)^{-1})\big]
	\\ &\quad=\la \big(r-(n+\tr[P])\big) +	\big[	\la \tr[P]
	+\la \tr \big( P(e^{\la h}-1)^{-1}\big)
	-\tr (Ph^{-1}) \big].
\end{align*}
We can write a $\Gamma(n+\tr[P],1)$ random variable as a sum of $n+\tr[P]$ independent exponential variables with mean one. We center these variables and apply the moment inequality in \cite[Theorem~3]{Ros70} to obtain, for every fixed $\sigma>2$,
\begin{align*}
	\la^{\sigma} \int_0^\infty
	|r-(n+\tr[P])|^\sigma
	\frac{e^{-r}r^{n+\tr[P]-1}}{(n+\tr[P]-1)!} \dif r
	\leq C_\sigma \la^{\sigma}(n+\tr[P])^{\sigma/2}\lesssim \la^{\frac{\sigma}{4}}.
\end{align*}
The second term is the deterministic centering error already estimated in \eqref{determi:central:deviation}. Since $N=\lambda^{-1/8}$,
\begin{align*}
	\big|	\lambda \tr[P]
	+\la \tr \big(P(e^{\lambda h}-1)^{-1}\big )
	-\tr (Ph^{-1}) \big|^\sigma \leq C \big(\la N^3\big)^{\sigma} \lesssim \la^{\frac{\sigma}{4}}.
\end{align*}
Inserting the above two bounds into \eqref{n:particle:classical:stabilizer} and \eqref{n:particle:quantum:stabilizer}, and using Young's inequality $	|x+y|^\sigma\le(1+\delta)|x|^\sigma+C_\sigma \delta^{1-\sigma}|y|^\sigma$, $0<\delta<1$, with $x=
\lambda n-\lambda \tr (P(e^{\lambda h}-1)^{-1})$ and $x+y =\la r -\tr(Ph^{-1})$, we obtain
\begin{align*}
	&\int _{P \gH}  \big|\normord{\|Pu\|_{L^2}^2} \big|^{\sigma}
	\dif \mu_{P,\lambda}^{\lambda}(u)  
	\leq  (1+\delta) \sum_{n\geq 0}  \tr \big[  (\widetilde{\Gamma}_\lambda^g)_{P,n} \big]  \int_0^\infty \big| 
	\la n -\la \tr( P (e^{\la h} -1)^{-1})\big|^{\sigma} \frac{e^{-r}r^{n+\tr[P]-1}}{(n+\tr[P]-1)!} \dif r 
	\\ & \qquad + C_\sigma \delta^{1-\sigma} \sum_{n\geq 0}  \tr \big[  (\widetilde{\Gamma}_\lambda^g)_{P,n} \big] \int_0^{\infty} \big| [ \lambda r-\tr(Ph^{-1})]
	-[	\lambda n-\lambda \tr(P(e^{\lambda h}-1)^{-1}) ]\big|^{\sigma } \frac{e^{-r}r^{n+\tr[P]-1}}{(n+\tr[P]-1)!} \dif r
	\\ & \leq (1+\delta) \sum_{n\geq 0}  \tr \big[  (\widetilde{\Gamma}_\lambda^g)_{P,n}  \big] \big| 
	\la n -\la \tr[ P (e^{\la h} -1)^{-1}]\big|^{\sigma} + C_\sigma  \delta^{1-\sigma}   \la^{\frac{\sigma}{4}} \sum_{n\geq 0}  \tr \big[  (\widetilde{\Gamma}_\lambda^g)_{P,n}  \big] 
	\\ & = (1+\delta) 	\tr\big[|\la \cN_P^c|^{\sigma}\widetilde\Gamma_\lambda^g\big] +C_\sigma \delta^{1-\sigma}   \la^{\frac{\sigma}{4}}.
\end{align*}
Take $\delta=\lambda^{1/64}$. With $\sigma=33/16$, the error $\delta^{1-\sigma}\lambda^{\sigma/4}$ is absorbed into $O(\lambda^{1/32})$. We conclude that
\begin{align}\label{stabilizer:comparison}
	|\log \la|^{-1/64}	\tr\big[|\la \cN_P^c|^{\sigma}\widetilde\Gamma_\lambda^g\big] \geq  \frac{|\log \la|^{-1/64}}{1+ \la^{1/64} } \int _{P \gH}  \big|\normord{\|Pu\|_{L^2}^2} \big|^{\sigma}
	\dif \mu_{P,\lambda}^{\lambda}(u) - O(\la^{\frac{1}{32}}) .
\end{align}

We now return to the variational lower bound. The interaction
estimate \eqref{lower:WP} and the stabilizer comparison
\eqref{stabilizer:comparison} bound the quantum energy terms in
\eqref{lower:variational:1} by integrals under the lower symbol.
We obtain
\begin{align}\label{variational:principle:lower:bound1}
	-\log  \frac{\widetilde{\cZ}^g_{\lambda}}{\mathcal{Z}^g_{0}}  
	&\geq  \cH_{\mathrm{cl}} (\mu_{P,\lambda}^{\lambda}, \mu_{P,0}^{\lambda})-	\lambda^2\tr_{\gF(\gH)} \big( \bbW^\ren_P \widetilde{\Gamma}^g_{\lambda} \big)  
	+  |\log \la|^{-1/64}  \tr \big[| \lambda\cN^c_P |^{\sigma} \widetilde{\Gamma}_\lambda^g\big] - O(|\log \la|^{-\frac16}  )
	\\ &  \geq  \cH_{\mathrm{cl}} (\mu_{P,\lambda}^{\lambda}, \mu_{P,0}^{\lambda}) - \int_{P\gH}  \cW_P(u) \dif \mu_{P,\lambda}^\lambda (u)+ \frac{ |\log \la|^{-1/64}}{1+ \la^{1/64} }   \int_{P\gH} |\normord{\|Pu\|_{L^2}^2}|^{\sigma} \dif \mu_{P,\lambda}^\lambda- O(|\log \la|^{-\frac16}  ) \nonumber
	\\ & = \cH_{\mathrm{cl}} (\mu_{P,\la}^{\lambda}, \mu_{P,0}^{\lambda}) - \int_{P\gH} \widetilde{ \cW}_P(u) \dif \mu_{P,\lambda}^\lambda (u)  - O(|\log \la|^{-\frac16}  ) \nonumber
	\\ &\geq -\log \Big(  \int_{P\gH} e^{ \widetilde{\cW}_P(u) }  \dif \mu_{P,0}^\la (u) \Big) - O(|\log \la|^{-\frac16}  ), \nonumber
\end{align}
where we defined $\widetilde{ \cW}_P=\cW_P -\frac{ |\log \la|^{-1/64}}{1+ \la^{1/64} }  |\normord{\|Pu\|_{L^2}^2}|^{\sigma} $.
The last line follows from the classical Gibbs variational inequality
with reference measure $\mu^\lambda_{P,0}$. It remains to compare
this integral with the corresponding integral under $\mu^g_{0,P}$.

\subsection{Comparison of the free lower symbol with the cutoff Gaussian measure}\label{subsec:4.3}
We need to replace the integral with respect to the free lower symbol in \eqref{variational:principle:lower:bound1} by the integral against the projected cutoff Gaussian measure $\mu_{0,P}^g$. We first provide an $L^1$-comparison between these two measures.
\begin{lemma}\label{lemma:L1:norm:lowersymbol/Gaussian}
	For all sufficiently small $\lambda>0$ and $N= \la^{-1/8}$, it holds that
	\begin{align}\label{L1:norm}
		\| \mu_{P,0}^{\la}- \mu^{g}_{0,P}\|_{L^1(P\gH)} \leq C \la^{\frac{1}{16}} .
	\end{align}
\end{lemma}
\begin{proof}
	We adapt the coherent-state comparison in \cite[Lemma~3.10]{LNZ26}.
	We replace the cutoff on the total particle number by the
	low-mode cutoff and bound the resulting	error by the high-mode free variance. A conditional Poisson representation then gives a lower bound
	for the main term. Since both measures have mass one, a lower bound
	for the density difference is enough to prove the $L^1$-estimate.
	We start from
	\begin{align}\label{L1:norm:lowersymbol/Gaussian1}
		\dif  \mu_{P,0}^{\lambda}(u) &= \left( \lambda \pi\right)^{-\tr[P]} \big\langle \xi(u/\sqrt{\lambda}) , (\Gamma^g_0)_P \xi(u/\sqrt{\lambda})  \big\rangle \dif u  \nonumber
		\\&\geq  ( \lambda \pi)^{-\tr[P]} \frac{ \mathds{1}_{\{ | \normord{\|Pu\|^2_{L^2}} | \leq\cK\}}}{\tr (\Gamma_{0}g (\lambda \cN^c ) ) }   \big\langle \xi(u/\sqrt{\lambda}), \Gamma_{0,P}g\big( \lambda \cN_P^c \big) \xi (u/\sqrt{\lambda})  \big\rangle \dif  u 
		\\ &\quad -  ( \lambda \pi)^{-\tr[P]} \frac{ \mathds{1}_{\{| \normord{\|Pu\|^2_{L^2}} | \leq\cK \}}}{\tr(\Gamma_{0}g (\lambda \cN^c ) )}  \big\langle\xi(u/\sqrt{\lambda}), (\Gamma_{0,P}g ( \lambda \cN_P^c  )-  \tr_{\gF(Q\gH)} ( 	\cU  \Gamma_{0}g (\lambda \cN^c) 	\cU ^* )  ) \xi(u/\sqrt{\lambda}) \big\rangle \dif u, \nonumber 
	\end{align}
	where $\cU$ is the unitary map in \eqref{def:unitary}. We use
	$\cU \cN \cU^*=\cN_P   +   \cN_Q $, viewing $\cN_P $ and
	$\cN_Q$ as operators on $\gF(P\gH)\otimes \gF(Q\gH)$.
	Together with $\cU \Gamma_0 \cU^* =\Gamma_{0,P} \otimes \Gamma_{0,Q} $,
	this gives the following bound for the second term on the right-hand
	side of \eqref{L1:norm:lowersymbol/Gaussian1}:
	\begin{align}\label{L1:norm:lowersymbol/Gaussian12}
		&\big|\Gamma_{0,P} g(\lambda \cN^c_P)- \tr_{\gF(Q\gH)} ( 	\cU  \Gamma_{0}g (\lambda \cN^c) 	\cU ^* ) \big| \nonumber
		\\ & \quad = \Big|\tr_{\gF(Q\gH)} \big( (\Gamma_{0,P } \otimes  \Gamma_{0,Q }) g( \lambda \cN_P^c ) \big)  - \tr_{\gF(Q\gH)}\big( 	(\Gamma_{0,P } \otimes  \Gamma_{0,Q })  g( \lambda\cN_P^c+  \lambda\cN_Q^c) 	\big)  \Big|  \nonumber
		\\& \quad \leq  \|g'\|_{L^\infty}  \tr_{\gF(Q\gH)}\big( ( \Gamma_{0,P } \otimes  \Gamma_{0,Q }) |\lambda\cN_Q^c| \big)=  \|g'\|_{L^\infty} \tr_{\gF(Q\gH)}\big(  \Gamma_{0,Q } |\lambda\cN_Q^c| \big) \Gamma_{0,P }  \nonumber
		\\ & \quad \leq  C  \Big[ \la^2  \tr_{\gF(Q\gH)}   \big( \Gamma_{0,Q} | \cN_{Q}-\langle  \cN_Q \rangle_0  |^2 \big)\Big]^{1/2} \Gamma_{0,P } .
	\end{align}
	The last line follows from Cauchy--Schwarz. On the one-particle space $Q\gH$, the free density matrix is $\Gamma_{0,Q}^{(1)}=(e^{\lambda Qh}-1)^{-1}\leq C_p(\lambda Qh)^{-p}$ for every $p\geq1$; see \cite[(5.33) and (5.38)]{LNR21}. The quasi-free variance identity \cite[Lemma~5.11]{LNR21}, with $Q$ commuting with the free density matrix, gives
	\begin{align}\label{bound:Gamma0:NQ-<NQ>}
		\lambda^2  \tr_{\gF(Q\gH)}  \big( \Gamma_{0,Q} |  \cN_{Q}-\langle  \cN_{Q} \rangle_0  |^2 \big) & =\lambda^2 \tr ( Q^2 \Gamma_{0,Q}^{(1)} ) +\lambda^2 \tr ( Q \Gamma_{0,Q} ^{(1)} Q \Gamma_{0,Q} ^{(1)}  ) \nonumber
		\\ &\leq C \lambda^2 \tr ( Q^2 \big(\lambda Qh )^{-2} ) +C \lambda^2 \tr ( Q (\lambda Qh )^{-1} Q (\lambda Qh )^{-1} ) 
		\\ &\leq C \tr ( Q h^{-2} )  \leq C\sum_{j\in \bbZ^d : |j| >N } \lambda_j^{-2} \lesssim
		\begin{cases}
			N^{-2}, &d=2
			\\ N^{-1}, & d=3
		\end{cases}  
		\lesssim N^{-1}. \nonumber
	\end{align}
	We combine \eqref{L1:norm:lowersymbol/Gaussian12} and
	\eqref{bound:Gamma0:NQ-<NQ>} with the following bound for the free
	lower symbol (see, e.g., \cite[(3.74)]{LNZ26}):
	\begin{equation}\label{same NZZ}
		(	 \lambda \pi )^{-\tr[P]} \big\langle  \xi(u /\sqrt{\lambda}), \Gamma_{0,P} \xi(u /\sqrt{\lambda}) \big\rangle \dif u 
		\leq e^{C \lambda N^4\|Pu\|_{L^2}^2} \dif  \mu_{0,P}(u)= e^{ C \sqrt{\lambda} \|Pu\|_{L^2}^2} \dif  \mu_{0,P}(u)	.
	\end{equation}
	This bounds the second term on the right-hand side of
	\eqref{L1:norm:lowersymbol/Gaussian1} as follows:
	\begin{align}\label{second:term:L1:norm:lowersymbol/Gaussian1}
		&\frac{C \lambda^{\frac{1}{16}}}{\tr (\Gamma_{0} g(\lambda \cN^c ))}   \mathds 1_{\{|\normord{\|Pu\|_{L^2}^2}| \leq \cK \}} 	(	 \lambda \pi )^{-\tr[P]}  \big\langle  \xi(u /\sqrt{\lambda}), \Gamma_{0,P} \xi(u /\sqrt{\lambda}) \big\rangle \dif u  \nonumber
		\\ &\leq \frac{C\lambda^{\frac{1}{16}} \mathds 1_{\{ |\normord{\|Pu\|_{L^2}^2} | \leq \cK \}} 	  e^{ C \sqrt{\lambda}  \|Pu\|^2_{L^2}}   \dif \mu_{0,P}}{\tr (\Gamma_{0}g(\lambda \cN^c)) }  
		\leq  C \lambda^{\frac{1}{16}} e^{ C \sqrt{\lambda } N} \dif \mu_{0,P}  \leq C  \lambda^{\frac{1}{16}} \dif \mu_{0,P} .
	\end{align}
	In the last line, we used
	\eqref{lower:bound:for:tr(Gamma_0g(N))} and \eqref{<||Pu||2>mu0}.
	The latter gives $\|Pu\|_{L^2}^2 \leq \tr (Ph^{-1}) +\cK \lesssim N $
	on the cutoff event $\{|\normord{\|Pu\|_{L^2}^2} | \leq \cK\}$.

	We now turn to the first term on the right-hand side of \eqref{L1:norm:lowersymbol/Gaussian1}.
	The coherent-state expansion of the free state yields a weighted Poisson average over the particle-number sectors. Set $\bbH_{\lambda,0,P}:=\lambda\dif\Gamma(PhP)$
	on $\gF(P\gH)$, and denote its restriction to the
	$n$-particle sector by $\bbH^{(n)}_{\lambda,0,P}$. Thus,
	\begin{align}\label{coherent-state:decomposition}
		& ( \lambda \pi)^{-\tr[P]} \frac{ \mathds{1}_{\{ | \normord{\|Pu\|^2_{L^2}} | \leq\cK\}}}{\tr (\Gamma_{0}g (\lambda \cN^c ) ) }   \big\langle \xi(u/\sqrt{\lambda}), \Gamma_{0,P}g\big( \lambda \cN_P^c \big) \xi (u/\sqrt{\lambda})  \big\rangle \dif  u 
		\\ & =\frac{ ( \lambda \pi)^{-\tr[P]} \mathds 1_{\{ |\normord{\|Pu\|_{L^2}^2}| \leq \cK \}} e^{- \|Pu\|_{L^2}^2/\la}  }{\tr (\Gamma_{0}g(\lambda \cN^c)) \tr(e^{-\bbH_{\lambda,0,P}})} 
		\sum_{n=0}^\infty \frac{\|Pu\|_{L^2}^{2n}}{\la^n n!} g (\lambda n -\lambda \langle \cN_P \rangle_0) \left\lan \frac{(Pu)^{\otimes n}}{\|Pu\|_{L^2}^{n}}, e^{- \bbH_{\la,0,P}^{(n)}}\frac{(Pu)^{\otimes n}}{\|Pu\|_{L^2}^{n}} \right\ran \dif u , \nonumber
	\end{align}
	where $\bbH_{\la,0,P}^{(n)} = \la \sum_{j=1}^n (PhP)_j$ is the
	$n$-body kinetic Hamiltonian. We first write the last line for
	$ \|Pu\|_{L^2}>0$. If $ \|Pu\|_{L^2}=0$, the Poisson law has
	mean zero, so only the vacuum sector contributes and the same
	formula holds. The Peierls--Bogoliubov inequality
	$\langle x,e^Ax\rangle\geq e^{\langle x,Ax\rangle}$ for self-adjoint $A$ and normalized $x$ gives
	\begin{align*}
		\left\langle \frac{(Pu)^{\otimes n} }{\|Pu\|_{L^2}^n} ,e^{- \bbH_{\la,0,P}^{(n)}} \frac{(Pu)^{\otimes n} }{\|Pu\|_{L^2}^n}\right\rangle  \geq \exp \left(  - 	\left\langle \frac{(Pu)^{\otimes n} }{\|Pu\|_{L^2}^n} ,\bbH_{\la,0,P}^{(n)} \frac{(Pu)^{\otimes n} }{\|Pu\|_{L^2}^n}\right\rangle \right) = \exp \Big(-\frac{\lambda n}{\|Pu\|_{L^2}^2} \langle Pu,hPu \rangle \Big).
	\end{align*}
	Inserting this bound into \eqref{coherent-state:decomposition} and using $	\tr(e^{-\bbH_{\lambda,0,P}})=\prod_{|k|\leq N} \frac{1}{1-e^{-\lambda \lambda_k}}  $, we obtain
	\begin{align*}
		& ( \lambda \pi)^{-\tr[P]} \frac{ \mathds{1}_{\{ | \normord{\|Pu\|^2_{L^2}} | \leq\cK\}}}{\tr (\Gamma_{0}g (\lambda \cN^c ) ) }   \big\langle \xi(u/\sqrt{\lambda}), \Gamma_{0,P}g\big( \lambda \cN_P^c \big) \xi (u/\sqrt{\lambda})  \big\rangle \dif  u \nonumber
		\\ & \geq  \frac{  \prod_{|k|\leq N} \frac{1}{\lambda \pi}(1-e^{-\lambda\lambda_k}) }{\tr (\Gamma_{0}g(\lambda \cN^c))} \mathds 1_{\{ |\normord{\|Pu\|_{L^2}^2}| \leq \cK \}}  e^{- \|Pu\|_{L^2}^2/\la}  \nonumber
		\\ & \qquad \qquad \times \sum_{n=0}^\infty \frac{( \|Pu\|_{L^2}^2/\la  )^n}{n!} g (\lambda n -\lambda \langle \cN_P \rangle_0) \exp\Big(-\frac{\lambda n}{\|Pu\|_{L^2}^2} \langle Pu,hPu \rangle \Big) \dif u \nonumber
		\\ & =  \frac{  \prod_{|k|\leq N} \frac{1}{\lambda \pi}(1-e^{-\lambda\lambda_k}) }{\tr (\Gamma_{0}g(\lambda \cN^c))} \mathds 1_{\{ |\normord{\|Pu\|_{L^2}^2}| \leq \cK \}}  \mathbb{E} \Big[ g( \lambda \mathbf{X}_\la - \lambda \langle \cN_P \rangle_0 )  \exp \Big( -\frac{\lambda \mathbf{X}_\la}{\|Pu\|_{L^2}^2 }\langle u,PhPu \rangle \Big)  \Big] \dif u.
	\end{align*}
	For each fixed $u$, $\mathbf X_\lambda$ is Poisson with mean
	$\lambda^{-1}\|Pu\|_{L^2}^2$. We use its variance to bound the
	difference between the rescaled particle number and the classical
	mass. The estimate
	\begin{align*}
		\bigg| \frac{\lambda \mathbf{X}_\la}{\|Pu\|_{L^2}^2 }\lan u,PhPu \ran - \langle u,PhPu \rangle \bigg| \leq (1+4\pi^2 N^2) | \lambda \mathbf{X}_\la - \|Pu\|_{L^2}^2  |,
	\end{align*}
	together with $e^{-x}\geq1-x$ for $x\geq0$, gives
	\begin{align*}
		&	\mathds 1_{\{ |\normord{\|Pu\|_{L^2}^2} |\leq \cK \}}  \mathbb{E} \Big[ g( \lambda \mathbf{X}_\la - \lambda \langle \cN_P \rangle_0 )   \exp  \Big( -\frac{\lambda \mathbf{X}_\la}{\|Pu\|_{L^2}^2 }\langle u,PhPu \rangle \Big)  \Big]
		\\ &\geq g ( \normord{\|Pu\|_{L^2}^2}  )  e^{-\langle u,PhPu \rangle}- \mathds 1_{\{ |\normord{\|Pu\|_{L^2}^2} | \leq \cK \}}   \|g\|_{L^\infty} (1+4\pi^2 N^2) \mathbb{E} \big|  \lambda \mathbf{X}_\la - \|Pu\|_{L^2} ^2 \big| e^{-\langle u,PhPu \rangle} 
		\nonumber				
		\\ & \qquad \qquad - \mathds 1_{\{ |\normord{\|Pu\|_{L^2}^2}| \leq \cK \}}    \|g'\|_{L^\infty} \mathbb{E} \Big(\big|  \lambda \mathbf{X}_\la - \|Pu\|_{L^2} ^2 \big|  + \big| 	 \lambda  \langle \cN_P \rangle_0  - \langle \|Pu\|_{L^2}^2 \rangle_{\mu_0}   \big|  \Big)e^{-\langle u,PhPu \rangle} \nonumber
		\\ & \geq  g ( \normord{\|Pu\|_{L^2}^2}  )  e^{-\langle u,PhPu \rangle}-C  \mathds 1_{\{ |\normord{\|Pu\|_{L^2}^2}| \leq \cK \}}   (1+N^2)\la^{\frac12}  \|Pu\|_{L^2} e^{-\langle u,PhPu \rangle}  -C \la N^3     e^{-\langle u,PhPu \rangle} 
		\\ &\geq  g ( \normord{\|Pu\|_{L^2}^2}  )  e^{-\langle u,PhPu \rangle}-C \lambda^{\frac18}    e^{-\langle u,PhPu \rangle}.  \nonumber
	\end{align*}
	The second inequality uses the centering estimate \eqref{bound:lambdaNP-PuL2} and the Poisson variance identity:
	\begin{align*}
		\mathbb{E} |  \lambda \mathbf{X}_\la - \|Pu\|_{L^2} ^2 |  \leq \la  	\big(\mathbb{E} |  \mathbf{X}_\la - \la^{-1}\|Pu\|_{L^2} ^2 |^2  \big)^{1/2} \leq \la^{\frac12}  \|Pu\|_{L^2}.
	\end{align*} 
	On the classical cutoff event, $\|Pu\|_{L^2}^2\leq\tr(Ph^{-1})+\cK\lesssim N$. The errors are therefore of order $\lambda^{1/2}N^{5/2}=\lambda^{3/16}$ and $\lambda N^3=\lambda^{5/8}$, respectively. Both are $O(\lambda^{1/8})$. Substituting these estimates into \eqref{coherent-state:decomposition} gives
	\begin{align*}
		( \lambda \pi)^{-\tr[P]} &\frac{ \mathds 1_{\{ |\normord{\|Pu\|^2_{L^2}} | \leq \cK \}}}{\tr (\Gamma_{0}g (\lambda \cN^c ) ) }   \big\langle \xi(u/\sqrt{\lambda}), \Gamma_{0,P}g\big( \lambda \cN_P^c \big) \xi (u/\sqrt{\lambda})  \big\rangle \dif  u 
		\\ & \geq  \frac{  \prod_{|k| \leq N} \frac{1}{\lambda \lambda_k}(1-e^{-\lambda\lambda_k }) }{\tr (\Gamma_{0}g(\lambda \cN^c))} g ( \normord{\|Pu\|_{L^2}^2}  )  \bigg( \prod_{|k| \leq N}   \frac{\lambda_k}{\pi} \bigg)e^{-\langle u,PhPu \rangle} \dif u
		\\ &\qquad -  \frac{ C \lambda^{\frac18}   }{\tr(\Gamma_0g(\lambda \cN^c))}    \prod_{|k| \leq N}  \frac{1}{\lambda \lambda_k}(1-e^{-\lambda \lambda_k})  \bigg( \prod_{|k| \leq N}   \frac{\lambda_k}{\pi} \bigg) e^{-\langle u,PhPu \rangle} \dif u \nonumber
		\\ & \geq \big( 1-C\lambda^{\frac14}\big) \frac{g(\normord{\|Pu\|_{L^2}^2} )}{\tr (\Gamma_0 g(\lambda \cN^c))}  \dif \mu_{0,P}(u)  - C\lambda^{\frac18} \dif \mu_{0,P}(u).
	\end{align*}
	The last step uses \cite[(9.15)]{LNR21}, together with Bernoulli's inequality and $N= \lambda^{-\frac18}$ to obtain
	\begin{align*}
		1\geq 	\prod_{|k|\leq N} \frac{1-e^{-\lambda \lambda_k}}{\lambda \lambda_k}  \geq \prod_{|k|\leq N} \left( 1- \frac{\lambda \lambda_k}{2}\right) \geq 1-\sum_{|k|\leq N} \frac{\lambda \lambda_k}{2} \geq 1- C \lambda N^5 \geq 1- C \lambda^{\frac14}.
	\end{align*}
	Combining this bound with \eqref{L1:norm:lowersymbol/Gaussian1}, \eqref{second:term:L1:norm:lowersymbol/Gaussian1}, \eqref{convergence:finite:cutoff}, \eqref{remove:cutoff:quantum} and  \eqref{lower:bound:for:tr(Gamma_0g(N))}, we obtain
	\begin{align}\label{lowersymbol-Gaussianmeasure}
		( \mu_{P,0}^{\lambda}&-\mu^g_{0,P})_-(u)  \leq \frac{\big|\int g(\normord{\|Pu\|_{L^2}^2}  ) \dif \mu_{0}(u)-\tr(\Gamma_0 g(\lambda \cN^c))\big|}{\tr (\Gamma_0g(\lambda \cN^c))} \mu^g_{0,P}(u)  \nonumber
		\\ &\qquad \qquad \qquad+C \lambda^{\frac14}  \frac{\int g(\normord{\|Pu\|_{L^2}^2}  )  \dif \mu_{0}(u)}{\tr (\Gamma_0g(\lambda \cN^c)) } \mu^g_{0,P}(u)
		+C\lambda^{\frac{1}{16}}  \mu_{0,P}(u)  \nonumber
		\\ & \lesssim \Big|\int g(\normord{\|Pu\|_{L^2}^2}  ) \dif \mu_{0}(u)-\tr(\Gamma_{0,P} g(\lambda \cN_P^c))\Big| \mu^g_{0,P}(u)  \nonumber
		\\&\quad + \Big| \tr(\Gamma_{0,P} g(\lambda \cN_P^c))- \tr(\Gamma_{0} g(\lambda \cN^c))\Big| \mu^g_{0,P}(u)   \nonumber
		+ \lambda^{\frac14} \mu^g_{0,P}(u)+ \lambda^{\frac{1}{16}} \mu_{0,P}(u)  \nonumber
		\\ & \lesssim \lambda^{\frac{1}{16}}  \mu^g_{0,P}(u) +\lambda^{\frac{1}{16}} \mu_{0,P}(u).
	\end{align}
	In \eqref{lowersymbol-Gaussianmeasure}, each measure denotes its
	density, and $(\mu^\lambda_{P,0}-\mu^g_{0,P})_-$ denotes the
	negative part of the difference. Both densities integrate to one,
	so the positive and negative parts have the same integral. Hence
	\begin{equation*}
		\int  | \mu_{P,0}^{\lambda}-\mu^g_{0,P}  | = 2 \int ( \mu_{P,0}^{\lambda}-\mu^g_{0,P}  )_{-}  \leq C\lambda^{\frac{1}{16}}.
	\end{equation*}
	This proves \eqref{L1:norm}.
\end{proof}

\subsection{Exponential moments and completion of the lower bound}\label{subsec:4.4}
We complete the proof by comparing the exponential integral in
\eqref{variational:principle:lower:bound1} under the free lower symbol
and the cutoff Gaussian measure. We apply Cauchy--Schwarz to the
$L^1$-bound and exponential second-moment bounds. The stabilizer
bounds the growth of the moment under the lower symbol so that
the comparison error tends to zero. We then remove the quantum
stabilizer using \eqref{eq:partition:stabilizer:comparison}.
Lemma~\ref{lemma:L1:norm:lowersymbol/Gaussian} and
$\widetilde\cW_P\leq\cW_P$ give
\begin{align}\label{Holder:variation}
	\int   e^{ \widetilde{\cW}_P  }  \dif \mu_{P,0}^\lambda & \leq 		\int   e^{ \widetilde{\cW}_P} \dif   \mu^g_{0,P}+ \int   e^{  \widetilde{\cW}_P} | \dif   \mu_{P,0}^{\lambda}-  \dif   \mu^g_{0,P}|  \nonumber
	\\ & \leq  	\int    e^{ \widetilde{\cW}_P} \dif   \mu^g_{0,P}+ 	\bigg[ \int    e^{ 2 \widetilde{\cW}_P  } | \dif   \mu_{P,0}^{\lambda}-  \dif   \mu^g_{0,P}|  \bigg]^{\frac12}  \|\mu_{P,0}^{\lambda}-   \mu^g_{0,P} \|_{L^1}^{\frac12} \nonumber
	\\ &   \leq 	\int   e^{ \cW_P} \dif   \mu^g_{0,P}+ 	 C \lambda^{\frac{1}{32}} 	\bigg[ \int    e^{2\widetilde{\cW}_P }  \dif   \mu_{P,0}^{\lambda}+\int  e^{2\widetilde{\cW}_P }     \dif   \mu^g_{0,P} 	\bigg]^{\frac12} .
\end{align}
We bound the moment under the cutoff Gaussian measure uniformly and
allow the moment under the lower symbol to grow slowly. For the
first bound, we use the cutoff exponential estimate
\eqref{uniform:cutoff:bound} from Appendix~\ref{sec:appendix:B}.
For all sufficiently large $N$,
\begin{align}\label{uniform:exp:bound1}
	\int   e^{2\widetilde{\cW}_P }   \dif   \mu^g_{0,P} \leq  \frac{ C \int \mathds 1_{\{ |\normord{\|P u\|_{L^2}^2}|  \leq \cK\}}   e^{2\cW_P }   \dif   \mu_{0,P} }{\int g(\normord{\|P u\|_{L^2}^2}) \dif \mu_{0,P}} \leq O(1).
\end{align}
The denominator converges to the strictly positive quantity in
\eqref{lower:bound:for:integral:g(Pu)}. To bound the moment under
the lower symbol on all of $P\gH$, we combine the operator estimate
\eqref{L1:norm:lowersymbol/Gaussian12}, the Gaussian comparison
\eqref{same NZZ}, and the lower bound
\eqref{lower:bound:for:tr(Gamma_0g(N))} for the normalizing constant.
Since $g$ is bounded, we have
\begin{align}\label{bound:lower:symbol}
	\dif  \mu_{P,0}^{\la }(u)&= ( \lambda \pi )^{-\tr[P]} \frac{ 1}{\tr (\Gamma_{0}g (\la\cN^c ) ) }   \big\lan \xi(u/\sqrt{\la}) , \tr_{\gF(Q\gH)}(\cU \Gamma_0 g(\la\cN^c) \cU^*) \xi(u/\sqrt{\la})  \big\ran \dif u 
	\\ & \leq  C  ( \la \pi )^{-\tr[P]} \big\lan \xi(u/\sqrt{\la}) , ( \Gamma_{0,P} g(\la \cN_P^c) +\la^{\frac{1}{16} } \Gamma_{0,P} ) \xi(u/\sqrt{\la})  \big\ran \dif u \nonumber
	\\ & \leq  C e^{C \sqrt{\la} \|Pu\|_{L^2}^2} \dif  \mu_{0,P}(u) \leq C e^{ C\sqrt{\la} |\normord{ \|Pu\|_{L^2}^2} |} e^{ C\sqrt{\la} \tr(Ph^{-1})}  \dif  \mu_{0,P}(u) \leq C e^{C \sqrt{\la} |\normord{ \|Pu\|_{L^2}^2} |}   \dif  \mu_{0,P}(u), \nonumber
\end{align}
where in the last inequality we used $\sqrt{\la}\tr(Ph^{-1}) \lesssim \sqrt{\la} N \leq 1 $.
Consequently, \eqref{bound:lower:symbol} yields, with $N=\lambda^{-1/8}$,
\begin{align*}
	\int    e^{2\widetilde{\cW}_P(u) }  \dif   \mu_{P,0}^{\lambda} & \leq C 	\int  e^{2\widetilde{\cW}_P (u) + C \sqrt{\lambda} |\normord{ \|Pu\|_{L^2}^2} |} \dif  \mu_{0,P}(u) .
\end{align*}
The superquadratic stabilizer controls both a quadratic mass term
and the additional linear term in the exponent. We use the elementary
bound, valid for $A,a>0$ and $\sigma>2$,
\begin{align*}
	\sup_{x\geq0}
	\left(	2Ax^2-\frac{2a}{1+\delta}x^\sigma
	\right) \leq
	C_\sigma A^{\frac{\sigma}{\sigma-2}}
	a^{-\frac{2}{\sigma-2}},
	\qquad 0<\delta<1 .
\end{align*}
Take $a=|\log\lambda|^{-1/64}$, $\sigma=33/16$, and
$\delta=\lambda^{1/64}$. We combine this bound with
$C\sqrt\lambda\,x\leq Ax^2+C^2\lambda/(4A)$ for $x\geq0$.
Since $\sigma/(\sigma-2)=33$ and $2/(\sigma-2)=32$, we obtain,
for every $A>0$,
\begin{align*}
	2\widetilde{\cW}_P(u) + C \sqrt{\lambda} |\normord{ \|Pu\|_{L^2}^2} |& = 2\cW_P(u) -\frac{2|\log \la|^{-1/64}}{1+\la^{1/64}} \big| \normord{\|Pu\|_{L^2}^2}\big|^{33/16} +C \sqrt{\lambda} \big|\normord{ \|Pu\|_{L^2}^2} \big|
	\\ &\leq   2\cW_P(u) -2A \big| \normord{\|Pu\|_{L^2}^2}\big|^2+C A^{33}
	|\log \la|^{1/2}+ A \big| \normord{\|Pu\|_{L^2}^2}\big|^2 +C\la A^{-1}.
\end{align*}
Choose $A=2A(2)$, where $A(2)$ is the constant in
Proposition~\ref{pro:uniform:exponential} for $q=2$.
We can then apply \eqref{uniform:L2taming:bound} to the remaining
integral. For sufficiently small $\lambda$,
\begin{align}\label{uniform:exp:bound2}
	\int  e^{2\widetilde{\cW}_P(u)  }  \dif  \mu^\la_{P,0}(u) & \leq Ce^{C \la A^{-1}} e^{C| \log \la|^{1/2} A^{33}}  	\int e^{2\cW_P(u) -2A(2) | \normord{\|Pu\|_{L^2}^2}|^2 }  \dif  \mu_{0,P}(u) \nonumber 
	\\ &\leq C e^{|\log \la|^{\frac12} C A^{33}}  \lesssim
	\la^{-\frac{1}{32}}.
\end{align}
Substituting \eqref{uniform:exp:bound1} and \eqref{uniform:exp:bound2} into \eqref{Holder:variation}, we obtain, for all sufficiently small $\la>0$,
\begin{align*}
	\int  e^{ \widetilde{\cW}_P   }  \dif \mu_{P,0}^\lambda \leq 	 \int  e^{ \cW_P } \dif   \mu^g_{0,P}+C (1+ \la^{-\frac{1}{32}} )^{\frac12}\lambda^{\frac{1}{32}} \leq  \int  e^{ \cW_P} \dif   \mu^g_{0,P} + O ( \lambda^{\frac{1}{64}} ).
\end{align*}
We finally remove the quantum stabilizer using \eqref{eq:partition:stabilizer:comparison}. The preceding weight comparison and \eqref{variational:principle:lower:bound1} give
\begin{align}\label{final:lower:bound}
	-\log  \frac{\cZ^g_{\lambda}}{\mathcal{Z}^g_{0}} &  \geq 	-\log  \frac{\widetilde{\cZ}^g_{\lambda}}{\mathcal{Z}^g_{0}} -O(|\log\lambda|^{-\frac{1}{64}} )  \geq  
	- \log \Big(  \int  e^{ \widetilde{ \cW}_P(u) }  \dif \mu_{P,0}^\lambda (u) \Big)-O(|\log\lambda|^{-\frac{1}{64}} )  \nonumber
	\\ & \geq - \log \Big(  \int  e^{ \cW_P} \dif   \mu^g_{0,P}  \Big)  - \log \Big( 1 + \frac{ C \lambda^{1/64} }{ \int  e^{ \cW_P} \dif   \mu^g_{0,P}} \Big) -O(|\log\lambda|^{-\frac{1}{64}} )   \nonumber
	\\  & \geq - \log \Big(  \int  e^{\cW_P} \dif   \mu^g_{0,P}  \Big)  -O(|\log\lambda|^{-\frac{1}{64}} )   .
\end{align}
 The integral in the denominator is at least one, since $\cW_P\geq0$ and
$\mu^g_{0,P}$ is a probability measure. Using $\log(1+t)\leq t$
for $t\geq0$, we bound the additional term by $O(\lambda^{1/64})$,
which is also $O(|\log\lambda|^{-1/64})$.
This proves Proposition~\ref{prop:lower bound}.

		\section{Free-energy upper bound}\label{sec:upper:bound}
We now prove the upper bound for the relative free energy. The following is our main result in this section.
\begin{proposition}\label{prop:upper:bound}
	Let $\cZ_\la^g$ be the interacting partition function in \eqref{def:interacting:gibbs_state} and $\cZ_0^g$ the free partition function in \eqref{def:cutoff:free:Gibbs:state}, with the cutoff $g$ satisfying Assumption~\ref{assum:cutoff}. Then, for all sufficiently small $\lambda>0$,
	\begin{align}\label{ineq:upper:bound}
		-\log  \frac{\cZ^g_\la }{\cZ^g_0} \leq -\log \Big( \int e^{ \cW(u) } \dif \mu^g_{0} (u)\Big) + O(\la^{ \frac{1}{16}}),
	\end{align}
	where $\mu_0^g$ is the cutoff Gaussian measure defined in \eqref{def:truncated:Gaussian:measure}.
\end{proposition}
We begin with the exact coherent-state decomposition of the free state. We split it into particle-number sectors and incorporate the renormalized cutoff to obtain a mixture representation of the cutoff free state. We then multiply the mixing measure by the exponential of
the interaction expectation. The interaction term
in the variational functional then cancels with the corresponding
term in the classical relative entropy. We compare the quantum and
classical relative entropies using the second Berezin--Lieb inequality:
the quantum relative entropy of two mixtures over the same family of states is bounded above by
the classical relative entropy of their mixing measures.

\begin{lemma}\label{lemma:upper-symbol:relative-entropy}
	Let $\mathfrak{M}$ be a separable metric space and $\mathfrak{K}$ a separable Hilbert space. Suppose $x\mapsto n_x$ is a continuous map from $\mathfrak M$ into the unit sphere $S\mathfrak K:=\{u\in\mathfrak K:\|u\|=1\}$. For a state $\Gamma$ on $\mathfrak{K}$, a probability measure $\nu$ on $\mathfrak{M}$ is called an \emph{upper symbol} of $\Gamma$ if
	\begin{align*}
		\Gamma=\Gamma_{\nu} = \int_{\mathfrak{M}} | n_x  \ran  \lan n_x | \dif \nu(x) .
	\end{align*}
	The integral is well defined in the space of trace-class operators,
	since the integrand is continuous in trace norm and has trace norm
	one. For any two probability measures $\nu, \nu'$ on $\mathfrak{M}$,
	\begin{align}\label{eq:Berezin-lieb:type2}
		\cH(\Gamma_\nu, \Gamma_{\nu'}) \leq \cH_{\mathrm{cl}}(\nu, \nu').
	\end{align}
\end{lemma}
This follows from the data-processing inequality for quantum relative
entropy \cite[Theorem~1]{Lin75}, applied to the map from a mixing
measure to its quantum state. For proofs, see
\cite[Appendix B]{Lia26a} and \cite[Section~4.6, Lemma~5]{Shi24}.
Using Lemma~\ref{lemma:upper-symbol:relative-entropy}, we prove
Proposition~\ref{prop:upper:bound} in two parts. In
Subsection~\ref{subsec:3.1}, we construct the trial state and use
Lemma~\ref{lemma:upper-symbol:relative-entropy} to reduce the upper
bound to an estimate of its normalizing constant. In
Subsection~\ref{subsec:upper:partition:comparison}, we compare this
constant with the classical integral in \eqref{ineq:upper:bound}. This
separates two errors: one from the conditional Poisson fluctuations of the
particle number and another from the regularization of the free field.

	\subsection{Construction of the trial state}\label{subsec:3.1}	
We first use the coherent-state representation of the free state to rewrite \eqref{def:free:Gibbs:state} as a mixture of product states.
Let $\mu_{\mathcal D_\la}$ be the centered, gauge-invariant Gaussian measure on $\gH$ with covariance operator
\begin{align*}
	\mathcal D_\la=\la(e^{\la h}-1)^{-1}.
\end{align*}
Since $\sum_j\lambda(e^{\lambda\lambda_j}-1)^{-1}\lesssim \la^{-1}<\infty$ for every fixed $\lambda>0$, $\mathcal D_\lambda$ is trace class and $\mu_{\mathcal D_\lambda}$ is supported on $\gH$. The eigenvalue estimate in Lemma~\ref{eigenvalue:bound1} also gives
\begin{align*}
	\|\mathcal D_\lambda-h^{-1}\|_{\gS^2}^2=\sum_{j\in\bbZ^d}\left| \lambda(e^{\lambda\lambda_j}-1)^{-1}-\lambda_j^{-1}\right|^2\longrightarrow0, \qquad  \la \to 0.
\end{align*}
Thus, $\mu_{\mathcal D_\lambda}$ is a regularized approximation of the Gaussian measure $\mu_0$. Using the coherent-state representation of the free state (see, e.g., \cite[Lemma 6.2]{Lia26a}) 
and expanding the coherent vectors into particle-number sectors,
we obtain
\begin{align*}
	\Gamma_0=	\int_{\gH}
	\big|\xi(u/\sqrt{\la})\big\rangle
	\big\langle\xi(u/\sqrt{\la})\big|
	\dif\mu_{\mathcal D_\la}(u) =
	\int_{\gH}\sum_{n,m\ge0}
	e^{-\|u\|_{L^2}^2/\la}
	\frac{\la^{-(n+m)/2}}{\sqrt{n!\,m!}}
	\big|u^{\otimes n}\big\rangle
	\big\langle u^{\otimes m}\big|
	\dif\mu_{\mathcal D_\la}(u).
\end{align*}
Here each particle-number block is extended by zero to the full Fock space. 
Since both $\mu_{\mathcal D_\la}$ and
$u\mapsto e^{-\|u\|_{L^2}^2/\la}$ are invariant under
$u\mapsto e^{i\theta}u$, we have, for every $\theta\in\mathbb R$,
\begin{align*}
	&\int_{\gH}
	e^{-\|u\|_{L^2}^2/\la}
	\big|u^{\otimes n}\big\rangle
	\big\langle u^{\otimes m}\big|
	\,\dif\mu_{\mathcal D_\la}(u) =
	e^{i(n-m)\theta}
	\int_{\gH}
	e^{-\|u\|_{L^2}^2/\la}
	\big|u^{\otimes n}\big\rangle
	\big\langle u^{\otimes m}\big|
	\,\dif\mu_{\mathcal D_\la}(u).
\end{align*}
For $n\ne m$, we choose $\theta$ such that
$e^{i(n-m)\theta}\ne1$. Thus, all the off-diagonal particle-number blocks vanish and we obtain
\begin{align*}
	\Gamma_0& =
	\int_{\gH}
	\sum_{n\ge0}
	e^{-\|u\|_{L^2}^2/\la}
	\frac{\la^{-n}}{n!}
	\big|u^{\otimes n}\big\rangle
	\big\langle u^{\otimes n}\big|
	\,\dif\mu_{\mathcal D_\la}(u)
	= \int_{\gH} \sum_{n\ge0} \big| v_u^{\otimes n} \big\rangle \big\langle v_u^{\otimes n} \big| e^{-\|u\|_{L^2}^2/\la} \frac{(\|u\|_{L^2}^2/\la)^n}{n!}  \dif \mu_{\mathcal D_\la}(u).
\end{align*}
For $u\neq0$, set $v_u=u/\|u\|_{L^2}$. When $u=0$, only the vacuum sector contributes, so the choice of $v_0$ cannot affect the representation. Hence, we fix a unit vector $v_0\in\gH$ when $u=0$. We write $v_u^{\otimes0}$ for the vacuum vector. Define a joint probability measure on $\gH \times \mathbb N_0$ by
\begin{align*}
	\dif \mathbb P_{0,\la}(u,\{n\})	=	e^{-\|u\|_{L^2}^2/\la}
	\frac{(\|u\|_{L^2}^2/\la)^n}{n!} \dif\mu_{ \mathcal D_\la}(u).
\end{align*}
Under $\mathbb P_{0,\la}$, the field $u$ has law $\mu_{\mathcal D_\la}$ and, given $u$, the particle number $n$ obeys the Poisson distribution with mean $\|u\|_{L^2}^2/\la$.
Thus, the free Gibbs state equals
\begin{align*}
	\Gamma_0= \int_{\gH\times\mathbb N_0}	\big|v_u^{\otimes n} 
	\big\ran 	\big\lan v_u^{\otimes n}\big|	\dif\mathbb P_{0,\la}(u,\{n\}).
\end{align*}
This is a trace-class operator on the full Fock space. On the $n$-particle sector $\gH^{\otimes_s n}$, the number operator acts as multiplication by $n$. Therefore
$	g(\la\cN^c) = \bigoplus_{n\ge0} g\big(\la(n-\lan \cN \ran_0)\big)
\mathds{1}_{\gH^{\otimes_s n}}$ and we have
\begin{align*}
	\Gamma_0	g(\la \cN^c)=  \int_{\gH\times\mathbb N_0}  \big| v_u^{\otimes n} \big\rangle \big\langle v_u^{\otimes n} \big|g(\la (n-\langle \cN \rangle_0)) 	\dif \mathbb{P}_{0,\la}(u,\{n\}).
\end{align*}
Taking the trace gives
\begin{align*}
	\tr \big[	\Gamma_0	g(\la \cN^c)\big]=\int_{\gH\times\mathbb N_0}  g(\la (n-\langle \cN \rangle_0))  \dif \mathbb{P}_{0,\la}(u,\{n\}) .
\end{align*}
By \eqref{lower:bound:for:tr(Gamma_0g(N))}, the normalizing constant is bounded away from zero for sufficiently small $\lambda$. We can therefore define the cutoff probability measure
\begin{align*}
	\dif \mathbb{P}^g_{0,\la}(u,\{n\}):= \frac{1}{\tr \big[	\Gamma_0	g(\la \cN^c)\big]} g(\la (n-\langle \cN \rangle_0)) 	\dif \mathbb{P}_{0,\la}(u,\{n\}) .
\end{align*}
We conclude that the cutoff free state can be written as
\begin{align}\label{represetation:Gamma0g}
	\Gamma_0^g =\frac{	\Gamma_0	g(\la \cN^c)}{\tr \big[	\Gamma_0	g(\la \cN^c)\big]} = \int_{\gH\times\mathbb N_0} \big| v_u^{\otimes n} \big\rangle \big\langle v_u^{\otimes n} \big| 	\dif \mathbb{P}^g_{0,\la}(u,\{n\}).
\end{align}
To construct the trial state, we keep the map
$(u,n)\mapsto|v_u^{\otimes n}\rangle\langle v_u^{\otimes n}|$ in
\eqref{represetation:Gamma0g} fixed and change the mixing measure.
We multiply this measure by the exponential of the interaction
expectation in each product state. After applying the second
Berezin--Lieb inequality, the interaction terms will cancel, leaving
only the negative logarithm of the new normalizing constant.

To compute this weight, let $A$ be a bounded one-body operator,
$v$ a normalized vector, and $c\in\mathbb C$. Expanding
$\dif\Gamma(A)=\sum_{i=1}^n A_i$ on the product state gives
\begin{align*}
	\langle v^{\otimes n},|\dif \Gamma(A)-c|^2v^{\otimes n}\rangle
	=n(n-1)|\langle v,Av\rangle|^2+n \langle v,A^*Av\rangle
	-2n\operatorname{Re}(\bar{c} \langle  v, Av\rangle )+|c|^2.
\end{align*}
Taking $A=e_k$, so that $A^*A=1$, and $c=\delta_{k=0}\langle\cN\rangle_0$, we obtain the interaction weight
\begin{align*}
	\cW_\la(u, n): =\lan v_u^{\otimes n}  ,\bbW_{\la,n }  v_u^{\otimes n}  \rangle = \frac{\la^2}{2}  \sum_{k\in \bbZ^d}\widehat{w}(k) \bigg[   \frac{n(n-1) }{\|u\|_{L^2}^4} \big| \lan u, e_k u\ran \big|^2
	+n -2n  \delta_{k=0} \lan \cN \rangle_0 +\delta_{k=0}   \left(  \lan \cN \ran_0 \right)^2 \bigg].
\end{align*}
At $u=0$, we define the weight by its product-state expectation. This choice does not affect the integrals, since $\mu_{\mathcal D_\lambda}(\{0\})=0$. The normalizing constant is
\begin{align*}
	\mathscr Z_\lambda^g:=\int_{\gH\times\N_0}e^{\cW_\lambda(u,n)}\,\dif\mathbb P_{0,\lambda}^g(u,\{n\})
	=\frac{\int_{\gH\times\N_0}e^{\cW_\lambda(u,n)}g(\lambda(n-\langle\cN\rangle_0))\,\dif\mathbb P_{0,\lambda}(u,\{n\})}{\tr[\Gamma_0g(\lambda\cN^c)]}.
\end{align*}
Using \eqref{represetation:Gamma0g} and the Peierls--Bogoliubov
inequality $\langle x,e^Ax\rangle \geq 
e^{\langle x,A x\rangle}$ for normalized $x$, we obtain
\begin{align}\label{L:lambdag}
	1\leq 	\mathscr{Z}^g_\la &  \leq  \int_{\gH \times \N_0} \langle v_u^{\otimes n}  , e^{\bbW_{\lambda,n }  } v_u^{\otimes n}  \rangle \dif \mathbb{P}^g_{0,\la}(u,\{n\}) =\frac{\tr[e^{\bbW_\lambda}\Gamma_0g(\lambda\cN^c)]}{\tr[\Gamma_0g(\lambda\cN^c)]}<\infty.
\end{align} 
The lower bound follows from $\bbW_\lambda\geq0$. The upper bound
is finite by Proposition~\ref{Quantum:exp:inte}
and \eqref{lower:bound:for:tr(Gamma_0g(N))}. We define the weighted
upper symbol as the following probability measure on $\gH \times \N_0$:
\begin{align*}
	\dif \mathbb{Q}^g_{\la}(u,\{n\}):= \frac{1}{	\mathscr{Z}_\la^g }  e^{\cW_\la(u, n) }	\dif \mathbb{P}^g_{0,\la}(u,\{n\}) .
\end{align*}
We define the trial state using this upper symbol:
\begin{align}\label{def:trial:state}
	\Gamma_{\mathrm{ts}}:=\int_{\gH \times \N_0}   \big| v_u^{\otimes n} \big\rangle \big\langle v_u^{\otimes n} \big|  	\dif \mathbb{Q}^g_{\la}(u,\{n\}).
\end{align}
Both mixing measures give zero mass to $u=0$, so we apply the second Berezin--Lieb inequality on $(\gH\setminus\{0\})\times\N_0$, with target space $\gF(\gH)$. The map $(u,n)\mapsto v_u^{\otimes n}$ is continuous on this space, where $\N_0$ carries the discrete topology. Thus the hypotheses of Lemma~\ref{lemma:upper-symbol:relative-entropy} are satisfied, and \eqref{represetation:Gamma0g} and \eqref{def:trial:state} give
\begin{align}\label{relative:entropy:inequality}
	\cH (\Gamma_\ts, \Gamma_0^g) \leq \cH_{\mathrm{cl}}(\mathbb{Q}_\la^g,\mathbb{P}_{0,\la}^g) .
\end{align}
The Radon--Nikodym derivative of $\mathbb Q_\lambda^g$ with respect to $\mathbb P_{0,\lambda}^g$ is $(\mathscr Z_\lambda^g)^{-1}e^{\cW_\lambda}$. Consequently,
\begin{align*}
	\cH_{\mathrm{cl}}(\mathbb{Q}_\la^g,\mathbb{P}_{0,\la}^g)  = -\log \mathscr{Z}_{\la}^g  +  \int_{\gH \times \N_0}   \cW_\la(u, n) \dif \mathbb{Q}^g_{\la}(u,\{n\}) 
	= -\log \mathscr{Z}_{\la}^g + \tr_{\gF(\gH)} ( \bbW_\lambda	\Gamma_{\mathrm{ts}} ).
\end{align*}
We apply the variational principle
\eqref{variational:principle:quantum} and cancel the interaction terms:
\begin{align}\label{upper:bound:to:finite:dimension}
	- \log  \frac{\cZ^g_{\lambda}}{\cZ^g_0} & \leq \cH ( 	\Gamma_{\mathrm{ts}} ,	\Gamma^g_0 ) - \tr_{\gF(\gH)} ( \bbW_\lambda	\Gamma_{\mathrm{ts}} ) \leq \cH_{\mathrm{cl}}(\mathbb{Q}_\la^g,\mathbb{P}_{0,\la}^g)- \tr_{\gF(\gH)} ( \bbW_\lambda	\Gamma_{\mathrm{ts}} )  =-\log \mathscr{Z}_{\la}^g .
\end{align}

\subsection{Quantitative comparison of the partition functions}\label{subsec:upper:partition:comparison}
It remains to compare the normalizing constant of the weighted upper
symbol with the classical integral in \eqref{ineq:upper:bound}.
We first compare the unnormalized quantities. Both can be written
as expectations on the same Gaussian--Poisson probability space.
We will prove
\begin{align}\label{comparison:Llambdag-Lg}
	\left|\mathscr Z_\lambda^g \tr[\Gamma_0g(\lambda\cN^c)]
	-\int e^{\cW(u)}g(\normord{\|u\|_{L^2}^2})\,\dif\mu_0(u)\right|\lesssim\lambda^{1/8}.
\end{align}
Together with the comparison of the free cutoff normalizing
constants in Appendix~\ref{sec:appendix A}, this proves
Proposition~\ref{prop:upper:bound}. We first bound the Poisson
fluctuation around the mass of the regularized field and then compare
the regularized and limiting fields. We use the same Gaussian
coordinates for both fields, together with the conditional Poisson
law from the coherent-state representation.
Let $(\Omega, \nu)$ be the Gaussian probability
space and $g_j$ be the independent
standard complex Gaussian coordinates defined in Subsection~\ref{sec:classical:model}. Let
$c_{\lambda,j}=\lambda(e^{\lambda\lambda_j}-1)^{-1}$ be the
eigenvalues of $\mathcal D_\lambda$. We define the regularized and
limiting fields on this space by
\begin{align}\label{def:Ulambda}
	U_\la(\omega) = \sum_{j\in \bbZ^d} \sqrt{c_{\la,j}} g_j(\omega)e_j , \qquad U(\omega)=\sum_{j\in\bbZ^d}\lambda_j^{-1/2}g_j(\omega)e_j.
\end{align}
The series defining $U$ converges in $H^{-s}(\mathbb T^d)$ for $s>(d-2)/2$ and has law $\mu_0$. Note that $U_\lambda\in L^2(\mathbb T^d)$ almost surely for fixed $\lambda>0$, since

\begin{align}\label{trace:Clambda}
	\mathbb E_{\nu} \big[ \| U_\la(\omega) \|_{L^2}^2\big]=\sum_{j \in \bbZ^d}  c_{\la,j}=\sum_{j \in \bbZ^d} \frac{\la}{e^{\la \la_j}-1}=\la \langle \cN \rangle_0 <\infty .
\end{align}
We define the Wick quantities for the regularized field by subtracting their own Gaussian means:
\begin{align*}
	\normord{\|U_\lambda\|_{L^2}^2}=\|U_\lambda\|_{L^2}^2-\lambda\langle\cN\rangle_0,\qquad
	\cW(U_\lambda)=\frac12\sum_{k\in\bbZ^d}\widehat w(k)\left|\langle U_\lambda,e_kU_\lambda\rangle-\delta_{k=0}\lambda\langle\cN\rangle_0\right|^2.
\end{align*}
We use this definition of $\cW(U_\lambda)$ throughout the comparison
below. Since $\mathrm{Law}_\nu(U_\lambda)=\mu_{\mathcal D_\lambda}$,
we can write the normalizing integral for the trial state using a
conditional Poisson expectation:
\begin{align}\label{regularized:partition}
	\mathscr{Z}_\la^g 	\tr \big[  \Gamma_0 g(\la \cN^c)  \big] & =  \int_{\gH \times \N_0}   e^{\cW_\la(u, n)  } g(\la n - \la \langle \cN \rangle_0)	\dif \mathbb{P}_{0,\la}(u,\{n\})  \nonumber
	\\ &= \int_{\Omega} \sum_{n =0}^\infty  e^{\cW_\la(U_\la, n) }  g(\la n - \la \langle \cN \rangle_0) e^{-\|U_\la\|_{L^2}^2/\la} \frac{(\|U_\la\|_{L^2}^2/\la)^n}{n!}  \dif \nu \nonumber
	\\ & =  \int_{\Omega}  \mathbb E_{\Pois(\|U_\la\|_{L^2}^2/\la)} \big[  e^{\cW_\la(U_\la, \cX_\la ) }  g(\la \cX_\la - \la \langle \cN \rangle_0)  \big] \dif \nu.
\end{align}
Conditionally on the Gaussian field $U_\la$, $\cX_\lambda$ is Poisson
with mean $\|U_\lambda\|_{L^2}^2/\lambda$. We take Poisson expectations with the given Gaussian coordinates, and then
integrate against $\nu$. Since the limiting field $U$ depends
only on the Gaussian coordinates, we can write the classical partition function on the same probability space as
\begin{align}\label{original:partition}
	\int  e^{\cW(u)} g(\normord{\|u\|_{L^2}^2}) \dif \mu_0 =   \int_{\Omega}  \mathbb E_{\Pois(\|U_\la\|_{L^2}^2/\la)} \big[  e^{\cW(U)}  g(\normord{\|U\|_{L^2}^2})  \big] \dif \nu.
\end{align}
We use the next three lemmas to compare
\eqref{regularized:partition} and \eqref{original:partition}.
They separately bound the Poisson fluctuation, the resulting interaction error, and the error from regularizing the free field.
\begin{lemma}\label{Conditional:Poisson:fluctuation}
	We have, for every finite $s\ge 1$,
	\begin{align*}
		\int_{\Omega}  \mathbb E_{\Pois(\|U_\la\|_{L^2}^2/\la)} \big[ |\la \cX_\la - \|U_\la\|_{L^2}^2|^s \big] \dif \nu \lesssim_s \la^{\frac{s}{4}}.
	\end{align*}
\end{lemma}
\begin{proof}
	We first bound the conditional fluctuation of the rescaled particle
	number around the mass of the regularized field. We then integrate
	over the Gaussian field. Lemma~\ref{lemma:pois:estimate} gives
	\begin{align*}
		\mathbb E_{\Pois(\|U_\la\|_{L^2}^2/\la)} \big[ |\la \cX_\la - \|U_\la\|_{L^2}^2|^s \big] \leq C_s \la^s \big[ (\la^{-1}  \|U_\la\|_{L^2}^2)^{\frac{s}{2}} +1\big] \lesssim \la^{\frac{s}{2}} \|U_\la\|_{L^2}^s +\la^s.
	\end{align*}
	For the Gaussian field $U_\la$, Minkowski's inequality gives,
	for every $r\geq 1$,
	\begin{align}\label{higher:moment:Ulambda:L2}
		\big\| 	\|U_\la\|^2_{L^2(\mathbb T^d)} \big\|_{L^r(\nu)} \leq \sum_{j \in \mathbb Z^d}c_{\la,j} \big\|  |g_j|^2  \big\|_{L^r(\nu)}\leq C_r \lan \la \cN \ran_0.
	\end{align}
	The last inequality uses the finite moments of the standard complex Gaussian variables and \eqref{trace:Clambda}.
	Combining these two bounds gives, for every $s\geq 2$,
	\begin{align*}
		\int_{\Omega}  \mathbb E_{\Pois(\|U_\la\|_{L^2}^2/\la)} \big[ |\la \cX_\la - \|U_\la\|_{L^2}^2|^s \big] \dif \nu \lesssim   \la^{\frac{s}{2}} \big\| 	\|U_\la\|^2_{L^2(\mathbb T^d)} \big\|^{s/2}_{L^{s/2}(\nu)}+\la^s \lesssim \la^{\frac{s}{2}} \big(\lan \la \cN \ran_0\big)^{\frac{s}{2}} +\la^s  \lesssim \la^{\frac{s}{4}} .
	\end{align*} 
	The last inequality follows from \eqref{expected:particle:number}, which gives $\lambda\langle\cN\rangle_0\lesssim\lambda^{-1/2}$. For $1\leq s<2$, we use H\"older's inequality to obtain the claim.
\end{proof}
\begin{lemma}\label{WlaUla-WUla}
For every finite $s\geq 1$ and $\cK>0$, we have
	\begin{align*}
		\int_{\Omega}  \mathbb E_{\Pois(\|U_\la\|_{L^2}^2/\la)} \big[ \mathds{1}_{\{|\la \cX_\la - \la \lan \cN \ran_0| \leq \cK\}} |\cW_\la(U_\la, \cX_\la) - \cW(U_\la)|^s \big] \dif \nu \lesssim_s \la^{\frac{s}{4}}.
	\end{align*}
\end{lemma}
\begin{proof}
	We compare the interaction expectation in a product state with the
	classical interaction centered at the regularized Gaussian mean.
	The Poisson fluctuation bounds the error at the zero mode.
	For the nonzero modes, we also need to control the random denominator
	$\|U_\lambda\|_{L^2}^4$. We first consider masses comparable to their
	mean and then use a Poisson tail bound on the remaining region.
	By \eqref{trace:Clambda},
	\begin{align*}
		\int_{\Omega}	\lan U_\la, e_k U_\la \ran \dif \nu = \delta_{k=0} \sum_{j \in \bbZ^d}  c_{\la,j} = \delta_{k=0} \la \langle \cN \rangle_0.
	\end{align*}
	With the centering convention above, the definitions of $	\cW_\la(U_\la, \cX_\la) $ and $\cW(U_\lambda)$ give the decomposition
	\begin{align}\label{decomposition:Wla-W}
		\cW_\la(U_\la, \cX_\la) - \cW(U_\la) &=\frac{\widehat{w}(0)}{2} \big[ (\la \cX_\la -\la \lan \cN \ran_0)^2- ( \|U_\la\|_{L^2}^2- \textstyle\int_\Omega \|U_\la\|_{L^2}^2 \dif \nu )^2\big] \\&\quad +\frac12 \bigg[\frac{\la^2 \cX_\la (\cX_\la-1)}{ \|U_\la\|_{L^2}^4} -1\bigg] \sum_{k  \in \bbZ^d \setminus	 \{0\} } \widehat{w}(k) |\lan U_\la, e_k U_\la \ran|^2 + \frac{\la^2 \cX_\la}{2}  \sum_{k \in \bbZ^d \setminus \{0\}} \widehat{w}(k).\nonumber
	\end{align}
	We first bound the error at the zero mode. Denote by
	$\mathcal C_\la=\{|\la \cX_\la - \la \langle \cN \rangle_0| \leq \cK\}$
	the cutoff event. Then
	\begin{align}\label{cutof:event:bound}
		\mathds 1_{\mathcal C_\la} &	\big| (\la \cX_\la -\la \lan \cN \ran_0)^2- ( \|U_\la\|_{L^2}^2- \textstyle\int_\Omega \|U_\la\|_{L^2}^2 \dif \nu  )^2 \big| \nonumber
		\\&=	\mathds 1_{\mathcal C_\la}	 \big| \la \cX_\la- \|U_\la\|_{L^2}^2 \big|\cdot \big| 2(\la \cX_\la -\la \lan \cN \ran_0)-( \la \cX_\la- \|U_\la\|_{L^2}^2) \big| \nonumber
		\\ & \leq  2\cK \big| \la \cX_\la- \|U_\la\|_{L^2}^2 \big|+ \big| \la \cX_\la- \|U_\la\|_{L^2}^2 \big|^2.
	\end{align}
	The cutoff bounds the rescaled renormalized particle number by $\cK$. The preceding factorization, Lemma~\ref{Conditional:Poisson:fluctuation}, and the triangle inequality therefore give
	\begin{align}\label{decomposition:Wla-W1}
		&	\Big(	\int_{\Omega}  \mathbb E_{\Pois( \|U_\la\|_{L^2}^2 /\la)} \big[ \mathds{1}_{\cC_\la}  \big| (\la \cX_\la -\la \lan \cN \ran_0)^2- ( \|U_\la\|_{L^2}^2- \textstyle\int_\Omega \|U_\la\|_{L^2}^2 \dif \nu  )^2 \big|^s\big] \dif \nu\Big)^{1/s}
		\\ & \lesssim  	\Big(	\int_{\Omega}  \mathbb E_{\Pois( \|U_\la\|_{L^2}^2 /\la)} \big[ | \la \cX_\la -  \|U_\la\|_{L^2}^2 |^s\big] \dif \nu\Big)^{1/s}+ 	\Big(	\int_{\Omega}  \mathbb E_{\Pois( \|U_\la\|_{L^2}^2/\la)} \big[ | \la \cX_\la - \|U_\la\|_{L^2}^2 |^{2s}\big] \dif \nu\Big)^{1/s}\lesssim \la^{\frac14}. \nonumber
	\end{align}
	For the last term in \eqref{decomposition:Wla-W}, the cutoff event
	$\cC_\la$ and \eqref{expected:particle:number} give
	\begin{align}\label{decomposition:Wla-W2}
		\mathds 1_{\cC_\la}	\frac{\la^2 \cX_\la}{2}  \sum_{k \in \bbZ^d \setminus \{0\}} \widehat{w}(k)
		\lesssim \la (\lan \la \cN \ran_0 +\cK) \lesssim \la^{\frac12}.
	\end{align}
	
	We now bound the error from the nonzero modes in
	\eqref{decomposition:Wla-W}. For brevity, set
	\begin{align*}
		\cR_\la = \|U_\la\|_{L^2}^2, \qquad  \cJ_\la=\sum_{k \in \bbZ^d \setminus \{0\}} \widehat{w}(k) |\lan U_\la, e_k U_\la \ran|^2.
	\end{align*} 
	We first bound $\cJ_\lambda$ uniformly in $\lambda$. For each
	$k\neq0$, Wick's formula, $c_{\lambda,j}\leq\lambda_j^{-1}$,
	and Lemma~\ref{discrete:convolution} give
	\begin{align*}
		\big\|\lan U_\la, e_k U_\la \ran \big\|_{L^2(\nu)}^2 = \mathbb E_{\nu} \bigg| \sum_{j\in \bbZ^d}  \sqrt{c_{\la,j} c_{\la,j+k}} g_j \overline{g}_{j+k}\bigg|^2 = \sum_{j\in \bbZ^d}   c_{\la,j} c_{\la,j+k} \leq  \sum_{j\in \bbZ^d} \frac{1}{  \lan j\ran^2 \lan j+k \ran^2 } \lesssim  \frac{1}{  \lan k \ran }.
	\end{align*} 
	Gaussian hypercontractivity then gives, for every finite $s\geq1$,
	\begin{align*}
		\big\|\lan U_\la, e_k U_\la \ran \big\|_{L^{2s}(\nu)}^2  \lesssim   \big\|\lan U_\la, e_k U_\la \ran \big\|_{L^2(\nu)}^2  \lesssim \lan k \ran^{-1} .
	\end{align*}
	Minkowski's inequality gives, for every $s\geq 1$,
	\begin{align}\label{bound:J:lambda}
		\big\|	 \cJ_\la   \big\|_{L^s(\nu)}  \leq \sum_{k \in \bbZ^d \setminus \{0\}}  \widehat{w}(k) \big\| \lan U_\la, e_k U_\la \ran  \big\|^2_{L^{2s}(\nu)} \lesssim  \sum_{k \in \bbZ^d \setminus \{0\}}  \widehat{w}(k) \lan k \ran^{-1} \lesssim 1.
	\end{align}
	On the typical region $\mathcal T_\lambda=\{\frac12\langle\lambda\cN\rangle_0\leq\cR_\lambda\leq2\langle\lambda\cN\rangle_0\}$, the random mass is comparable to its mean. This gives a deterministic lower bound for the denominator in the second term of \eqref{decomposition:Wla-W}.
	Since $\la \cX_\la \leq \lan \la \cN\ran_0 +\cK $ on the cutoff event $\mathcal C_\la$, we deduce from \eqref{expected:particle:number} that for all sufficiently small $\la>0$,
	\begin{align*}
		\mathds{1}_{	\mathcal T_\la  } \mathds{1}_{\mathcal C_\la} &	\Big| \frac{\la^2 \cX_\la (\cX_\la-1)}{\cR_\la^2} -1 \Big|  \leq  	 \mathds{1}_{	\mathcal T_\la  } \mathds{1}_{\mathcal C_\la}\Big| \frac{\la \cX_\la }{\cR_\la} -1 \Big| \cdot 	\Big| \frac{\la \cX_\la }{\cR_\la} + 1 \Big|  +  \mathds{1}_{	\mathcal T_\la  } \mathds{1}_{\mathcal C_\la} \frac{\la^2 \cX_\la }{\cR_\la^2} 
		\\ & \lesssim \frac{1}{ \lan \la \cN \ran_0} |\la \cX_\la - \cR_\la |\Big(  \frac{\lan \la \cN \ran_0 +\cK}{ \lan \la \cN \ran_0 } +1 \Big) +   \frac{\la (\lan \la \cN \ran_0 +\cK)}{ \lan \la \cN \ran_0^2} 
		\\ &\lesssim	\begin{cases}
			\displaystyle
			|\log \la|^{-1}   |\la \cX_\la - \cR_\la |+\la  |\log \la|^{-1}  , &d=2
			\\[2mm]
			\la^{\frac12} |\la \cX_\la - \cR_\la | + \la^{\frac32}, &d=3
		\end{cases}
		\, \lesssim   |\la \cX_\la - \cR_\la |+ \la.
	\end{align*}
	We apply H\"older's inequality on the joint Gaussian--Poisson space,
	followed by \eqref{bound:J:lambda} and
	Lemma~\ref{Conditional:Poisson:fluctuation}. Since $\cJ_\lambda$
	depends only on the Gaussian coordinates, it is fixed in the
	conditional Poisson expectation. This gives
	\begin{align}\label{decomposition:Wla-W3}
		\Big( \int_{\Omega} & \mathbb E_{\Pois(\cR_\la/\la)} \big[  \mathds{1}_{	\mathcal T_\la  } \mathds{1}_{\mathcal C_\la} \big|\la^2\cR_\la^{-2}\cX_\la(\cX_\la-1)-1\big|^s\cJ_\la^s \big] \dif \nu\Big)^{1/s} \nonumber
		\\ & \leq  	\Big(	\int_{\Omega}  \mathbb E_{\Pois(\cR_\la/\la)} \big[  \mathds{1}_{	\mathcal T_\la  } \mathds{1}_{\mathcal C_\la} \big|\la^2 \cR_\la^{-2} \cX_\la (\cX_\la-1)-1 \big|^{2s}\big] \dif \nu\Big)^{\frac{1}{2s}}   \big\|	 \cJ_\la   \big\|_{L^{2s}(\nu)} \nonumber
		\\ & \lesssim \Big(	\int_{\Omega}  \mathbb E_{\Pois(\cR_\la/\la)} \big[   |\la \cX_\la - \cR_\la |^{2s}\big] \dif \nu\Big)^{\frac{1}{2s}} +\la \lesssim \la^{\frac14}.
	\end{align}
	On $\mathcal T_\lambda^c$, the particle number can lie in the cutoff region only if the conditional Poisson fluctuation is large. Since $\langle\lambda\cN\rangle_0\to\infty$, we may assume $\langle\lambda\cN\rangle_0\geq4\cK$. If $\cR_\lambda<\frac12\langle\lambda\cN\rangle_0$, then on $\cC_\lambda$ we have
	\begin{align*}
		| \la \cX_\la - \cR_\la| \geq   |	  \lan \la \cN \ran_0 -\cR_\la   | -|\la \cX_\la -  \lan \la \cN \ran_0 | \geq \tfrac{1}{2} \lan \la \cN \ran_0 - \cK \geq \tfrac{1}{4} \lan \la \cN \ran_0 .
	\end{align*}
	The Poisson tail estimate in Lemma~\ref{lemma:pois:estimate} gives
	\begin{align}\label{esti:atypical1}
		\mathbb E_{\Pois(\cR_\la/\la)}\Big[ \mathds{1}_{\{\cR_\la <  \lan \la \cN \ran_0/2 \} } \mathds{1}_{\cC_\la} \Big] & \leq 	\mathds{1}_{\{\cR_\la <  \lan \la \cN \ran_0/2 \} }\mathbb P_{\Pois(\cR_\la/\la)}\Big[	 | \la \cX_\la - \cR_\la| \geq  \tfrac{1}{4} \lan \la \cN \ran_0  \Big] 
		\\ & \lesssim 	\mathds{1}_{\{\cR_\la <  \lan \la \cN \ran_0/2 \} } \exp \Big( -\frac{ C\lan \la \cN \ran_0^2}{\la \cR_\la +\la \lan \la \cN \ran_0}\Big) \lesssim e^{- C\lan \cN \ran_0} \lesssim e^{-C/\la}.\nonumber
	\end{align}	
	Similarly, if $\cR_\la >2 \lan \la \cN \ran_0 $, then on the
	cutoff event $\cC_\la$,
	\begin{align*}
		| \la \cX_\la - \cR_\la| \geq   |	 \cR_\la - \lan \la \cN \ran_0 | -|\la \cX_\la -  \lan \la \cN \ran_0 | \geq  \tfrac12	 \cR_\la -\cK \geq  \tfrac{1}{4} \cR_\la .
	\end{align*}
	By Lemma~\ref{lemma:pois:estimate} again,
	\begin{align}\label{esti:atypical2}
	\mathbb E_{\Pois(\cR_\la/\la)} &\Big[ \mathds{1}_{\{\cR_\la >2  \lan \la \cN \ran_0 \} } \mathds{1}_{\cC_\la} \Big]  \leq 	\mathds{1}_{\{\cR_\la >  2\lan \la \cN \ran_0 \} }\mathbb P_{\Pois(\cR_\la/\la)}\Big[	 | \la \cX_\la - \cR_\la| \geq  \tfrac{1}{4}\cR_\la  \Big] 
		\\ & \quad \lesssim 	\mathds{1}_{\{\cR_\la >2  \lan \la \cN \ran_0 \} } \exp \Big( -\frac{C \cR_\la^2}{\la \cR_\la +\frac14 \la   \cR_\la}\Big) \lesssim 	\mathds{1}_{\{\cR_\la >2  \lan \la \cN \ran_0 \} }  e^{- C\la^{-1}\cR_\la} \lesssim e^{-C / \la}.\nonumber
	\end{align}	
	Both tail bounds are at most $e^{-C\langle\cN\rangle_0}\leq e^{-C/\lambda}$ in dimensions two and three, by \eqref{expected:particle:number}. Consequently, \eqref{esti:atypical1} and \eqref{esti:atypical2} give
	\begin{align*}
		\mathbb E_{\Pois(\cR_\la/\la)}\big[ \mathds{1}_{\mathcal T_\la^c } \mathds{1}_{\cC_\la} \big]  \lesssim e^{-C / \la}.
	\end{align*}
	The bound $|\langle U_\lambda,e_kU_\lambda\rangle|\leq\cR_\lambda$
	cancels the inverse powers of the mass in the interaction error.
	On the cutoff event, we obtain
	\begin{align*}
		\mathds{1}_{\cC_\la} 	\big| \la^2\cR_\la^{-2}  \cX_\la (\cX_\la-1) -1\big| \cJ_\la \leq \sum_{k \in \bbZ^d } \widehat{w}(k) \big[\mathds{1}_{\cC_\la} (\la^2 \cX_\la ^2 + \la^2 \cX_\la  ) +\cR_\la^2 \big] \lesssim \la^{-1}+ \|U_\la\|_{L^2}^4,
	\end{align*}
	which, together with the conditional tail estimate above, gives
	\begin{align}\label{decomposition:Wla-W4}
		&	\Big(	\int_{\Omega}  \mathbb E_{\Pois(\cR_\la/\la)} \big[  \mathds{1}_{	\mathcal T^c_\la  } \mathds{1}_{\mathcal C_\la} \big|\la^2 \cR_\la^{-2} \cX_\la (\cX_\la-1) -1 \big|^s \cJ_\la^s \big] \dif \nu\Big)^{1/s} \nonumber
		\\ & \lesssim  	\Big(	\int_{\Omega} \big|\la^{-1}+ \|U_\la\|_{L^2}^4\big|^s  \mathbb E_{\Pois(\cR_\la/\la)} \big[  \mathds{1}_{	\mathcal T^c_\la  } \mathds{1}_{\mathcal C_\la} \big] \dif \nu\Big)^{1/s}  \nonumber
		\\ &\lesssim  e^{-C/(s\la)}\la^{-1}+ e^{-C/(s\la)}  \big\| \|U_\la\|^2_{L^2(\mathbb T^d)} \big\|_{L^{2s}(\nu)}^2\lesssim  e^{-C/(s\la)}  \la^{-1}.
	\end{align}
	The last inequality uses \eqref{higher:moment:Ulambda:L2}.
	This contribution decays faster than any power of $\lambda$.
	Combining \eqref{decomposition:Wla-W1}--\eqref{decomposition:Wla-W4},
	we obtain
	\begin{align*}
		\int_{\Omega}  \mathbb E_{\Pois(\|U_\la\|_{L^2}^2/\la)} \big[ \mathds{1}_{\{|\la \cX_\la - \la \langle \cN \rangle_0| \leq \cK\}} |\cW_\la(U_\la, \cX_\la) - \cW(U_\la)|^s \big] \dif \nu \lesssim \big( e^{-C/(s\la)}    \la^{-1} + \la^{\frac14}\big)^{s}\lesssim \la^{\frac{s}{4}}.
	\end{align*}
	This proves Lemma~\ref{WlaUla-WUla}.
\end{proof}
\begin{lemma}\label{WUlambda-WU}
For every finite $s\geq 1$ and all sufficiently small $\la>0$, we have
	\begin{align*}
	\|\cW(U_\la)-\cW(U)\|_{L^s(\nu)}	\lesssim_s \la^{1/4}, \qquad 	\big \|\normord{\|U_\la \|_{L^2}^2}-\normord{\|U\|_{L^2}^2} \big\|_{L^s(\nu)} \lesssim_s  \la^{1/4} .
	\end{align*}
\end{lemma}
\begin{proof}
	We prove both estimates by comparing the centered Fourier
	coefficients in the second Wiener chaos. Summing over the squared coefficients gives the interaction bound, and the Wick-mass bound follows from the zero mode. For $k\in\mathbb Z^d$, define
	\begin{align*}
		\zeta_{\lambda,k}			&:=			\sum_{j\in\mathbb Z^d}
		\sqrt{c_{\lambda,j}c_{\lambda,j-k}}
		\big(g_j\overline{g}_{j-k}-\delta_{k=0}\big),
	\end{align*}
	and define
	\begin{align*}
		\zeta_k	:=	L^2(\nu) \!-  \! \lim_{N\to\infty}
		\sum_{\substack{|j|\leq N\\|j-k|\leq N}} \sqrt{\la_j^{-1} \la_{j-k}^{-1}}
		\big(g_j\overline{g}_{j-k}-\delta_{k=0}\big).
	\end{align*}
	Thus
	\begin{align*}
		\cW(U_\la )=\frac12\sum_{k\in \bbZ^d}	\widehat w(k)|\zeta_{\la,k}|^2, \qquad	\cW(U)	=	\frac12\sum_{k\in \bbZ^d}
		\widehat w(k)|\zeta_k|^2.
	\end{align*}
	We first compare the coefficients at each Fourier mode $k$. For all $j,\ell,k\in\mathbb Z^d$, Wick's formula gives
	\begin{align*}
		\mathbb E_{\nu} [(g_j \overline{g}_{j-k}-\delta_{k=0}) (\overline{g}_\ell g_{\ell-k}-\delta_{k=0})] & =  \mathbb E_{\nu} [g_j \overline{g}_{j-k}\overline{g}_\ell g_{\ell-k} ]-\delta_{k=0} \big(	 \mathbb E_{\nu} |g_j|^2 + \mathbb E_{\nu} |g_\ell|^2 - \delta_{k=0}\big)
		\\ &=\delta_{j=\ell}  \mathbb E_{\nu} \big[  |g_j|^2 |g_{j-k}|^2 \big] +\delta_{j\neq \ell} \delta_{k=0}     \mathbb E_{\nu} \big[  |g_j|^2 |g_{\ell}|^2 \big] -\delta_{k=0}
		\\ &= 2\delta_{j=\ell}  \delta_{k=0}+ \delta_{j=\ell}  \delta_{k\neq 0} - \delta_{j=\ell}  \delta_{k=0} = \delta_{j=\ell} .
	\end{align*}
	Using $(\sqrt{ab}-\sqrt{cd})^2
	\leq	2a|b-d|+2d|a-c|$, valid for $	0\leq a\leq c$, $0\leq b\leq d$,
	together with $c_{\lambda,j}\leq\la_j^{-1}$ and Lemma~\ref{eigenvalue:bound1}, we obtain, uniformly in
	$k\in\mathbb Z^d$,
	\begin{align*}
		\mathbb E_{\nu}|\zeta_k-\zeta_{\la,k}|^2 &=\sum_{j\in \bbZ^d} \Big|\sqrt{c_{\la,j} c_{\la,j-k}} - \sqrt{\la_j^{-1} \la_{j-k}^{-1}} \Big|^2
	\lesssim  \sum_{j\in \bbZ^d} \Big[c_{\la,j}\big( \la_{j-k}^{-1} -  c_{\la,j-k} \big) + \la_{j-k}^{-1} \big(\la_j^{-1}-c_{\la,j}  \big)\Big] \lesssim \la^{\frac12}.
	\end{align*}
	Hence Gaussian hypercontractivity gives, for every finite $s\geq1$,
	\begin{align*}
		\|\zeta_{\lambda,k}-\zeta_k\|_{L^{2s}(\nu)}	\leq C_s\lambda^{1/4}.
	\end{align*}
	For $k=0$, this is the claimed Wick-mass bound. To bound the
	interaction, we also use Lemma~\ref{discrete:convolution}, which gives
	\begin{align*}
		\mathbb E_{\nu}|\zeta_k|^2 =\sum_{j\in \bbZ^d}\la_j^{-1} \la_{j-k}^{-1}\lesssim \lan k \ran^{-1}, \qquad 	\mathbb E_{\nu}|\zeta_{\la,k}|^2=\sum_{j\in \bbZ^d}c_{\la,j} c_{\la,j-k} \leq \sum_{j\in \bbZ^d}\la_j^{-1} \la_{j-k}^{-1}\lesssim\lan k \ran^{-1}.
	\end{align*}
	Applying Gaussian hypercontractivity again yields, for every finite $s\geq1$,
	\begin{align*}
		\|\zeta_{\lambda,k}\|_{L^{2s}(\nu)}
		+	\|\zeta_k\|_{L^{2s}(\nu)}	\leq C_s\langle k\rangle^{-1/2}.
	\end{align*}
	Consequently,
	\begin{align*}
		\left\|	|\zeta_{\lambda,k}|^2-|\zeta_k|^2
		\right\|_{L^s(\nu)}\leq
		\|\zeta_{\lambda,k}-\zeta_k\|_{L^{2s}(\nu)}
		\left(	\|\zeta_{\lambda,k}\|_{L^{2s}(\nu)}+
		\|\zeta_k\|_{L^{2s}(\nu)}	\right)
		\leq	C_s\lambda^{1/4}\langle k\rangle^{-1/2}.
	\end{align*}
	Therefore, by Minkowski's inequality,
	\begin{align*}
		\|\cW(U_\lambda)-\cW(U)\|_{L^s(\nu)}
		&\leq \frac12
		\sum_{k\in\mathbb Z^d}	\widehat w(k)
		\left\|	|\zeta_{\lambda,k}|^2-|\zeta_k|^2
		\right\|_{L^s(\nu)}
		\leq	C_s\lambda^{1/4}
		\sum_{k\in\mathbb Z^d}
		\widehat w(k)\langle k\rangle^{-1/2}\lesssim_s \lambda^{1/4}.
	\end{align*}
	This completes the proof.
\end{proof}
Combining the Poisson and Gaussian approximation estimates in
Lemmas~\ref{WlaUla-WUla} and~\ref{WUlambda-WU} gives the following
interaction bound on the particle-number cutoff event:
\begin{align}\label{interaction:difference:particle-number:cutoff}
	& \bigg[	\int_{\Omega}  \mathbb E_{\Pois(\|U_\la\|_{L^2}^2/\la)} \big[ \mathds{1}_{\{|\la \cX_\la - \la \langle \cN \rangle_0| \leq \cK\}} |\cW_\la(U_\la, \cX_\la) - \cW(U)|^s \big] \dif \nu \bigg]^{\frac{1}{s}} 
	\\  &\, \leq  \bigg[	\int_{\Omega}  \mathbb E_{\Pois(\|U_\la\|_{L^2}^2/\la)} \big[ \mathds{1}_{\{|\la \cX_\la - \la \langle \cN \rangle_0| \leq \cK\}} |\cW_\la(U_\la, \cX_\la) - \cW(U_\la)|^s \big] \dif \nu \bigg]^{\frac{1}{s}}
	+	\|\cW(U_\lambda)-\cW(U)\|_{L^s(\nu)} \lesssim \la^{\frac14}.  \nonumber
\end{align} 
We now prove the partition-function estimate announced at the start of this subsection.
\begin{proof}[Proof of \eqref{comparison:Llambdag-Lg}]
	By \eqref{regularized:partition} and \eqref{original:partition}, we only need to prove:
	\begin{align*}
		\int_{\Omega}  \mathbb E_{\Pois(\|U_\la\|_{L^2}^2/\la)} \big| e^{\cW_\la(U_\la, \cX_\la ) }  g(\la \cX_\la - \la \langle \cN \rangle_0) -e^{\cW(U)}  g(\normord{\|U\|_{L^2}^2})  \big|  \dif \nu  \leq O(\la^{\frac18}).
	\end{align*}
	We recall the following elementary inequality, valid for
	$\alpha,\beta\geq0$ and $A,B\in\mathbb R$:
	\begin{align}\label{algebraic:inequality}
		|\alpha e^A-\beta e^B|\leq(\alpha\wedge\beta)|e^A-e^B|+(\alpha-\beta)_+e^A+(\beta-\alpha)_+e^B .
	\end{align}
	The first term is nonzero only where both cutoffs are positive.
	Each remaining term keeps the cutoff corresponding to its
	exponential weight. Set
	\begin{align*}
		\alpha=g(\la \cX_\la- \la \langle \cN \rangle_0)  ,\quad \beta = g(\normord{\|U\|_{L^2}^2})  ,\quad A = \cW_\la(U_\la, \cX_\la),\quad B = \cW(U) .
	\end{align*}
	If $\alpha\wedge\beta>0$, both $|\lambda\cX_\lambda-\lambda\langle\cN\rangle_0|\leq\cK$ and $|\normord{\|U\|_{L^2}^2}|\leq\cK$ hold. Using $|e^A-e^B|\leq|A-B|(e^A+e^B)$, the Cauchy--Schwarz inequality and \eqref{interaction:difference:particle-number:cutoff}, we obtain
	\begin{align*}
		&  \int_{\Omega}  \mathbb E_{\mathrm{Pois}(\|U_\la\|_{L^2}^2/\la)}  \big[(\alpha \wedge \beta) |  e^A-e^B  |\big] \dif \nu 
		\leq 	  \int_{\Omega}  \mathbb E_{\mathrm{Pois} (\|U_\la\|_{L^2}^2/\la)} \big[(\alpha \wedge \beta) \big| A-B \big| ( e^A+e^B ) \big] \dif \nu 
		\\ & \, \,\lesssim \bigg[	\int_{\Omega}  \mathbb E_{\Pois(\|U_\la\|_{L^2}^2/\la)} \big[ \mathds{1}_{\{|\la \cX_\la - \la \langle \cN \rangle_0| \leq \cK\}} |\cW_\la(U_\la, \cX_\la) - \cW(U)|^2 \big] \dif \nu \bigg]^{\frac{1}{2}}   
		\\ &\quad  \times \bigg[ \bigg(	\int_{\Omega}  \mathbb E_{\Pois(\|U_\la\|_{L^2}^2/\la)} \big[ \mathds{1}_{\{|\la \cX_\la - \la \langle \cN \rangle_0| \leq \cK\}} e^{2\cW_\la(U_\la, \cX_\la)}\big] \dif \nu \bigg)^{\frac{1}{2}}  + \bigg(	\int_{\Omega} \mathds{1}_{\{ |\normord{\|U\|_{L^2}^2}| \leq \cK\}} e^{2 \cW(U)} \dif \nu\bigg)^{\frac12} \bigg] \lesssim \la^{\frac14}.
	\end{align*}
	The two exponential second moments in this estimate are bounded uniformly in $\lambda$. For the quantum weight, the same argument as in	\eqref{L:lambdag} and Proposition~\ref{Quantum:exp:inte} at $q=2$ give
	\begin{align}\label{uniform:quantumside}
		&	\int_{\Omega}  \mathbb E_{\Pois(\|U_\la\|_{L^2}^2/\la)} \big[ \mathds{1}_{\{|\la \cX_\la - \la \langle \cN \rangle_0| \leq \cK\}} e^{2\cW_\la(U_\la, \cX_\la)}\big] \dif \nu 
		=	\int_{\gH\times\N_0}e^{2 \cW_\lambda(u,n)} \mathds{1}_{\{\la |n-\langle \cN \rangle_0| \leq \cK\}} \dif\mathbb P_{0,\lambda}(u,\{n\})  \nonumber
		\\ & \qquad \leq \int_{\gH \times \N_0} \langle v_u^{\otimes n}  , e^{2 \bbW_{\lambda,n}  } v_u^{\otimes n}  \rangle \mathds{1}_{\{\la |n-\langle \cN \rangle_0| \leq \cK\}}  \dif \mathbb{P}_{0,\la}(u,\{n\}) =\tr\big[\Gamma_0 \mathds{1}_{\{|\lambda\cN^c| \leq \cK\}} e^{2\bbW_\lambda} \big] \leq O(1).
	\end{align}
The uniform bound \eqref{uniform:cutoff:bound} with $q=2$ passes to the full field by Fatou's lemma along an almost surely convergent subsequence, since the Wick mass has no atom at either cutoff endpoint; see Appendix~\ref{sec:appendix A}. Thus, the limiting classical weight satisfies
	\begin{align}\label{uniform:classicalside}
		\int_{\Omega} \mathds{1}_{\{ |\normord{\|U\|_{L^2}^2}| \leq \cK\}} e^{2 \cW(U)} \dif \nu &=\int \mathds{1}_{\{ |\normord{\|u\|_{L^2}^2}| \leq \cK\}} e^{2 \cW(u)} \dif \mu_0	\nonumber
		\\ &\leq  \sup_{N\geq 1}\int \mathds{1}_{\{ |\normord{\|Pu\|_{L^2}^2}| \leq \cK\}} e^{2 \cW_P(u)} \dif \mu_{0,P} \leq O(1).
	\end{align}
	For the difference between the cutoffs, the Lipschitz bound gives
	$(\alpha-\beta)_+ \leq \|g'\|_{L^\infty}  |\la \cX_\la - \la \langle \cN \rangle_0-\normord{\|U\|_{L^2}^2} | $.
	The support of the cutoff also gives
	$(\alpha-\beta)_+\leq\|g\|_{L^\infty}\mathds1_{\{|\lambda\cX_\lambda-\lambda\langle\cN\rangle_0|\leq\cK\}}$.
	Taking the geometric mean of these bounds yields
	\begin{align*}
		(\alpha-\beta)_+ \leq \|g'\|_{L^\infty}^{\frac12} \|g\|_{L^\infty}^{\frac12} |\la \cX_\la - \la \langle \cN \rangle_0-\normord{\|U\|_{L^2}^2} |^{\frac12} \mathds{1}_{\{|\la \cX_\la - \la \langle \cN \rangle_0|\leq \cK\}}.
	\end{align*}
	The difference between the cutoff arguments is the sum of
	$\lambda\cX_\lambda-\|U_\lambda\|_{L^2}^2$ and the difference
	between the two Wick masses. We apply the Cauchy--Schwarz and triangle
	inequalities, followed by Lemmas~\ref{Conditional:Poisson:fluctuation}
	and~\ref{WUlambda-WU}, to obtain
	\begin{align*}
		&  \int_{\Omega}  \mathbb E_{\mathrm{Pois}(\|U_\la\|_{L^2}^2/\la)}  \big[(\alpha-\beta)_+e^A \big] \dif \nu 
		\\& \quad \lesssim   \int_{\Omega}  \mathbb E_{\mathrm{Pois}(\|U_\la\|_{L^2}^2/\la)}  \big[|\la \cX_\la - \la \langle \cN \rangle_0-\normord{\|U\|_{L^2}^2} |^{\frac12} \mathds{1}_{\{|\la \cX_\la - \la \langle \cN \rangle_0|\leq \cK\}}e^A \big] \dif \nu 
		\\ &\quad \lesssim \bigg( \int_{\Omega}  \mathbb E_{\mathrm{Pois}(\|U_\la\|_{L^2}^2/\la)}  \big[|\la \cX_\la - \|U_\la\|_{L^2}^2 |  \big] \dif \nu + \int_{\Omega} \big|\normord{\|U_\la\|_{L^2}^2} -\normord{\|U \|_{L^2}^2}
		\big| \dif \nu   \bigg)^{\frac12}
		\\ &\qquad  \qquad \times  \bigg(  \int_{\Omega}  \mathbb E_{\mathrm{Pois}(\|U_\la\|_{L^2}^2/\la)}  \big[ \mathds{1}_{\{|\la \cX_\la - \la \langle \cN \rangle_0|\leq \cK\}}e^{2\cW_\la(U_\la, \cX_\la)} \big] \dif \nu  \bigg)^{\frac12}\lesssim \la^{\frac18},
	\end{align*}
	where \eqref{uniform:quantumside} bounds the last exponential
	second moment. For $(\beta-\alpha)_+$, the same argument uses the
	classical cutoff and the exponential second-moment bound
	\eqref{uniform:classicalside}:
	\begin{align*}
		&  \int_{\Omega}  \mathbb E_{\mathrm{Pois}(\|U_\la\|_{L^2}^2/\la)}  \big[(\beta-\alpha)_+e^B \big] \dif \nu 
		\\ &\quad \lesssim \bigg( \int_{\Omega}  \mathbb E_{\mathrm{Pois}(\|U_\la\|_{L^2}^2/\la)}  \big[|\la \cX_\la -\|U_\la\|_{L^2}^2 |  \big] \dif \nu + \int_{\Omega} \big|\normord{\|U_\la\|_{L^2}^2} -\normord{\|U \|_{L^2}^2}
		\big| \dif \nu   \bigg)^{\frac12}
		\\ &\qquad \qquad  \times \bigg(	\int_{\Omega} \mathds{1}_{\{ |\normord{\|U\|_{L^2}^2}| \leq \cK\}} e^{2 \cW(U)} \dif \nu\bigg)^{\frac12} \lesssim \la^{\frac18}.
	\end{align*}
	Combining the interaction bound and the two bounds for the cutoff
	differences with \eqref{algebraic:inequality} proves
	\eqref{comparison:Llambdag-Lg}.
\end{proof}
It remains to normalize the integrals and finish the proof of
Proposition~\ref{prop:upper:bound}. The limiting focusing integral
is strictly positive: $\cW\geq0$, and
$\int g(\normord{\|u\|_{L^2}^2})\dif\mu_0>0$ by
\eqref{lower:bound:for:integral:g(Pu)}.
Estimate \eqref{comparison:Llambdag-Lg} then bounds the regularized
integral away from zero for small $\lambda$. We apply
$|\log x-\log y|\leq|x-y|(x^{-1}+y^{-1})$ to obtain
\begin{align*}
	\Big|\log \big(	\mathscr{Z}_\la^g 	\tr \big[  \Gamma_0 g(\la \cN^c)  \big] \big) - \log \Big( \int e^{\cW(u)} g(\normord{\|u\|_{L^2}^2}) \dif \mu_0 \Big)  \Big| \leq O(\la^{\frac18}).
\end{align*}
For the free normalizing constants, we use
Proposition~\ref{lemma:non-interacting}, in particular
\eqref{convergence:finite:cutoff}, \eqref{remove:cutoff:quantum},
and \eqref{int:f(u)-f(Pu)}. Since both constants are bounded away
from zero, we obtain, for all sufficiently small $\la>0$,
\begin{align*}
	\Big|\log 	\tr \big[  \Gamma_0 g(\la \cN^c)  \big] - \log \Big( \int g(\normord{\|u\|_{L^2}^2}) \dif \mu_0 \Big)  \Big| \leq O(\la^{\frac{1}{16}}).
\end{align*}
Subtracting the logarithms of the free normalizing constants gives
\begin{align*}
	\Big|	\log  \mathscr{Z}_\la^g -\log \Big(  \int e^{\cW(u)}  \dif \mu_0^g(u)  \Big) \Big|  \leq  O(\la^{\frac{1}{16}}).
\end{align*}
Finally, we insert this estimate into \eqref{upper:bound:to:finite:dimension} to obtain
\begin{align*}
	- \log  \frac{\cZ^g_{\lambda}}{\cZ^g_0}  \leq -\log \Big( \int e^{\cW(u)}  \dif \mu^g_0(u) \Big)  + O(\la^{\frac{1}{16}}).
\end{align*}
This completes the proof of Proposition~\ref{prop:upper:bound}.

\section{Proofs of the main results}
In Subsection~\ref{sec:5.1},
we combine the free-energy bounds of Propositions~\ref{prop:lower bound}
and~\ref{prop:upper:bound} with the convergence of the classical
measures to obtain the limit of the relative partition function. In Subsection~\ref{subsec:trial:rdm:convergence}, we construct the
classical correlation operators as Hilbert--Schmidt limits of finite
spectral compressions and prove that the rescaled trial-state
density matrices converge to them. We then provide pointwise bounds on kernels of the interacting density matrices and further uniform Hilbert--Schmidt bounds. Finally, we collect the preceding estimates to complete the density matrix convergence in Subsection~\ref{sec:density:matrix:convergence}.

\subsection{Convergence of the relative partition function}\label{sec:5.1}
Let $P=P_N$ and $N=\lambda^{-1/8}$ be as in
Section~\ref{sec:lower bound}.
By \eqref{eq:unnormalized:focusing:Lp} and the Wick-mass comparison \eqref{int:f(u)-f(Pu)}, we have
\begin{align*}
	\int e^{\cW_P}\dif\mu_{0,P}^g
	&=\frac{\textstyle\int e^{\cW_P} g(\normord{\|Pu\|_{L^2}^2})\dif\mu_0(u)}
	{\textstyle\int g(\normord{\|Pu\|_{L^2}^2})\dif\mu_0(u)}
	\longrightarrow
	\frac{\mathscr Z}
	{\textstyle\int g(\normord{\|u\|_{L^2}^2})\dif\mu_0(u)}
	=\int e^{\cW}\dif\mu_0^g.
\end{align*}
The limit is finite by the integrability estimates in
Appendix~\ref{sec:appendix:B}. It is strictly positive because
$\cW\geq0$ and \eqref{lower:bound:for:integral:g(Pu)} holds.
We can therefore take logarithms and obtain, as $\lambda\to0$,
\begin{align*}
	\log \Big(\int e^{\cW_P(u)}\dif\mu_{0,P}^g(u)\Big)\leq \log \Big( \int e^{\cW(u)}\dif\mu_0^g(u)\Big)+o(1).
\end{align*}
Propositions~\ref{prop:lower bound} and~\ref{prop:upper:bound} give
\begin{align*}
	\log \Big( \int e^{\cW(u)}\dif\mu_0^g(u)\Big)-o(1)
	\leq\log\frac{\cZ_\lambda^g}{\cZ_0^g}
	\leq \log \Big(\int e^{\cW_P(u)}\dif\mu_{0,P}^g(u)\Big)+o(1).
\end{align*}
Combining these bounds with the preceding convergence gives, as $\lambda\to0$,
\begin{align}\label{Zlambdag/Z0g:to}
	\frac{\cZ_\lambda^g}{\cZ_0^g}
	\longrightarrow
	\frac{\mathscr Z}
	{\textstyle\int g(\normord{\|u\|_{L^2}^2})\dif\mu_0(u)}.
\end{align}
Finally, Proposition~\ref{lemma:non-interacting} implies
\begin{align*}
	\frac{\cZ_0^g}{\cZ_0}
	=\tr[\Gamma_0g(\lambda\cN^c)]
	\longrightarrow\int g(\normord{\|u\|_{L^2}^2})\dif\mu_0(u)>0.
\end{align*}
Multiplying these two limits gives
$\cZ_\la^g/\cZ_0\to\mathscr Z$. This is
\eqref{convergence:partition:functions}.

\subsection{Classical correlation operators, trial-state density matrices and Hilbert--Schmidt bound}
\label{subsec:trial:rdm:convergence}
We first construct the classical correlation operators as
Hilbert--Schmidt limits of finite spectral compressions.
Define the density of the focusing Gibbs measure 
\begin{align*}
	G(u):=\mathscr Z^{-1}	e^{\cW(u)}g(\normord{\|u\|_{L^2}^2}).
\end{align*}
From \eqref{eq:unnormalized:focusing:Lp} and \eqref{def:F:focusing:density}, it follows that for every finite $q\geq1$,
\begin{align}\label{eq:normalized:focusing:Lp}
	\|G\|_{L^q(\mu_0)}<\infty.
\end{align}
Since $u \notin \gH$ for $\mu$-almost every $u$, we first project the field onto finitely many modes. The density $G$ may be unbounded, so we use its $L^q$ estimates to control the Hilbert--Schmidt pairings of the finite-mode operators. For each $L\in\N$, we define
\begin{align}\label{def:gamma:mu:L}
	\gamma_{\mu,L}^{(r)}:=\int |(P_Lu)^{\otimes r}\ran 	\lan(P_Lu)^{\otimes r}|G(u) \dif\mu_0(u).
\end{align}
This is a positive finite-rank operator. We use H\"older's inequality, Gaussian moment bounds and \eqref{eq:normalized:focusing:Lp} to have
\begin{align*}
	\| \gamma_{\mu,L}^{(r)} \|_{\gS^2}	\leq \int \|P_Lu\|_{L^2}^{2r}
	G(u)\dif\mu_0(u) \leq \|G\|_{L^2(\mu_0)}	\Big(\int \|P_Lu\|_{L^2}^{4r} 
	\dif \mu_0(u) \Big)^{1/2} \leq C_r[\tr(P_Lh^{-1})]^r<\infty.
\end{align*}
\begin{proposition}\label{prop:classical:density:S2:focusing}
	For every $r\in \N$, there exists a unique operator
	$\gamma_\mu^{(r)}\in\gS^2(\gH^{\otimes_s r})$ such that
	\begin{align*}
	\|	\gamma_{\mu,L}^{(r)}- \gamma_\mu^{(r)}\|_{\gS^2} \longrightarrow 0 ,\qquad \text{as }L\to\infty.
	\end{align*}
	Moreover, for every $L\in \N$,
	\begin{align}\label{eq:gamma:mu:projected:identity}
		P_L^{\otimes r}\gamma_\mu^{(r)}P_L^{\otimes r}
		=\gamma_{\mu,L}^{(r)}.
	\end{align}
\end{proposition}
\begin{proof}
	We write the Hilbert--Schmidt inner products of the compressed
	correlation operators in terms of pairings of two independent
	Gaussian fields. These pairings converge because $\tr(h^{-2})<\infty$,
	although the fields themselves need not belong to $\gH$.
	Take two independent copies of the Gaussian field, formally written
	as $u=\sum_{j\in\bbZ^d}\alpha_je_j$ and $v=\sum_{j\in\bbZ^d}\beta_je_j$,
	where the two families are independent and $	\int|\alpha_j|^2\,\dif\mu_0
	=	\int|\beta_j|^2\,\dif\mu_0 =\la_j^{-1}$. Define
	\begin{align}\label{def:rough:Gaussian:pairing:revised}
		\langle u,v\rangle
		:= L^2(\mu_0\otimes\mu_0) \! - \! \lim_{R\to\infty}
		\sum_{|j|\leq R}\overline{\alpha}_j\beta_j.
	\end{align}
	The limit exists because independence and orthogonality give
	\begin{align*}
		\bigg\|\sum_{j\in \bbZ^d} \overline{\alpha}_j\beta_j
		\bigg\|_{L^2(\mu_0\otimes\mu_0)}^2	= \sum_{ j\in \bbZ^d} 	\Big(\int |\alpha_j|^2 \dif \mu_0\Big) \Big( \int |\beta_j|^2  \dif \mu_0  \Big)=\sum_{j\in \bbZ^d} \la_j^{-2} =\tr (h^{-2}) <\infty.
	\end{align*}
	In particular, as $L,M\to\infty$,
	\begin{align*}
		\|\lan P_Lu,P_Mv\ran-\lan u,v\ran\|_{L^2(\mu_0\otimes\mu_0)}^2
		\leq		\sum_{|j|>\min\{L,M\}}\la_j^{-2}
		\longrightarrow0.
	\end{align*}
	The random variables $\langle P_Lu,P_Mv\rangle$ lie in the second
	homogeneous Wiener chaos on the product Gaussian space.
	Since this chaos is closed in $L^2$, it also contains the limit
	\eqref{def:rough:Gaussian:pairing:revised}.
	Hypercontractivity gives convergence and uniform moment bounds in
	every finite $L^q(\mu_0\otimes\mu_0)$. Thus
	\begin{align}\label{eq:XNM:Lq:conv}
		\big\|	\langle P_L u,P_Mv\ran-	\langle u, v\rangle \big\|_{L^q(\mu_0\otimes\mu_0)}  \longrightarrow 0,
		\qquad 	\sup_{L,M}\|\langle P_Lu,P_Mv\rangle \|_{L^q (\mu_0\otimes\mu_0)}+ \|\langle u, v\rangle \|_{L^q (\mu_0\otimes\mu_0)}<\infty,
	\end{align}
	for every finite $q\geq1$. The rank-one trace identity $\tr(|a\rangle\langle a||b\rangle\langle b|)
	=|\langle a,b\rangle|^2$, H\"older's inequality and Fubini's theorem yield
	\begin{align*}
		\bigg|	& \tr(\gamma_{\mu,L}^{(r)}\gamma_{\mu,M}^{(r)}) - \iint |\langle u, v \rangle|^{2r}	G(u)G(v)\dif\mu_0(u)\dif\mu_0 (v)\bigg| 
		\\ & \quad \leq 	\iint \Big| |\langle P_Lu,P_Mv\rangle|^{2r}G(u)G(v)
		- |\langle u,v\rangle |^{2r}G(u)G(v) \Big| 
		\dif\mu_0(u)\dif\mu_0(v)
		\\ &\quad  \leq  \big\| |\langle P_Lu,P_Mv\rangle|^{2r} - |\langle u,v\rangle|^{2r}\big\|_{L^2(\mu_0\otimes\mu_0)}  \| G \|_{L^2(\mu_0)}^2.
	\end{align*}
	By $| |x|^{2r} -|y|^{2r} |\lesssim |x-y|( |x|^{2r-1}+ |y|^{2r-1})$ and H\"older's inequality,
	\begin{align*}
		&	\big\| |\langle P_Lu,P_Mv\rangle|^{2r} - |\langle u,v\rangle|^{2r}\big\|_{L^2(\mu_0\otimes\mu_0)}  
		\\ &  \quad  \lesssim  	\| \langle P_Lu,P_Mv\rangle - \langle u, v\rangle  \|_{L^4(\mu_0\otimes\mu_0)}  \big(  	\| \langle P_Lu,P_Mv\rangle  \|^{2r-1}_{L^{4(2r-1)}(\mu_0\otimes\mu_0)} +	\| \langle u,v\rangle  \|^{2r-1}_{L^{4(2r-1)}(\mu_0\otimes\mu_0)}  \big).
	\end{align*}
	Together with \eqref{eq:normalized:focusing:Lp} and \eqref{eq:XNM:Lq:conv}, these estimates show that, as $L,M\to\infty$,
	\begin{align*}
		\tr \big(\gamma_{\mu,L}^{(r)}\gamma_{\mu,M}^{(r)} \big) 
		\longrightarrow \iint |\langle u,v\rangle |^{2r}G(u)G(v)
		\dif\mu_0(u)\dif\mu_0(v).
	\end{align*}
	The two squared Hilbert--Schmidt norms converge to the same limit.
	Expanding the squared norm of the difference therefore gives,
	as $L,M\to \infty$,
	\begin{align*}
		\|\gamma_{\mu,L}^{(r)}-\gamma_{\mu,M}^{(r)}\|_{\gS^2}^2 =\tr (  (\gamma_{\mu,M}^{(r)} )^2)+ \tr (( \gamma_{\mu,L}^{(r)} )^2 )-2  \tr ( \gamma_{\mu,L}^{(r)} \gamma_{\mu,M}^{(r)} ) \longrightarrow 0.
	\end{align*}
	Thus $\gamma_{\mu,L}^{(r)}$ is Cauchy in $\gS^2$ and its limit
	$\gamma_\mu^{(r)}$ is positive because the positive cone is closed in
	$\gS^2$.
	For $M\geq L$, it follows from $P_LP_M=P_L$ that $	P_L^{\otimes r}\gamma_{\mu,M}^{(r)}P_L^{\otimes r}
	=\gamma_{\mu,L}^{(r)}$.	Taking the Hilbert--Schmidt limit, we obtain
	\eqref{eq:gamma:mu:projected:identity}. The uniqueness of this limit follows from the density of finite spectral tensors.
\end{proof}
From now on, we interpret the formal expression
\begin{align}\label{def:gamma:mu:projected:S2}
	\int|u^{\otimes r}\ran \lan u^{\otimes r}|\dif\mu(u)
	:=\gamma_\mu^{(r)}= \lim_{L\to\infty}
	\int	|(P_Lu)^{\otimes r}\ran
	\lan (P_Lu)^{\otimes r}|	 \dif\mu(u) ,
\end{align}
as the Hilbert--Schmidt limit above.
This coincides with the correlation functions on vectors with finite
spectral support. Indeed, let $\Phi,\Psi\in\gH^{\otimes_s r}$ have
finite spectral support and choose $L$ sufficiently large that
$P_L^{\otimes r}\Phi=\Phi$ and $P_L^{\otimes r}\Psi=\Psi$.
Then \eqref{eq:gamma:mu:projected:identity} gives
\begin{align*}
	\langle\Phi,\gamma_\mu^{(r)}\Psi\rangle
	=\int\langle\Phi,(P_Lu)^{\otimes r}\rangle
	\langle(P_Lu)^{\otimes r},\Psi\rangle\dif\mu(u).
\end{align*}
The right-hand side is independent of $L$ for sufficiently
large $L$. We next compare the trial-state correlations with these classical
operators. We use the Gaussian--Poisson representation from Section~\ref{sec:upper:bound}.
\begin{proposition}\label{prop:trial:rdm:S2}
	For every fixed integer $r\geq1$,
	\begin{align}\label{eq:trial:rdm:S2:limit}
	\big\| 	r! \la^r\Gamma_{\ts}^{(r)} - \gamma_\mu^{(r)} \big\|_{\gS^2} \longrightarrow 0, \qquad \la \to 0.
	\end{align}
Consequently, for all sufficiently small $\la >0$,
	\begin{align}\label{eq:trial:rdm:S2:bound}
		\la^r\|\Gamma_{\ts}^{(r)}\|_{\gS^2}\leq C_r. 
	\end{align}
\end{proposition}

\begin{proof}
	We use a factorial Poisson identity to shift the particle number
	in the weight by $r$. The estimates from Section~\ref{sec:upper:bound} are still valid and give the convergence of the shifted weights in every finite $L^s$. Then, we compute Hilbert--Schmidt pairings to show that the rescaled density matrices are Cauchy.
	Finally, we identify the limit as $\gamma_\mu^{(r)}$ from
	Proposition~\ref{prop:classical:density:S2:focusing}.
	
	\noindent
	\emph{Step 1.}
	For a normalized product vector $v_u^{\otimes n}$ with $u \neq 0$, we have for any $n\geq r$,
	\begin{align*}
		\big(|v_u^{\otimes n}\ran \lan v_u^{\otimes n}|\big)^{(r)}
		=\binom nr |v_u^{\otimes r}\ran \lan v_u^{\otimes r}|
		=\binom nr\|u\|_{L^2}^{-2r}
		|u^{\otimes r}\ran \lan u^{\otimes r}|.
	\end{align*}
	For any $m>0$ and any nonnegative function $F$ on $\N_0$, it follows that
	\begin{align*}
		\sum_{n\geq r}e^{-m}\frac{m^n}{n!}\binom{n}{r} 
		\frac{r!}{m^r}F(n) =\sum_{n\geq0}e^{-m}\frac{m^n}{n!}F(n+r).
	\end{align*}
	We apply this with $m=\|u\|_{L^2}^2/\la$ to
	\eqref{def:trial:state} and obtain
	\begin{align}\label{eq:trial:rdm:joint:representation}
		r!\la^r\Gamma_{\ts}^{(r)}
		=\frac{1}{\mathscr Z_\la^g\tr[\Gamma_0g(\la\cN^c)]}
		\int_\Omega \mathbb E_{\Pois(\|U_\la \|_{L^2}^2/\lambda)}
		\Big[ 		|U_\lambda^{\otimes r}\ran \lan U_\la^{\otimes r}|
		e^{\cW_\lambda(U_\lambda,\cX_\lambda+r)}
		g\big(\lambda(\cX_\la+r-\lan \cN\ran_0)\big)
		\Big]\dif\nu.
	\end{align}
	For fixed $\lambda>0$, the particle-number cutoff restricts the state to finitely many sectors. Hence, both sides are trace-class operators.
	
	\noindent\emph{Step 2.}
	We claim that, for every finite $s\geq1$,
	\begin{align}\label{eq:trial:shifted:weight:Ls}
		\int_\Omega
		\mathbb E_{\Pois(\|U_\la \|_{L^2}^2/\la)}
		\big[ |e^{\cW_\la (U_\lambda,\cX_\la+r)}
		g\big(\la(\cX_\la+r-\lan\cN\ran_0)\big)
		-e^{\cW(U)}g(\normord{\|U\|_{L^2}^2})  |^s
		\big]\dif\nu\longrightarrow0.
	\end{align}
	Throughout this proof, we set
	\begin{align*}
		\mathcal Y_{r}(U_\la )
		=e^{\cW_\la (U_\la, \cX_\la +r)}
		g\big(\la (\cX_\la +r-\lan\cN\ran_0)\big), \qquad \mathcal Y(U)= e^{\cW(U)}g(\normord{\|U\|_{L^2}^2}) .
	\end{align*}
	By the definition of
	$\cW_\lambda(u,n)$, we have for $u\neq0$ and $n\geq0$,
	\begin{align*}
		\cW_\la(u,n+r)-\cW_\la(u,n)
		=\frac{\lambda^2}{2}\sum_{k\in\bbZ^d}\widehat w(k)
		\big[	\big(2rn+r(r-1)\big)|\langle v_u,e_kv_u\rangle|^2
		+r-2r\delta_{k=0}\langle\cN\rangle_0	\big].
	\end{align*}
	Since $v_u$ is normalized and $\sum_k\widehat w(k)<\infty$, it follows that, whenever $|\lambda(n+r-\langle\cN\rangle_0)|\leq\cK$,
	\begin{align}\label{eq:trial:fixed:shift:error}
		|\cW_\lambda(u,n+r)-\cW_\lambda(u,n)|
		\leq C_r\lambda^2(n+\langle\cN\rangle_0+1)
		\leq C_r\lambda^{1/2}.
	\end{align}
	Here we used $\langle\cN\rangle_0\lesssim\lambda^{-3/2}$ from
	\eqref{expected:particle:number}. For $r\lambda\leq1$, this shifted cutoff implies $|\lambda(n-\langle\cN\rangle_0)|\leq\cK+1$.
	We apply \eqref{interaction:difference:particle-number:cutoff} with
	cutoff $\cK+1$ and combine it with \eqref{eq:trial:fixed:shift:error}
	to obtain
	\begin{align*}
		&	\int_{\Omega}  \mathbb E_{\Pois(\|U_\la\|_{L^2}^2/\la)}  \big[  \mathds1_{\{|\lambda(\cX_\lambda +r -\langle\cN\rangle_0)|\leq\cK \}}
		\big| \cW_\lambda(U_\lambda,\cX_\lambda +r )-\cW(U)\big| \big] \dif \nu 
		\\ & \qquad \lesssim \la^{\frac12} +  	\int_{\Omega}  \mathbb E_{\Pois(\|U_\la\|_{L^2}^2/\la)}  \big[    \mathds1_{\{|\lambda(\cX_\lambda  -\langle\cN\rangle_0)|\leq\cK +1 \}}
		\big| \cW_\lambda(U_\lambda,\cX_\lambda )-\cW(U)\big| \big] \dif \nu  \lesssim \la^{\frac14} .
	\end{align*}
	Moreover, Lemmas~\ref{Conditional:Poisson:fluctuation} and \ref{WUlambda-WU} give
	\begin{align*}
		\int_{\Omega}  \mathbb E_{\Pois(\|U_\la\|_{L^2}^2/\la)}    \big[  \big|  \lambda(\cX_\lambda+r-\langle\cN\rangle_0) -  \normord{\|U\|_{L^2}^2} \big|  \big] \dif \nu \lesssim \la^{\frac14}.
	\end{align*}
	Combining the preceding estimates, we obtain
	\begin{equation}\label{conver:in:proba}
		\begin{aligned}
			\la(\cX_\lambda+r-\langle\cN\rangle_0)	-\normord{\|U\|_{L^2}^2}
			\longrightarrow 0, \qquad 	\mathds1_{\{	|\la(\cX_\la+r-\lan \cN\ran_0)|
				\leq\cK\}}	\big(	\cW_\la(U_\la ,\cX_\la +r)-\cW(U)
			\big) \longrightarrow 0,
		\end{aligned}
	\end{equation}
	in probability on the joint Gaussian--Poisson space. Since $g$ is supported in $[-\cK,\cK]$, we have the
	identity
	\begin{align*}
		\mathcal Y_r(U_\lambda)-\mathcal Y(U)
		&=	e^{\cW(U)}
		g\big(\lambda(\cX_\lambda+r-\langle\cN\rangle_0)\big)
		\Big(e^{\mathds1_{\{
				|\lambda(\cX_\lambda+r-\langle\cN\rangle_0)|
				\leq\cK\}} (
			\cW_\lambda(U_\lambda,\cX_\lambda+r)-\cW(U)) }-1\Big)
		\\ &\quad+
		e^{\cW(U)} \big(
		g\big(\lambda(\cX_\lambda+r-\langle\cN\rangle_0)\big)
		-g(\normord{\|U\|_{L^2}^2}) \big).
	\end{align*}
	Both terms on the right tend to zero in probability by
	\eqref{conver:in:proba}, since $g$ and the exponential function are
	continuous and $e^{\cW(U)}$ is finite almost surely. Thus
	$\mathcal Y_r(U_\lambda)$ converges to $\mathcal Y(U)$ in probability
	on the joint Gaussian--Poisson space.
	It remains to prove uniform integrability. For every finite $q\geq1$,
	\eqref{eq:trial:fixed:shift:error} and the enlarged cutoff give, for all
	sufficiently small $\lambda>0$,
	\begin{align}\label{eq:trial:shifted:weight:uniform:moments}
		&\int_\Omega\mathbb E_{\Pois(\|U_\lambda\|_{L^2}^2/\lambda)}
		\big[| \mathcal Y_{r}(U_\la )|^q\big]\dif\nu 
		\\ & \leq   \|g\|_{L^\infty}^q \int_\Omega\mathbb E_{\Pois(\|U_\lambda\|_{L^2}^2/\lambda)}
		\big[  \mathds1_{\{|\lambda(\cX_\lambda +r  -\langle\cN\rangle_0)|\leq\cK  \}} 
		e^{q\cW_\lambda(U_\lambda,\cX_\lambda)+q|\cW_\lambda(U_\lambda,\cX_\lambda+r )-\cW_\lambda(U_\lambda,\cX_\lambda)|} \big] \dif \nu \nonumber 
		\\ &\leq  C
		\int_\Omega \mathbb E_{\Pois(\|U_\lambda\|_{L^2}^2/\lambda)}
		\big[\mathds1_{\{|\lambda(\cX_\lambda-\langle\cN\rangle_0)|\leq\cK+1\}} e^{q\cW_\lambda(U_\lambda,\cX_\lambda)} \big]\dif\nu \leq C_{q,r}. \nonumber 
	\end{align}
	The last bound follows by the argument of \eqref{uniform:quantumside}, using Proposition~\ref{Quantum:exp:inte} with power $q$ and cutoff $\cK+1$. Since \eqref{uniform:cutoff:bound} bounds every finite moment of
	$e^{\cW(U)}g(\normord{\|U\|_{L^2}^2})$, we obtain \eqref{eq:trial:shifted:weight:Ls} by the preceding convergence in probability.
	
	\noindent
	\emph{Step 3.}
	We take an independent copy of $(\Omega,\nu)$, with Gaussian fields $U'_\kappa$ and $U'$. For the given Gaussian coordinates,
	let $\cX'_\kappa\sim\Pois(\|U'_\kappa\|_{L^2}^2/\kappa)$. Consider the pairing of the regularized fields $	\langle U_\la , U'_\kappa\ran=\sum_{j\in\bbZ^d}\sqrt{c_{\la,j} c_{\kappa,j}}		\overline{g}_j g'_j$.
	Following  \eqref{def:rough:Gaussian:pairing:revised}, we define $\langle U,U'\rangle$ as the	$L^2(\nu\otimes\nu)$ limit of
	$\sum_{|j|\leq L}\la_j^{-1}\overline{g}_jg'_j$.
	To compare it with the regularized pairings, we first use
	\eqref{ineq:elementary} to get
	\begin{align*}
		0\le \lambda_j^{-1}-\sqrt{c_{\lambda,j}c_{\kappa,j}}
		\le(\lambda_j^{-1}-c_{\lambda,j})
		+(\lambda_j^{-1}-c_{\kappa,j}) 
		\le C\min\{\lambda+\kappa,\lambda_j^{-1}\}.
	\end{align*} 
	The summation estimate used in Lemma~\ref{eigenvalue:bound1} then yields, as $\lambda,\kappa\to0$,
	\begin{align*}
		\|\langle U_\lambda,U'_\kappa\rangle-
		\langle U,U'\rangle\|_{L^2(\nu\otimes\nu)}^2
		=\sum_{j\in\bbZ^d}
		\left|\sqrt{c_{\lambda,j}c_{\kappa,j}}-\lambda_j^{-1}\right|^2
		\leq C \sum_{j\in\bbZ^d} \big| \min\{\lambda+\kappa,\lambda_j^{-1}\}\big|^2 \lesssim (\la+\kappa)^{\frac12}
		\longrightarrow0 .
	\end{align*}
	The difference belongs to the second homogeneous Gaussian chaos.
	Hypercontractivity therefore gives convergence in every finite
	$L^q(\nu\otimes\nu)$, together with uniform bounds in these spaces:
	\begin{align*}
		\|  \lan U_\la, U'_\kappa \ran  -
		\langle U,U'\rangle\|_{L^q(\nu\otimes\nu)} \longrightarrow 0, \qquad   	\sup_{\la,\kappa}\|\langle U_\la, U'_\kappa \rangle \|_{L^q (\nu \otimes \nu)}+ \|\langle U, U'\rangle \|_{L^q (\nu \otimes \nu)}<\infty.
	\end{align*}
	The same bounds and convergence hold on the joint
	Gaussian--Poisson space, since the pairings depend only on the
	Gaussian coordinates. Moreover, by $| |x|^{2r} -|y|^{2r} |\lesssim |x-y|( |x|^{2r-1}+ |y|^{2r-1})$ and H\"older's inequality, we obtain, as $\la, \kappa \to 0$,
	\begin{align}\label{Ula-ukappa:Lq}
		&	\big\|  |\langle U_\lambda,U'_\kappa\rangle|^{2r}
		- |\langle U,U'\rangle|^{2r} \big\|_{L^2(\nu\otimes\nu)}  
		\\ &  \quad  \lesssim  	\| \langle U_\lambda,U'_\kappa\rangle -\langle U,U' \rangle \|_{L^4(\nu\otimes\nu)}  \big(  	\|  \lan U_\la, U'_\kappa \ran  \|^{2r-1}_{L^{4(2r-1)}(\nu\otimes\nu)} +	\| \langle U,U'\rangle  \|^{2r-1}_{L^{4(2r-1)}(\nu\otimes\nu)}  \big) \longrightarrow 0. \nonumber
	\end{align}
	In this paragraph, write $\Gamma_{\ts,\lambda}$ for the trial state
	to make its parameter dependence explicit. The rank-one identity
	$\tr(|a\rangle\langle a||b\rangle\langle b|)
	=|\langle a,b\rangle|^2$ and
	\eqref{eq:trial:rdm:joint:representation} imply
	\begin{align}\label{eq:trial:rdm:HS:pairing}
		&\tr\big[
		(r!\lambda^r\Gamma_{\ts,\lambda}^{(r)})
		(r!\kappa^r\Gamma_{\ts,\kappa}^{(r)})\big]\nonumber\\
		&\quad=
		\frac{\displaystyle
			\iint_{\Omega\times\Omega}
			\mathbb E_{\Pois(\|U_\lambda\|_{L^2}^2/\lambda)
				\otimes\Pois(\|U'_\kappa\|_{L^2}^2/\kappa)}
			\big[ \mathcal Y_{r}(U_\la )  \mathcal Y_{r}(U'_\kappa )
			|\langle U_\lambda,U'_\kappa\rangle|^{2r}\big]
			\dif\nu\dif\nu}{
			\mathscr Z_\lambda^g\tr[\Gamma_0g(\lambda\cN^c)]
			\mathscr Z_\kappa^g\tr[\Gamma_0g(\kappa\cN^c)]}.
	\end{align}
	In the second free trace, $\Gamma_0$ and $\cN^c$ are evaluated at
	parameter $\kappa$.
	For each fixed pair of parameters, Fubini's theorem applies by
	\eqref{eq:trial:shifted:weight:uniform:moments} and the Gaussian
	moment bounds.
	We compare the integrands by replacing their three factors one at a time. The triangle inequality and H\"older's inequality give
	\begin{align*}
		& \iint_{\Omega\times\Omega}
		\mathbb E_{\Pois(\|U_\lambda\|_{L^2}^2/\lambda)
			\otimes\Pois(\|U'_\kappa\|_{L^2}^2/\kappa)}
		\big| \mathcal Y_{r}(U_\la )  \mathcal Y_{r}(U'_\kappa ) 
		|\langle U_\lambda,U'_\kappa\rangle|^{2r} -  \mathcal Y(U )  \mathcal Y(U') 
		|\langle U,U'\rangle|^{2r} \big| 
		\dif\nu\dif\nu
		\\ & \quad  \leq   \Big(\int_{\Omega}
		\mathbb E_{\Pois(\|U_\lambda\|_{L^2}^2/\lambda)}  \big| \mathcal Y_{r}(U_\la )  - \mathcal Y(U ) \big|^3
		\dif\nu\Big)^{\frac13}  \Big(\int_{\Omega}
		\mathbb E_{\Pois(\|U'_\kappa\|_{L^2}^2/\kappa)}  \big|
		\mathcal Y_{r}(U'_\kappa )   \big|^3
		\dif\nu \Big)^{\frac13} \|\langle U_\lambda,U'_\kappa\rangle\|_{L^{6r}(\nu \otimes \nu)}^{2r}
		\\ & \qquad +  \Big(\int_{\Omega}
		\mathbb E_{\Pois(\|U'_\kappa\|_{L^2}^2/\kappa)}  
		\big| \mathcal Y_{r}(U'_\kappa )  - \mathcal Y(U' )  \big|^3 
		\dif\nu \Big)^{\frac13}  \| \mathcal Y(U ) \|_{L^{3}(\nu)} \|\langle U_\lambda,U'_\kappa\rangle\|_{L^{6r}(\nu \otimes \nu)}^{2r}
		\\ & \qquad + \| \mathcal Y(U ) \|_{L^{2}(\nu)}   \| \mathcal Y(U' ) \|_{L^{2}(\nu)}  \big\| |\langle U_\lambda,U'_\kappa\rangle|^{2r}
		-|\langle U,U'\rangle|^{2r}\big\|_{L^2(\nu \otimes \nu)} .
	\end{align*}
	By \eqref{eq:trial:shifted:weight:Ls}, \eqref{eq:trial:shifted:weight:uniform:moments}, and \eqref{Ula-ukappa:Lq}, each term on the right-hand side tends to zero as $\lambda,\kappa\to0$. Moreover,
	\eqref{comparison:Llambdag-Lg} gives
	\begin{align}\label{eq:trial:normalizer:limit}
		\mathscr Z_\lambda^g\tr[\Gamma_0g(\lambda\cN^c)]
		\longrightarrow\mathscr Z>0. 
	\end{align}
	Using these two limits in \eqref{eq:trial:rdm:HS:pairing} gives
	\begin{align}\label{eq:trial:rdm:pairing:limit}
		&\tr\big[
		(r!\lambda^r\Gamma_{\ts,\lambda}^{(r)})
		(r!\kappa^r\Gamma_{\ts,\kappa}^{(r)})\big] \longrightarrow\frac1{\mathscr Z^2}
		\iint_{\Omega\times\Omega}
		e^{\cW(U)+\cW(U')}
		g(\normord{\|U\|_{L^2}^2})g(\normord{\|U'\|_{L^2}^2})
		|\langle U,U'\rangle|^{2r}\dif\nu\dif\nu.
	\end{align}
	Note that the mixed Hilbert--Schmidt inner product converges to the same finite limit independent of $\la$ and $\kappa$.
 	We expand the squared norm of the difference to deduce
	\begin{align*}
		\|r!\la^r\Gamma_{\ts,\la}^{(r)}
		-r!\kappa^r\Gamma_{\ts,\kappa}^{(r)}\|_{\gS^2}^2
		\longrightarrow0, \qquad \la,\kappa\to0.
	\end{align*}
	By completeness of $\gS^2$, $r!\la^r\Gamma_{\ts}^{(r)}$ converges to a positive Hilbert--Schmidt operator.

	\noindent \emph{Step 4.}
We compress	\eqref{eq:trial:rdm:joint:representation} by $P_L^{\otimes r}$ for fixed $L\in\N$. This
	replaces $U_\la$ with $P_LU_\la$ in the rank-one operator, with the weight and the conditional Poisson law unchanged:
	\begin{align*}
		P_L^{\otimes r} (	r!\la ^r\Gamma_{\ts}^{(r)} ) P_L^{\otimes r}
		=\frac{1}{\mathscr Z_\la^g\tr[\Gamma_0g(\la \cN^c)]}
		\int_\Omega \mathbb E_{\Pois(\|U_\la\|_{L^2}^2/\la)}
		\big[		|(P_LU_\la)^{\otimes r}\ran \lan (P_LU_\la)^{\otimes r}|		\mathcal Y_{r}(U_\la ) 		\big]\dif\nu.
	\end{align*}
 For every finite $q\geq 1$, it follows that $\|P_LU_\la- P_LU\|_{L^q(\nu)} \to 0$. We then use the independent primed copy from Step~3 and the same argument as in \eqref{Ula-ukappa:Lq} to obtain, as $\lambda\to0$,
	\begin{align*}
		\big\|  |\lan P_L U_\la, P_L U'_\la \ran |^{2r}- |\lan P_L U, P_L U '\ran |^{2r} \big\|_{L^q(\nu\otimes\nu)} +  \big\|  |\lan P_L U_\la, P_L U' \ran|^{2r}	- |\lan P_L U, P_L U' \ran|^{2r} \big\|_{L^q(\nu \otimes \nu)} & \longrightarrow 0.
	\end{align*}
	All these norms are bounded	uniformly for sufficiently small $\la$.
Combining these limits, \eqref{eq:trial:shifted:weight:Ls} and \eqref{eq:trial:normalizer:limit}, we
	repeat the Hilbert--Schmidt pairing argument in
	\eqref{eq:trial:rdm:HS:pairing}--\eqref{eq:trial:rdm:pairing:limit} to deduce that as $\la \to 0$,
	\begin{align*}
		&P_L^{\otimes r}(r!\la^r\Gamma_{\ts}^{(r)})P_L^{\otimes r}
		\longrightarrow
		\frac1{\mathscr Z}\int_\Omega
		|(P_LU)^{\otimes r}\rangle\langle(P_LU)^{\otimes r}|
		e^{\cW(U)}g(\normord{\|U\|_{L^2}^2})\dif\nu 
		=\gamma_{\mu,L}^{(r)} ,\qquad 	\text{in }  \gS^2.
	\end{align*}
	Thus, the Hilbert--Schmidt limit has the finite spectral compression given by \eqref{def:gamma:mu:L}. By \eqref{eq:gamma:mu:projected:identity} and the density of finite spectral tensors, the limit equals $\gamma_\mu^{(r)}$. This proves \eqref{eq:trial:rdm:S2:limit}.
	The bound \eqref{eq:trial:rdm:S2:bound} follows from convergence
	in norm.
\end{proof}

We next bound the kernels of the interacting density matrices pointwise by the free kernels and obtain uniform Hilbert--Schmidt bounds. For the initial step, we use the Feynman--Kac representation originating in \cite{Gin65a, Gin65b, Gin65c, Gin71} (see also \cite{FKSS20, FKSS23, GSS26, Lia26a}) to write the partition functions and density matrices as closed-loop and open-path expansions, while preserving the particle-number cutoff. The main estimates appear in the next step: we fix the open paths and control the loop expectation of the focusing weight uniformly over these paths. Our key observation is that adding particles along the open paths can only decrease the negative parts of the renormalized fluctuations of nonnegative operators. With the number cutoff, this allows us to use Proposition~\ref{tail:positive:channel4} to obtain a uniform bound.

\begin{proposition}\label{pro:pointwise:kernel}
	\label{lemma:ginibre:domination}
For every integer $r\geq1$, there is $C_r<\infty$ such that, for all sufficiently small
	$\la>0$ and almost every $\bx, \by \in(\mathbb T^d)^r$,
	\begin{align*}
		0\leq(\Gamma_\la^g)^{(r)}(\bx;\by)
		\leq C_r\Gamma_0^{(r)}(\bx;\by), \qquad 	\la^r\big\|(\Gamma_\la^g)^{(r)}\big\|_{\gS^2}\leq C_r.
	\end{align*}
\end{proposition}
\begin{proof}
	 \noindent
	 \emph{Step 1: Closed-loop and open-path representations.}
	 For $x,y\in\mathbb T^d$ and $t>0$, let $\bbM^t_{x,y}(\dif\omega)$ be the
	 unnormalized Brownian bridge measure on continuous paths from $x$ to $y$ over $[0,t]$, with total mass $e^{-th}(x,y)$.  We apply the Feynman--Kac formula (see, e.g., \cite[Lemma~2.1 and (3.1)]{FKSS22}) at time $\lambda$ to $\sum_{j=1}^n h_j-\la^{-1}\bbW_{\la,n}$ and join the bridges as in \cite[(D.1)--(D.2)]{Lia26a}. Note that the particle-number cutoff acts as the scalar $g(\la(n-\lan \cN \ran_0))$ on the $n$-particle sector. Hence, it remains unchanged when we join the bridges into loops and open paths. Let $\eta=\{\eta_1,\eta_2, \ldots \}$ be a finite configuration of loops or paths with durations $k_j \la $, $k_j \in \N$. At time $s\in [0,\la)$, define the finite multiset of particle positions and the total particle number
	  \begin{align*}
	  	\mathfrak X_s(\eta)	=\bigcup_{j} \bigcup_{r=0}^{k_j-1}\{\eta_j(s+r\la)\},\qquad  n(\eta)= |\mathfrak X_s(\eta)|=\sum_{j} k_j ,
	  \end{align*}
	  where $\cup$ denotes multiset union, counting repeated positions with their multiplicities. We use $\zeta$ and $\omega$ to represent closed loops and open paths separately. We define the joint interaction by
	  \begin{align*}
	  	\mathbb V_\la(\zeta,\omega) =\frac1\la \int_0^\lambda 	\bbW_{\la,n(\zeta)+n(\omega)}  	\big(\mathfrak X_s(\zeta)\cup \mathfrak X_s(\omega)\big) \dif s, \qquad 	\mathbb V_\la(\zeta)= 	\mathbb V_\la(\zeta,\varnothing) .
	  \end{align*}
	 Let $	\mathcal L_\la(\dif\zeta) =\sum_{k\geq1}\frac1k\int_{\mathbb T^d}
	 \bbM^{k\la}_{x,x}(\dif\zeta) \dif x$ be the free loop intensity. For the partition function, the cutoff acts on the total particle number $n(\zeta)$. Following the argument from \cite[(D.3)--(D.6)]{Lia26a} and incorporating the cutoff into the loop representation \cite[(D.7)]{Lia26a}, we obtain
	 \begin{equation}\label{eq:loop:intensity:partition}
	 	\cZ_\lambda^g
	 	=\sum_{N\geq0}\frac1{N!}\int
	 	g\big(\lambda(n(\zeta)-\langle\cN\rangle_0)\big)
	 	e^{\mathbb V_\lambda(\zeta)}
	 	\prod_{j=1}^N\mathcal L_\lambda(\dif\zeta_j).
	 \end{equation}
	 	 For a nonnegative measurable $F$ unchanged by
	 reordering the loops, define the free-loop expectation
	 \begin{equation}\label{eq:loop:free:expectation}
	 	\mathbb E_{\mathrm{loop}}[F]
	 	:=\frac1{\cZ_0}\sum_{N\geq0}\frac1{N!}
	 	\int F(\zeta_1,\ldots,\zeta_N)
	 	\prod_{j=1}^N\mathcal L_\lambda(\dif\zeta_j).
	 \end{equation}
	 By \cite[(D.8)]{Lia26a}, we have $\mathbb E_{\mathrm{loop}}[1] =\cZ_0^{-1}\exp(\int\mathcal L_\la)=1$. Dividing \eqref{eq:loop:intensity:partition} by
	 $\cZ_0$, we obtain
	 \begin{equation}\label{eq:loop:partition:formula}
	 	\frac{\cZ_\la^g}{\cZ_0}	=\mathbb E_{\mathrm{loop}} \Big[	g\big(\la(n(\zeta)-\langle\cN\rangle_0)\big)
	 	e^{\mathbb V_\la(\zeta)}\Big].
	 \end{equation}
	 For the $r$-particle density kernel, we define the open-path measure
	 \begin{equation}\label{eq:loop:open:measure}
	 	\bbM_{\la;\bx,\by}^{(r)}(\dif \omega)
	 	:=\frac1{r!}\sum_{\pi\in S_r}	\sum_{k_1,\ldots,k_r\geq1}
	 	\prod_{i=1}^r 	\bbM^{k_i\la}_{x_i,y_{\pi(i)}}  (\dif\omega_i).
	 \end{equation}
	 Since the original particle number is $n(\zeta)+n(\omega)$, it follows from the open-path expansion \cite[(D.16)]{Lia26a} and
	 \eqref{eq:loop:free:expectation} that
	 \begin{align} \label{eq:loop:reduced:formula}
	 	(\Gamma_\la^g)^{(r)}(\bx;\by)=\frac{\cZ_0}{\cZ_\la^g}
	 	\int\mathbb E_{\mathrm{loop}}\Big[
	 	g\big(\la(n(\zeta)+n(\omega)-\lan \cN\ran_0)\big)
	 	e^{\mathbb V_\la(\zeta,\omega)}
	 	\Big]	\bbM_{\la;\bx,\by}^{(r)}(\dif\omega).
	 \end{align}

\noindent
\emph{Step 2: Kernel domination and the Hilbert--Schmidt bound.}
Let us now bound the loop expectation in
\eqref{eq:loop:reduced:formula} uniformly in $\omega$. To apply
the quantum downward-fluctuation bound, we first show that $\mathfrak X_s(\zeta)$ has the same law as the particle positions under the free Gibbs state. For a bounded Borel function $F\geq 0$ on $\mathbb T^d$, we use \eqref{eq:loop:free:expectation} and join bridges at the times $j\la $ to derive
\begin{align}\label{eq:loop:time:slice:laplace}
	\mathbb E_{\rm loop} \big[ e^{-\sum_{x\in \mathfrak X_0(\zeta)}F(x)}\big]
	&=\exp \Big \{\sum_{m\ge 1} \frac1m	\Big(  \tr  \big[(e^{-\la  h/2}e^{-F}
	e^{-\la h/2})^m\big] 	-\tr(e^{-m\la h})\Big)\Big\} \nonumber
	\\ &=\frac{\det(1-e^{-\la h})}	{\det(1-e^{-\la h/2}	e^{-F}  e^{-\la h/2})}
	=\tr\big[\Gamma_0 e^{-\dif\Gamma(F)}\big].
\end{align}
The Fredholm determinants are well-defined here, as
$0\leq e^{-\la h/2}e^{-F}e^{-\la h/2} < 1$ and $\tr(e^{-\la h/2}e^{-F}e^{-\la h/2} )<\infty$. Observe that for $0<s<\lambda$, the two segments adjacent to the loop root have lengths $s$ and $\lambda-s$. Using the cyclicity of the trace, we can combine their heat-semigroup factors to obtain $e^{-\la h}$. Thus \eqref{eq:loop:time:slice:laplace} also holds with
$\mathfrak X_s(\zeta)$ in place of $\mathfrak X_0(\zeta)$.
Since  the law of finite point configurations is determined by Laplace functionals, we conclude that for every bounded nonnegative measurable $\Phi$, 
\begin{equation}\label{eq:loop:time:slice:law}
	\mathbb E_{\mathrm{loop}}  \big[ \Phi (\mathfrak X_s(\zeta))\big]
	=\frac1{\cZ_0}\sum_{n\geq0}	\tr_{\gH^{\otimes_s n}}\Big[	e^{-\la \sum_{j=1}^n h_j} \Phi_n \Big] .
\end{equation}
Here, $\Phi_n$ is the multiplication operator on $\gH^{\otimes_s n}$ given by the symmetric function $\Phi (\{ x_1, \ldots, x_n\})$. This  identity is then extended to every nonnegative measurable $\Phi$ by monotone convergence.

 For a finite multiset $\mathfrak X$ and a bounded complex-valued Borel function $f$, define
\begin{align*}
	Y_\la(f;\mathfrak X)	:=\la\sum_{x\in\mathfrak X}f(x) -\la \lan \dif\Gamma(f)\ran_0.
\end{align*}
In particular,
$Y_\la(1;\mathfrak X)= \la(|\mathfrak X|-\lan\cN\ran_0)$. 
If $f\geq 0$, adding points can only decrease the negative part:
\begin{equation*}
	Y_\la(f; \mathfrak X_s(\zeta)\cup \mathfrak X_s(\omega))_-
	\leq Y_\la(f;\mathfrak X_s(\zeta)) _-.
\end{equation*}
For real $f$ with $|f|\leq1$, we have $0\leq1\pm f\leq2$ and on
$|Y_\la(1;\mathfrak X)|\leq\cK$,
\begin{align*}
	|Y_\la(f;\mathfrak X)|	\leq\cK+Y_\la (1+f;\mathfrak X)_-+Y_\la(1-f;\mathfrak X)_-.
\end{align*}
On $|\la(n(\zeta)+n(\omega)-\lan\cN\ran_0)|\leq\cK$, the above two bounds give
\begin{align}\label{eq:loop:buffer:channel}
	|Y_\lambda(f;\mathfrak X_s(\zeta)\cup \mathfrak X_s(\omega))|
	\leq\cK+Y_\lambda(1+f;\mathfrak X_s(\zeta))_-
	+Y_\lambda(1-f;\mathfrak X_s(\zeta))_-.
\end{align}
The right-hand side depends only on the closed loops.
By \eqref{eq:loop:time:slice:law} and
Proposition~\ref{tail:positive:channel4}, we have for every finite $p\geq0$,
\begin{align*}
	\mathbb E_{\mathrm{loop}}
	\Big[	e^{p |Y_\la(1\pm f ;\mathfrak X_s(\zeta))_- |^2}\Big] =
	\frac1{\cZ_0}	\sum_{n\ge0}	\tr_{ \gH^{\otimes_s n}}
	\Big[	e^{-\la \sum_{j=1}^n h_j}
	e^{p|Y_\la (1\pm f)_-|^2}	\big|_{\gH^{\otimes_s n}}\Big]
= \tr \Big[	\Gamma_0e^{p |Y_\la(1\pm f)_-|^2}	\Big] \le C_p,
\end{align*}
uniformly in $0<\la \leq1$, $0\leq s<\la$, and real $f$ with $|f|\leq1$. Using $(a+b+c)^2\leq3(a^2+b^2+c^2)$ in
\eqref{eq:loop:buffer:channel} and applying the Cauchy--Schwarz inequality, we obtain
for every finite $b\geq0$
\begin{align}\label{eq:loop:buffer:single:mode}
	&	\mathbb E_{\rm loop}\Big[
	e^{b|Y_\lambda(f;\mathfrak X_s(\zeta)\cup \mathfrak X_s(\omega) )|^2}
	\mathds1_{\{|
		\lambda(n(\zeta)+n(\omega)-\langle\cN\rangle_0)|\leq\cK\}}
	\Big] \nonumber 
	\\ &\qquad  \leq e^{3b\cK^2} \prod_{\epsilon = \pm1}	\left(
	\mathbb E_{\mathrm{loop}}\Big[ 
	e^{6b|Y_\lambda(1+\epsilon f;\mathfrak X_s(\zeta))_-|^2}\Big]
	\right)^{1/2} \leq C_{b,\cK},
\end{align}
uniformly in $\la $, $ s$, $\omega$ and $f$ as above.
Using $|Y_\la(e_q;\mathfrak X)|^2 =|Y_\la(c_q;\mathfrak X)|^2
+|Y_\la ( s_q;\mathfrak X)|^2$ and applying Cauchy--Schwarz again proves
\eqref{eq:loop:buffer:single:mode} with $f$ replaced by $e_q$, uniformly in
$q\in\mathbb Z^d$.
To sum over the Fourier modes, we recall that $	\bbW_{\lambda,|\mathfrak X|}(\mathfrak X)
=\frac12\sum_{q\in\mathbb Z^d}\widehat w(q)
|Y_\lambda(e_q;\mathfrak X)|^2$ and set
$L_w=\sum_q\widehat w(q)$. We only need to consider $L_w>0$. Jensen's inequality
with weights $\widehat w(q)/L_w$ implies
\begin{align*}
	e^{ \bbW_{\la,|\mathfrak X|}(\mathfrak X)}=e^{\sum_q\frac{\widehat w(q)}{L_w}		\frac{ L_w}{2}|Y_\la(e_q;\mathfrak X)|^2} \leq\sum_q\frac{\widehat w(q)}{L_w}	e^{ L_w|Y_\la(e_q;\mathfrak X)|^2/2}.
\end{align*}
We then apply \eqref{eq:loop:buffer:single:mode} to the combined configuration $\mathfrak X_s(\zeta)\cup \mathfrak X_s(\omega)$ to obtain
\begin{align*}
	\sup_{0<\la \leq1}\sup_{0\leq s <\la}\sup_\omega \mathbb E_{\rm loop} \Big[ 	e^{\bbW_{\lambda, n(\zeta)+n(\omega) }(\mathfrak X_s(\zeta) \cup \mathfrak X_s(\omega) )}   \mathds1_{\{|
		\la(n(\zeta)+n(\omega)-\langle\cN\rangle_0)|\leq\cK\}} \Big]  <\infty.
\end{align*}
Since the cutoff is independent of $s$, we use Jensen's inequality for the time average of the interaction to obtain
\begin{align}\label{eq:loop:buffer:time:average}
	&\sup_{0<\lambda\leq1}\sup_\omega
	\mathbb E_{\rm loop} \bigg[ 	\exp \Big\{\frac 1\lambda\int_0^\la
	\bbW_{ \la,n(\zeta)+n(\omega)}
	(\mathfrak X_s(\zeta)\cup \mathfrak X_s(\omega))\,\dif s\Big\}
	\mathds1_{\{| 		\la(n(\zeta)+n(\omega)-\lan\cN\rangle_0)|\leq\cK\}} \bigg]<\infty.
\end{align}
This implies that the loop expectation in \eqref{eq:loop:reduced:formula} is
uniformly bounded since $0\leq g\leq\|g\|_{L^\infty}\mathds1_{[-\cK,\cK]}$. Since $\mathbb V_\la \geq0$, we combine
\eqref{eq:loop:partition:formula}, \eqref{eq:loop:time:slice:law}
and \eqref{lower:bound:for:tr(Gamma_0g(N))} to obtain, for all sufficiently
small $\la>0$,
\begin{align*}
	\frac{\cZ_\lambda^g}{\cZ_0}
	\geq\mathbb E_{\rm loop}\big[ 
	g\big(\lambda(n(\zeta)-\langle\cN\rangle_0)\big) \big] 
	=\tr[\Gamma_0g(\lambda\cN^c)]\geq C>0.
\end{align*}
The total mass of \eqref{eq:loop:open:measure} is
\begin{align}\label{eq:loop:open:free:mass}
	\int 	\bbM_{\la;\bx,\by}^{(r)}(\dif\omega)	&=\frac1{r!}\sum_{\pi \in S_r}\prod_{i=1}^r	\bigg(\sum_{m\geq1}e^{-m\la h}(x_i,y_{\pi(i)})\bigg)=\frac1{r!}\sum_{\pi \in S_r}\prod_{i=1}^r	\Gamma_0^{(1)}(x_i,y_{\pi(i)})	=\Gamma_0^{(r)}(\bx;\by).
\end{align}
Combining these bounds with \eqref{eq:loop:reduced:formula} and
\eqref{eq:loop:buffer:time:average}, we conclude that for all sufficiently small $\la>0$ and almost every $\bx,\by\in(\mathbb T^d)^r$,
\begin{equation*}
	0\leq(\Gamma_\la^g)^{(r)}(\bx;\by) \leq C_r\Gamma_0^{(r)}(\bx;\by).
\end{equation*}
The free density matrix $\Gamma_0^{(r)}$ is the restriction of
$((e^{\lambda h}-1)^{-1})^{\otimes r}$ to $\gH^{\otimes_s r}$, which can only decrease the Hilbert--Schmidt norm.
Using $\lambda(e^{\lambda h}-1)^{-1}\leq h^{-1}$ gives
\begin{align*}
	\lambda^r\big\|(\Gamma_\lambda^g)^{(r)}\big\|_{\gS^2}
	\leq C_r\lambda^r\|\Gamma_0^{(r)}\|_{\gS^2}
	\leq C_r\big\|\lambda(e^{\lambda h}-1)^{-1}\big\|_{\gS^2}^{\,r}
	\leq C_r\big(\tr_{\gH}h^{-2}\big)^{r/2}.
\end{align*}
Since $\tr(h^{-2})<\infty$, this proves
the uniform bound and completes the proof of
Proposition~\ref{lemma:ginibre:domination}.
\end{proof}

\subsection{Convergence of density matrices}
\label{sec:density:matrix:convergence}
We are now ready to prove convergence of the density matrices in
Theorem~\ref{main:thm} and Corollaries~\ref{cor:relative:trace} and \ref{cor:kernel:Lq}.
\begin{proof}[Proof of \eqref{convergence:density:matrix}]
The relative entropy identity and the Berezin--Lieb estimate \eqref{upper:bound:to:finite:dimension} give
\begin{align}\label{relative:entropy:ineq}
	0\leq \cH(\Gamma_\ts,\Gamma_\la^g)
	&=\cH(\Gamma_\ts,\Gamma_0^g)	-\tr_{\gF}(\bbW_\la\Gamma_\ts)
	+\log\frac{\cZ_\la^g}{\cZ_0^g} \leq \log\frac{\cZ_\la^g}{\cZ_0^g}
	-\log\mathscr Z_\la^g.
\end{align}
By \eqref{Zlambdag/Z0g:to},
\eqref{eq:trial:normalizer:limit} and Proposition~\ref{lemma:non-interacting}, we have
\begin{align*}
	\mathscr Z_\lambda^g\longrightarrow
	\frac{\mathscr Z}
	{\textstyle\int g(\normord{\|u\|_{L^2}^2})\,\dif\mu_0(u)},
	\qquad
	\frac{\cZ_\lambda^g}{\cZ_0^g}\longrightarrow
	\frac{\mathscr Z}
	{\textstyle\int g(\normord{\|u\|_{L^2}^2})\,\dif\mu_0(u)}.
\end{align*}
Since the limits are the same and strictly positive, Pinsker's inequality (see, e.g., \cite[Section 2]{CL14}) and \eqref{relative:entropy:ineq} give
\begin{align}\label{eq:trial:Gibbs:trace:convergence}
	\cH(\Gamma_\ts,\Gamma_\la^g)\longrightarrow0,
	\qquad 	\|\Gamma_\ts-\Gamma_\la^g\|_{\gS^1}
	\leq\sqrt{2\cH(\Gamma_\ts,\Gamma_\la^g)}\longrightarrow0.
\end{align}
 To deduce the convergence of the density
matrices, we recall
\cite[Lemma~11.4]{LNR21}:
for states $\Gamma$ and $\Gamma'$ on bosonic Fock space that
	commute with the number operator, and every $r\geq 1$,
	\begin{align}\label{HS:densiity:matrix}
		\|\Gamma^{(r)}-\Gamma'^{(r)}\|_{\gS^2}^2
		\leq C_r\|\Gamma-\Gamma'\|_{\gS^1}
		\sum_{r\leq \ell\leq 2r}	\big(\|\Gamma^{(\ell)}\|_{\gS^2}
		+\|\Gamma'^{(\ell)}\|_{\gS^2}\big).
	\end{align}
By Propositions~\ref{prop:trial:rdm:S2} and~\ref{lemma:ginibre:domination}, there exists $\lambda_0\in(0,1)$ such that, for $\ell= r,\ldots,2r$,
\begin{align*}
	\sup_{0 < \la <\la_0} \lambda^\ell\|(\Gamma_\lambda^g)^{(\ell)}\|_{\gS^2}<\infty,  \qquad  \sup_{0 < \la <\la_0} \lambda^\ell\|(\Gamma_{\ts})^{(\ell)}\|_{\gS^2}<\infty.
\end{align*}
Since both states commute with the number operator, we combine \eqref{eq:trial:Gibbs:trace:convergence} with \eqref{HS:densiity:matrix} to deduce, as $\lambda\to0$,
\begin{align*}
	\lambda^{2r}	\|\Gamma_\ts^{(r)}-(\Gamma_\la^g)^{(r)}\|_{\gS^2}^2
	&\leq C_r\|\Gamma_\ts-\Gamma_\la^g\|_{\gS^1}
	\sum_{\ell=r}^{2r}\la^{2r-\ell}	\Big(\la^\ell\|\Gamma_\ts^{(\ell)}\|_{\gS^2}	+\la^\ell\|(\Gamma_\la^g)^{(\ell)}\|_{\gS^2}\Big)
\lesssim_r\|\Gamma_\ts-\Gamma_\la^g\|_{\gS^1} \longrightarrow 0.
\end{align*}
Finally, the triangle inequality and Proposition~\ref{prop:trial:rdm:S2} imply
\begin{align*}
	\|r!\lambda^r(\Gamma_\lambda^g)^{(r)}-\gamma_\mu^{(r)}\|_{\gS^2}
	&\leq r!\lambda^r
	\|(\Gamma_\lambda^g)^{(r)}-\Gamma_\ts^{(r)}\|_{\gS^2}
	+\|r!\lambda^r\Gamma_\ts^{(r)}-\gamma_\mu^{(r)}\|_{\gS^2}
	\longrightarrow0.
\end{align*}
This proves
\eqref{convergence:density:matrix} and completes the proof of
Theorem~\ref{main:thm}.
\end{proof}

\begin{proof}[Proof of Corollary~\ref{cor:relative:trace}]
	We first show
	\begin{align}\label{def:relative:classical:trace}
		\gamma_\mu^{(1)}-h^{-1}
		&=\lim_{L\to\infty} \int |P_Lu\rangle\langle P_Lu|
		\big(\dif\mu(u)-\dif\mu_0(u)\big)	\qquad 	\text{in }  \gS^1,
	\end{align}
	where $P_L$ is the spectral projection defined in \eqref{def:spectral:projec}. Define the finite-rank and self-adjoint operator
	\begin{align*}
		T_L:=\int |P_Lu\rangle\lan P_Lu|
		\big(\dif\mu(u)-\dif\mu_0(u)\big) =\int |P_Lu\ran \lan P_Lu|\big(G(u)-1\big)\dif\mu_0(u).
	\end{align*}
For a bounded self-adjoint operator $A$ and $M\geq L\geq1$, set $B=P_MAP_M-P_LAP_L$. Since $\int (G-1 )\dif\mu_0(u)=0$, we have
	\begin{align*}
		\tr\big[A(T_M-T_L)\big]	=\int\lan u, B u\ran
		\big(G(u)-1\big)\dif\mu_0(u) =\int\Big(\lan u,B u\ran
		-\tr\big[B h^{-1}\big]\Big)	\big(G(u)-1\big)\dif\mu_0(u).
	\end{align*}
	Wick's theorem (see, e.g., \cite[Lemma~5.2]{LNR21}), the Cauchy--Schwarz inequality and \eqref{eq:normalized:focusing:Lp} give
	\begin{align*}
		\big|\tr\big[A(T_M-T_L)\big]\big|
		&\leq\big\|\lan u,Bu\ran-\tr(Bh^{-1})\big\|_{L^2(\mu_0)}
		\|G-1\|_{L^2(\mu_0)}\\
		&\leq C\big\|h^{-1/2}Bh^{-1/2}\big\|_{\gS^2} \leq C\|A\|_{\mathrm{op}}
		\|(P_M-P_L)h^{-1/2}\|_{\gS^4}
		\|h^{-1/2}\|_{\gS^4}.
	\end{align*}
	Taking the supremum over self-adjoint $A$ with $\|A\|_{\mathrm{op}}\leq1$ yields that as $M\geq L\to\infty$,
	\begin{align*}
		\|T_M-T_L\|_{\gS^1}	\leq C\Big(\tr\big[(P_M-P_L)h^{-2}\big]\Big)^{1/4}
		\longrightarrow0.
	\end{align*}
Thus $T_L$ converges in $\gS^1$.
	By Proposition~\ref{prop:classical:density:S2:focusing} and
	$P_Lh^{-1}P_L\to h^{-1}$ in $\gS^2$, we also have
	$T_L\to\gamma_\mu^{(1)}-h^{-1}$ in $\gS^2$.
	Since convergence in $\gS^1$ implies convergence in $\gS^2$, this gives \eqref{def:relative:classical:trace}. Set
	\begin{align*}
		\widehat{\Gamma}_\la
		:=\la \big((\Gamma_\la^g)^{(1)}-\Gamma_0^{(1)}\big),	\qquad
		\widehat{\gamma}:=\gamma_\mu^{(1)}-h^{-1}.
	\end{align*}
	Theorem~\ref{main:thm} and $\lambda(e^{\lambda h}-1)^{-1}\to h^{-1}$ in $\gS^2$ imply
	\begin{align}\label{eq:relative:HS:limit}
	\big\|	\widehat{\Gamma}_\lambda- \widehat{\gamma}\big\|_{\gS^2} \longrightarrow 0.
	\end{align}
For convergence in trace norm, we apply \cite[Theorem~6.1]{LNR21} with
	one-particle operator $\la h$. Together with Proposition~\ref{Uni:rela:entr}, this gives for all sufficiently small
	$\la>0$, 
	\begin{align}\label{eq:relative:weighted:HS}
		\big\|h^{1/2}\widehat{\Gamma}_\la h^{1/2}\big\|_{\gS^2}
		&\leq2\sqrt{\cH(\Gamma_\la^g,\Gamma_0)}
		\Big(\sqrt{2}+\sqrt{\cH(\Gamma_\la^g,\Gamma_0)}\Big)
		\leq C.
	\end{align}
	Let $Q_L=\mathds{1}_{\gH}-P_L$. The triangle inequality and Schatten H\"older's inequality yield
	\begin{align*}
		\|\widehat{\Gamma}_\lambda-\widehat{\gamma}\|_{\gS^1}
		&\leq\|P_L(\widehat{\Gamma}_\lambda-\widehat{\gamma})\|_{\gS^1}
		+\|Q_L\widehat{\Gamma}_\lambda\|_{\gS^1}
		+\|Q_L\widehat{\gamma}\|_{\gS^1}\\
		&\leq\|P_L\|_{\gS^2}
		\|\widehat{\Gamma}_\lambda-\widehat{\gamma}\|_{\gS^2}+\|Q_Lh^{-1/2}\|_{\gS^4}
		\big\|h^{1/2}\widehat{\Gamma}_\lambda h^{1/2}\big\|_{\gS^2}
		\|h^{-1/2}\|_{\gS^4}
		+\|Q_L\widehat{\gamma}\|_{\gS^1}.
	\end{align*}
Taking $\lambda\to0$ for fixed $L$ and using \eqref{eq:relative:HS:limit}--\eqref{eq:relative:weighted:HS}, we obtain
	\begin{align*}
		\limsup_{\lambda\to0}
		\|\widehat{\Gamma}_\lambda-\widehat{\gamma}\|_{\gS^1}
		\leq C\Big(\tr\big[Q_Lh^{-2}\big]\Big)^{1/4}
		+\|Q_L\widehat{\gamma}\|_{\gS^1}.
	\end{align*}
Since $ \widehat{\gamma}, h^{-2} \in\gS^1$ and $Q_L\to0$ strongly, the above two terms tend to zero as $L\to\infty$. Thus, $	\lim_{\la \to0}
	\|\widehat{\Gamma}_\la -\widehat{\gamma}\|_{\gS^1}=0$,
	which proves Corollary~\ref{cor:relative:trace}.
\end{proof}

\begin{proof}[Proof of Corollary~\ref{cor:kernel:Lq}]
The heat kernel has the Gaussian representation
\begin{align*}
	e^{-th}(x,y)=\frac{e^{-t}}{(4\pi t)^{d/2}}
	\sum_{\ell\in\mathbb Z^d}  e^{- |x-y+\ell|^2 /(4t)}.
\end{align*}
Since the spatial exponential increases with $t$, we directly compare the nonnegative summands to obtain $e^{-n\la  h}(x,y) \allowbreak \leq e 2^{d/2}e^{-th} (x,y)$ for $0<\la \leq1$, $n\geq1$, and $n \la \leq t\leq(n+1)\la $. We then integrate over these time intervals and sum over $n\geq1$ to deduce
	\begin{align*}
		0\leq \la  \Gamma_0^{(1)}(x,y)=\la \sum_{n\geq1} e^{-n\la  h} (x,y)
		\leq C\int_0^\infty e^{-t h}(x,y)\dif t	=C h^{-1}(x,y).
	\end{align*}
	By the quasi-free identity \eqref{eq:loop:open:free:mass} and Proposition~\ref{lemma:ginibre:domination}, we get
	\begin{align*}
		0\leq r! \lambda^r(\Gamma_\la^g)^{(r)}(\bx;\by)
		\leq C_r r! \la^r\Gamma_0^{(r)}(\bx;\by)
		\leq C_r\sum_{\sigma \in S_r}\prod_{j=1}^r
		h^{-1}(x_j, y_{\sigma (j)}).
	\end{align*}
	The Green kernel belongs to $L^p((\mathbb T^d)^2)$ for every
	$1\leq p<\infty$ in dimension two and every $1\leq p<3$ in
	dimension three. Since  the pairs $(x_j,y_{\sigma(j)})$ use disjoint integration variables, we have
	\begin{align*}
		\big\|r!\la^r(\Gamma_\la^g)^{(r)}(\cdot;\cdot)
		\big\|_{L^p((\mathbb T^d)^{2r})} \leq C_r\sum_{\sigma\in S_r}
		\bigg\|\prod_{j=1}^r h^{-1}(x_j,y_{\sigma(j)})
		\bigg\|_{L^p((\mathbb T^d)^{2r})} \leq C_r\|h^{-1}(\cdot,\cdot)\|_{L^p((\mathbb T^d)^2)}^{\,r}
		<\infty,
	\end{align*}
	uniformly for all sufficiently small $\lambda$.
	Theorem~\ref{main:thm} gives convergence in $L^2$. Fatou's lemma then gives
	\begin{align*}
		\|\gamma_\mu^{(r)}(\cdot;\cdot)\|_{L^p((\mathbb T^d)^{2r})}
		\leq\liminf_{\lambda\to0}
		\big\|r!\lambda^r(\Gamma_\lambda^g)^{(r)}(\cdot;\cdot)
		\big\|_{L^p((\mathbb T^d)^{2r})}
		<\infty.
	\end{align*}
	On $(\mathbb T^d)^{2r}$, $L^2$ convergence implies $L^q$ convergence
	for $1\leq q\leq2$. For $q>2$ in the stated range, choose an
	admissible $p>q$ and interpolate between $L^2$ convergence and the
	uniform $L^p$ bound. This proves \eqref{convergence:kernel:Lq}.
\end{proof}

\appendix
\renewcommand{\appendixname}{Appendix~\Alph{section}}

\renewcommand{\theequation}{A.\arabic{equation}}
\section{Auxiliary estimates}\label{app:auxilary}
This appendix collects auxiliary estimates used in the main text.
We begin with moment and tail bounds for Poisson random variables.
\begin{lemma}\label{lemma:pois:estimate}
	Let $N\sim\operatorname{Pois}(\delta)$ with $\delta \ge0$.
	For every $s\ge1$, there exists a constant $C_s<\infty$,
	independent of $\delta$, such that
	\begin{align*}
		\mathbb E|N-\delta|^s
		\le C_s\big(\delta^{s/2}+1\big).
	\end{align*}
	Moreover, for every $\lambda>0$ and $y>0$,
	\begin{align*}
		\mathbb P\big(|\lambda N-\lambda\delta|\ge y\big)
		\le 		2e^{	- y^2/ [2(\lambda^2\delta+\lambda y)]}. 
	\end{align*}
\end{lemma}
\noindent
See \cite[Sections~2.2 and~2.4]{BLM13}, in particular
\cite[Theorem~2.3]{BLM13}, for a proof. We will also use the following discrete convolution estimate;
see \cite[Lemma~3.4]{OOT24} and \cite[Lemma~A.3]{NZZ26a}.
\begin{lemma}\label{discrete:convolution}
	Let $d \geq 2$ and $\alpha,\beta \in \R$ satisfy $\alpha + \beta >d$ and $\beta <d$. Then
	\begin{align*}
		\sum_{n_1 \in \mathbb Z^d} \frac{1}{\langle n_1 \rangle^\alpha \langle n_1 +n \rangle^\beta } \lesssim \langle n \rangle^{-\beta+s} , 
	\end{align*}
	for every $n \in \mathbb Z^d$. Here $s=\max(d-\alpha,0)$ if
	$\alpha\neq d$; any $s>0$ is allowed if $\alpha=d$.
	In dimension two, we also have the borderline estimate
	\begin{align*}
		\sum_{n_1 \in \mathbb Z^2} \frac{1}{\langle n_1 \rangle^2 \langle n_1 +n \rangle^2 } \lesssim \frac{\log (2+|n|)}{\langle n \rangle^2}.
	\end{align*}
\end{lemma}
The next lemma gives the asymptotic behavior of the expected particle
number in the free state in dimensions two and three.
\begin{lemma}
	As $\la \to 0$,
	\begin{align}\label{expected:particle:number}
		\langle \cN\rangle_0= \tr \big((e^{\la h}-1)^{-1} \big)=
		\begin{cases}
			\frac{|\log\lambda|}{4\pi \la }+O(\la^{-1}), &d=2, \\
			\frac{\zeta(3/2)}{8\pi^{3/2}\la^{3/2}} + O(\la^{-1}) , & d=3.
		\end{cases}
	\end{align}
	Consequently, for all sufficiently small $\lambda>0$,
	\begin{align*}
		\la	\langle \cN\rangle_0	\asymp 	\begin{cases}
			|\log\lambda|, &d=2, \\
			\la^{-\frac12}, & d=3.
		\end{cases}
	\end{align*}
\end{lemma}
\noindent 
For a proof, see \cite[Lemma~B.1]{LNR21}.

We now compare the quantum and classical covariance eigenvalues.
The elementary inequality
$0\leq \frac{1}{x} -\frac{1}{e^x-1} \leq \frac12$ for $x>0$ gives
\begin{align}\label{ineq:elementary}
	0\leq \lambda_k^{-1}-	\frac{\lambda }{e^{\lambda \lambda_k}-1} = \lambda \Big( \frac{1}{	\lambda 	\lambda_k} - \frac{1}{e^{\lambda \lambda_k}-1}\Big) \leq \la \min \Big\{\frac12, \frac{1}{\la \la_k}  \Big\}\leq \min\Big\{  \frac{\lambda }{2}, \la_k^{-1}\Big\}.
\end{align}
For $N\geq1$, we also have the lattice-point bound
\begin{align}\label{weyl:bound}
	\#\{k \in \bbZ^d : |k |\leq N\} \lesssim 
	\begin{cases}
		N^2, &d=2
		\\ N^3 , & d=3
	\end{cases} \lesssim N^3.
\end{align} 
\begin{lemma}\label{eigenvalue:bound1}
	Let $d\in\{2,3\}$ and $\la>0$, and set $c_{\la, j} = \la (e^{\la \la_j}-1)^{-1}$. Then
	\begin{align*}
		\sum_{j\in \bbZ^d} \big|c_{\la,j } - \la_j^{-1}\big|^2 \lesssim \la^{\frac12} ,\qquad 
		\sup_{k\in \bbZ^d} \sum_{j\in \bbZ^d} (\la_j^{-1} -c_{\la,j}) \la_{j-k}^{-1} \lesssim \la^{\frac12}.
	\end{align*}
	\begin{proof}
		We begin with the first bound and assume $0<\la\leq1$.
		We split the sum into $|j|\leq\la^{-1/2}$ and $|j|>\la^{-1/2}$.
		Using \eqref{ineq:elementary} and the lattice-point bound
		\eqref{weyl:bound}, we have
		\begin{align}\label{lattice-to-continuum1}
			\sum_{j\in \bbZ^d} \big|c_{\la,j } - \la_j^{-1}\big|^2 & \leq  	\sum_{|j|\leq \la^{-1/2}}  \la^2+ \sum_{|j|>\la^{-1/2}} \la_j^{-2}
			\\ &\lesssim \la^2  \#\{j \in \bbZ^d : |j |\leq \la^{-1/2} \} +\int_{|x|>\la^{-1/2}} (1+|x|^2)^{-2} \dif x \nonumber
		 \lesssim \la^{\frac12}.
		\end{align}
		If $\lambda > 1$, we have $	\sum_{j\in \bbZ^d} |c_{\la,j } - \la_j^{-1} |^2  \lesssim 	\sum_{j\in \bbZ^d}  \la_j^{-2} \leq C \leq C\la^{\frac12}$.
		 	We turn to the second bound. Assume $0<\la\leq1$
		and split the sum into the same two regions. In the low-frequency
		sum, we further distinguish between $|j-k|\leq\la^{-1/2}$ and
		$|j-k|>\la^{-1/2}$. By
		\eqref{ineq:elementary}--\eqref{lattice-to-continuum1},
		\begin{align}\label{lattice-to-continuum2}
			&	\sum_{ |j| \leq \la^{-1/2}} (\la_j^{-1} -c_{\la,j}) \la_{j-k}^{-1}  \leq \la	 \sum_{|j|\leq \la^{-1/2} }  \la_{j-k}^{-1} = \la 
			\sum_{\substack{|j|\leq \la^{-1/2}  \\|j-k|\leq \la^{-1/2}}}\lambda_{j-k}^{-1}
			+\la 	\sum_{\substack{|j|\leq \la^{-1/2} \\|j-k|>\la^{-1/2} }}\lambda_{j-k}^{-1} 
			\\ &\quad \leq \la \sum_{|\ell|\leq \la^{-1/2}} \la_{\ell}^{-1} + C\la^2  \#\{j \in \bbZ^d : |j |\leq \la^{-1/2} \} 
			\lesssim \la^{\frac12} +  \la  \int_{|x|\leq \la^{-1/2}} (1+|x|^2)^{-1} \dif x
			\, \lesssim \la^{\frac12}. \nonumber 
		\end{align}
		In the high-frequency sum, we again distinguish between
		$|j-k|\leq\la^{-1/2}$ and $|j-k|>\la^{-1/2}$.
		We bound the first part as in \eqref{lattice-to-continuum2}.
		For the second part, \eqref{ineq:elementary}, the Cauchy--Schwarz
		inequality, and the tail estimate in \eqref{lattice-to-continuum1}
		give
		\begin{align*}
			&	\sum_{ |j| > \la^{-1/2}} (\la_j^{-1} -c_{\la,j}) \la_{j-k}^{-1}  = \sum_{\substack{ |j|>\la^{-1/2} \\ |j-k|\leq \la^{-1/2}}} (\la_j^{-1} -c_{\la,j}) \la_{j-k}^{-1}   + \sum_{\substack{ |j| > \la^{-1/2} \\ |j-k|> \la^{-1/2}}} (\la_j^{-1} -c_{\la,j}) \la_{j-k}^{-1}   
			\\ & \quad \leq C \la   \sum_{|j-k|\leq \la^{-1/2} }  \la_{j-k}^{-1}    +   \sum_{\substack{ |j| > \la^{-1/2} \\ |j-k|> \la^{-1/2}}} \la_j^{-1}   \la_{j-k}^{-1}  
			\lesssim \la^{\frac12} +  \Big(\sum_{ |j| > \la^{-1/2} } \la_j^{-2}  \Big)^{1/2}  \Big(\sum_{ |\ell| > \la^{-1/2} } \la_{\ell}^{-2}  \Big)^{1/2} \lesssim
			\la^{\frac12}.
		\end{align*}
		All implicit constants are independent of $k$.
		For $\la>1$, the Cauchy--Schwarz inequality gives $	\sum_j(\lambda_j^{-1}-c_{\lambda,j})\lambda_{j-k}^{-1}
		\leq (\sum_j\lambda_j^{-2})^{1/2} (\sum_j\lambda_{j-k}^{-2})^{1/2}
		\leq C\leq C\lambda^{1/2}$.
	\end{proof}

\end{lemma}

\renewcommand{\theequation}{B.\arabic{equation}}
\section{Quantitative estimates for the truncated free Gibbs state}\label{sec:appendix A}
\label{non-interacting case}
We now compare the renormalized quantum and classical cutoffs under the free states. We use the finite-dimensional estimate of \cite[Lemma~A.2]{LNZ26}. The quantum cutoff is centered at $\la\langle\cN_P\rangle_0$, whereas the classical cutoff is centered at
$\langle\|Pu\|_{L^2}^2\rangle_{\mu_0}$.
We first compare these centering constants.
\begin{lemma}\label{lemma:A1}
	There exists a constant $C>0$, independent of $\lambda$ and $N$, such that
	\begin{align}\label{bound:lambdaNP-PuL2}
		\Big| 	\tr_{\gF(\gH)} \big(  \lambda \cN_P \Gamma_{0} \big) 	 - 	\int \|Pu\|_{L^2}^2 \dif \mu_0(u) \Big|  \leq C \lambda N^3 .
	\end{align}
\end{lemma}
\begin{proof}
	Under the identification
	$\gF(\gH)\simeq \bigotimes_{k \in \bbZ^d}\gF(\mathbb Ce_k )$,
	the free Gibbs state has the product form $	\Gamma_0\simeq \bigotimes_{ k \in \bbZ^d }
	(1-e^{-\la \la_k})e^{-\la \la_k a_k^\dagger a_k}$.
	It follows that
	\begin{align}\label{NP:expectation}
		\tr_{\gF(\gH)} \Big(  \lambda \cN_P \Gamma_{0} \Big) 	 
		&=\sum_{ |k| \leq N}  \tr_{\gF(\gH)}  \Big( \lambda a^\dagger_ka_k \Gamma_{0}  \Big) 
		= \sum_{ |k| \leq N}\tr_{\gF(\mathbb{C} e_k )} \Big( \lambda a^\dagger_k a_k e^{-\la\la_ka^\dagger_ka_k} \Big)  (1-e^{- \lambda \lambda_k}) \nonumber 
		\\ & =  \sum_{ |k| \leq N}  \Big( \sum_{n=0}^\infty \lambda n e^{-\lambda \lambda_k n}\Big) (1-e^{-\lambda \lambda_k}) = \sum_{ |k| \leq N} \frac{\lambda }{e^{\lambda \lambda_k}-1} .
	\end{align}
	For the classical expectation, the Gaussian Fourier expansion gives
	\begin{align}\label{||Pu||:expectation}
		\int  \|Pu\|_{L^2}^2 \dif \mu_0(u) = \sum_{ |k| \leq N}\frac{\lambda_k }{\pi} \int_{\mathbb{C}} |\alpha_k|^2 e^{-\lambda_k |\alpha_k|^2 } \dif \alpha_k = \sum_{ |k| \leq N} \lambda_k^{-1}.
	\end{align}
	Combining \eqref{ineq:elementary}, \eqref{NP:expectation}, and \eqref{||Pu||:expectation}, we obtain
	\begin{align*}
		\Big| 	\tr_{\gF(\gH)} \big(  \lambda \cN_P \Gamma_{0} \big) 	 - 	\int \|Pu\|_{L^2}^2 \dif \mu_0(u) \Big| 
		\leq \sum_{ |k| \leq N}  \left|  \lambda_k^{-1}-	\frac{\lambda }{e^{\lambda \lambda_k}-1}  \right| 
		\leq \sum_{ |k| \leq N}  \lambda \leq C \lambda N^3,
	\end{align*}
	where the last inequality follows from the lattice-point bound
	\eqref{weyl:bound}. This proves the lemma.
\end{proof}
\noindent
The estimates \eqref{ineq:elementary} and \eqref{NP:expectation}
also give the following bound, which we use repeatedly in the main text:
\begin{align}\label{<||Pu||2>mu0}
	\lambda \langle \cN_P \rangle_0\leq 	\int \|Pu\|_{L^2}^2 \dif \mu_0(u) = \sum_{k\in \bbZ^d: |k| \leq N} \lambda_k^{-1} \lesssim  \begin{cases}
		\log (1+N^2), &d=2
		\\ N , & d=3
	\end{cases} \lesssim N.
\end{align}

We next prove convergence of the free cutoff normalization, following the coherent-state argument in \cite[Appendix A]{LNZ26}.
\begin{proposition}\label{lemma:non-interacting}
	Fix $\cK\in(0,\infty)$ and let $g$ satisfy
	Assumption~\ref{assum:cutoff}. Let $\Gamma_0$ be the free Gibbs
	state without a particle-number cutoff. Then, as $\lambda\to0$,
	\begin{align}\label{convergence:for:any:g}
		\tr_{\gF(\gH)} \big( \Gamma_{0} g ( \lambda \cN^c ) \big) \longrightarrow  \int  g(\normord{\|u\|_{L^2}^2}) \,\dif \mu_0(u) .
	\end{align}
	
\end{proposition}
\begin{proof}
	We first compare the renormalized quantum and classical cutoffs on
	$P\gH$. We then estimate the high-frequency fluctuations to
	remove the projection. Set $N=\lambda^{-1/8}$ and let $\Gamma_{0,P}$ be the free Gibbs state on $\gF(P\gH)$. We claim that
	\begin{align}\label{convergence:finite:cutoff}
		\bigg|		\tr_{\gF(P\gH)}\!\big(\Gamma_{0,P}g(\lambda\cN_P^c)\big)
		-\int g (\normord{\|Pu\|_{L^2}^2})\,\dif\mu_0(u)\bigg|
		\leq C \la^{1/4}.
	\end{align}
	To account for the quantum centering constant, define the translated test function $	\tilde{g}(s):=g (s-\lambda\langle\cN_P\rangle_0 )$.
	Translation preserves the $L^\infty$ norms of $g$ and $g'$.
	The constant in \cite[Lemma~A.2]{LNZ26} depends only on these norms. We therefore apply the same estimate to $\tilde g$ and get
	\begin{align*}
		&\bigg|	\tr_{\gF(P\gH)} \big(\Gamma_{0,P}	\tilde{g}(\la \cN_P)\big)	-
		\int	\tilde{g} (\|Pu\|_{L^2}^2)\,\dif\mu_0(u)	\bigg|	\nonumber
		\\ &\qquad\leq C_g\bigg[
		\Big(\la\sum_{ |k| \leq N}  \la_k^{-1}\Big)^{1/2}
		+\sum_{ |k| \leq N}  \la 	+\la \sum_{ |k| \leq N}  \la_k
		\bigg]	\leq C \big( \sqrt{\la N}+\la N^5 \big).
	\end{align*}
	The last inequality follows from \eqref{<||Pu||2>mu0}, the
	lattice-point bound \eqref{weyl:bound}, and
	$\sum_{|k|\leq N}\lambda_k\lesssim N^5$. Using Lemma~\ref{lemma:A1} and the fact that $g\in C^1_c(\R; \R_+)$, we get
	\begin{align*}
		&\bigg| \int g \big(\|Pu\|_{L^2}^2-\la \lan \cN_P\ran_0\big) \dif\mu_0(u)
		-\int g \big( \normord{\|Pu\|_{L^2}^2}\big) \dif\mu_0(u)\bigg|
	\leq 	\|g'\|_{L^\infty}	\big|\la \lan \cN_P\ran_0-\big\lan \|Pu\|_{L^2}^2\big\ran _{\mu_0}\big| 	\leq C \la N^3.
	\end{align*}
Since $\tilde{g} (\la \cN_P)=g(\la\cN_P^c)$, we combine the above two bounds to obtain
	\begin{align*}
\bigg|	\tr_{\gF(P\gH)}  \big(\Gamma_{0,P}g(\la \cN_P^c)\big)	-
		\int g \big(\normord{\|Pu\|_{L^2}^2}\big)   \dif\mu_0(u) \bigg|
		\leq C \big(\sqrt{\la N}+\la N^5\big).
	\end{align*}
	With $N=\lambda^{-1/8}$, the right-hand side is at most
	$C \lambda^{1/4}$ for all sufficiently small $\lambda$.
	This proves \eqref{convergence:finite:cutoff}. We next control the errors by the high-frequency fluctuations of the particle number and the Wick mass. On the quantum side, the mean-value formula, H\"older's inequality, and
	\eqref{bound:Gamma0:NQ-<NQ>} give
	\begin{align}\label{remove:cutoff:quantum}
		\Big|\tr_{\gF(P\gH)} & \big( g( \la \cN_P^c)    \Gamma_{0,P} \big)  -\tr_{\gF(\gH)}  \big(  g( \la \cN^c)\Gamma_{0} \big)\Big| 
		=   \Big| \tr_{\gF(\gH)}  \big( g( \la \cN_P^c)  \Gamma_{0} \big)  -\tr_{\gF(\gH)}  \big(  g( \la\cN^c)\Gamma_{0} \big)\Big|  
		\\ &\leq \|g'\|_{L^\infty}  \tr_{\gF(\gH)} \big( \Gamma_{0}  | \lambda \cN_Q - \la \lan \cN_Q \big\ran_0  | \big) 	\leq C      \Big[\la^2  \tr_{\gF(Q \gH)}  \big( \Gamma_{0,Q} | \cN_{Q}-\big \lan  \cN_Q \big\rangle_0  |^2 \big) \Big]^{\frac12 }  \leq C N^{-1/2}. \nonumber
	\end{align}
	On the classical side, we use the Lipschitz continuity of $g$,
	the Wick mass estimate \eqref{eq:classical-mass-wick-order}, and
	H\"older's inequality:
	\begin{align}\label{int:f(u)-f(Pu)}
		\bigg|  \int & g \left( \normord{\|u\|_{L^2}^2}\right) 
		\dif \mu_{0}(u)  - \int g\left( \normord{\|P_Nu\|_{L^2}^2} \right) 
		\dif \mu_{0}(u) \bigg|
		\\ &	\leq \|g'\|_{L^\infty} \int \big|  \normord{\|u\|_{L^2}^2} -  \normord{\|P_Nu\|_{L^2}^2}\big| \dif \mu_0(u)   \nonumber
		\leq CN^{-1/2}. 
	\end{align}
	Combining \eqref{convergence:finite:cutoff},
	\eqref{remove:cutoff:quantum}, and \eqref{int:f(u)-f(Pu)} with
	$N=\lambda^{-1/8}$ proves \eqref{convergence:for:any:g}.
\end{proof}
We also need the limiting cutoff normalization to be strictly positive:
\begin{align}\label{lower:bound:for:integral:g(Pu)}
	\int  g(\normord{\|u\|_{L^2}^2}) \,\dif \mu_0(u)>0.
\end{align}
Since $g$ is continuous, nonnegative, and not identically zero,
there are a bounded open interval $I\subset\R$ of positive length
and a constant $g_*>0$ such that $g(x)\geq g_*$ for every $x\in I$.
We decompose the Wick mass into low and high frequencies:
\begin{align*}
	\mathcal M =	\normord{\|u\|_{L^2}^2 }= \sum_{|j|\leq L} (|\alpha_j|^2 -\la_j^{-1}) + \sum_{|j| > L} (|\alpha_j|^2 -\la_j^{-1}) =: \mathcal M_L +\mathcal M_{>L}.
\end{align*}
Here the $\alpha_j$ are independent centered complex Gaussian
variables with variance $\la_j^{-1}$.
Set $c_L=\sum_{|j|\leq L}\la_j^{-1}\to\infty$ as $L\to \infty$.
Since the $|\alpha_j|^2$ are independent exponential variables,
the finite sum $	\mathcal M_L+c_L=\sum_{|j|\leq L}  |\alpha_j|^2 $
has strictly positive density on $(0,\infty)$. So $	\mathcal M_L$ has strictly positive density on $(-c_L,\infty)$. Let $I_0\Subset I$ be a closed interval with positive length and set $	\delta=\mathrm{dist} ( I_0 ,I^c) >0$.
Since $c_L\to\infty$, we can choose $L$ sufficiently large so that $	I_0 \subset (-c_L,\infty)$ and $ \int |\mathcal M_{>L}|^2 \dif \mu_0 = \sum_{|j| > L} \la_j^{-2} < \delta^2/ 2$. Using the positive density of the finite sum and Chebyshev's inequality, we obtain $	\mu_0(\mathcal M_L \in I_0)>0$ and
\begin{align*}
\mu_0 ( |\mathcal M_{>L}| <\delta) \geq 1- \delta^{-2 } \int |\mathcal M_{>L}|^2  \dif \mu_0 >\frac12.
\end{align*}
By the independence of $\mathcal M_L$ and $\mathcal M_{>L}$, we have	 
\begin{align*}
	\int g(\normord{\|u\|_{L^2}^2}) \,\dif \mu_0(u) & \geq g_*  \mu_0(\mathcal M \in I)  \geq  g_*  	 \mu_0(\mathcal M_L \in I_0, |\mathcal M_{>L}| <\delta)
	\\ &= g_* \mu_0(\mathcal M_L \in I_0)\mu_0( |\mathcal M_{>L}| <\delta) \geq \frac{g_*}{2}  \mu_0(\mathcal M_L \in I_0)>0.
\end{align*}
Since $\mathcal M_L$ has a density and is independent of
$\mathcal M_{>L}$, their sum $\mathcal M$ also has a density.
In particular, $\mu_0(|\mathcal M|=\cK)=0$.
Combining \eqref{lower:bound:for:integral:g(Pu)} with Proposition~\ref{lemma:non-interacting}, we deduce that, for a constant $C>0$ and all sufficiently small $\la>0$,
\begin{align}\label{lower:bound:for:tr(Gamma_0g(N))}
	\tr \big( \Gamma_{0} g ( \la \cN^c ) \big) \geq \frac12 	\int g(\normord{\|u\|_{L^2}^2}) \dif \mu_0(u)  \geq C.
\end{align}


\renewcommand{\theequation}{C.\arabic{equation}}
\section{Construction of focusing Hartree Gibbs measures in \texorpdfstring{$d=2,3$}{d=2,3}}\label{sec:appendix:B}

We construct the focusing Hartree Gibbs measure following
Bourgain \cite{Bou97} and Oh, Okamoto, and Tolomeo \cite{OOT24}.
We first prove convergence of the projected interaction in every
finite $L^q(\mu_0)$ and uniform integrability of the focusing
densities. These estimates give convergence of the truncated
densities and their normalizing constants.
Throughout, $d\in\{2,3\}$ and $\mu_0$ is the Gaussian measure with covariance $h^{-1}$, where $h=1-\Delta$.
We begin with a quantitative bound for the interaction.
The estimates on the high Fourier modes also control the
high-momentum localization errors in
Proposition~\ref{prop:high-momentum} and the Wick-mass fluctuations
in Appendix~\ref{sec:appendix A}.
For $N\geq 1$, let $P_N$ be the spectral projection in
\eqref{def:spectral:projec}, and set $u_N = P_Nu$.
We define the projected interaction by
\begin{align}\label{def:interaction:WN}
	\cW_N(u):=\frac12	\int_{\mathbb{T}^d} (w *\normord{|u_N|^2}) \, \normord{|u_N|^2} \, \dif x .
\end{align}
\begin{lemma}\label{lemma:quantitative:WN-W}
	Let $w$ satisfy Assumption~\ref{assum:on:w}.
	For every finite $q\geq 1$, the interaction $\cW_N$ in
	\eqref{def:interaction:WN} converges to a limit $\cW$ in
	$L^q(\mu_0)$ as $N\to \infty$. Moreover, for every $N\geq 1$,
	\begin{align*}
		\|\cW-\cW_N\|_{L^q(\mu_0)}
		\lesssim N^{-1/2}.
	\end{align*}
	The implicit constant may depend on $q$, $d$, and $w$, but is independent of $N$.
\end{lemma}
\begin{proof}
	We first show that for every $1\leq q<\infty$ and $M\geq N\geq1$,
	\begin{align}	\label{eq:classical-interaction-cauchy}
		\|\cW_M-\cW_N\|_{L^q(\mu_0)} \lesssim N^{-1/2}.
	\end{align}
 For $k\in\bbZ^d$, we define $	\rho_{k,N}	:=
 \lan u,P_Ne_kP_Nu\ran	- \int \lan u,P_Ne_kP_Nu\ran\,\dif\mu_0(u)$. Then
	\begin{align}	\label{eq:classical-interaction-difference}
		|\cW_M-\cW_N| \le \sum_{k\in\bbZ^d}
		\widehat w(k) \big||\rho_{k,M}|^2-|\rho_{k,N}|^2\big| \le
		\sum_{k\in\bbZ^d}	\widehat w(k)	|\rho_{k,M}-\rho_{k,N}|
		\big(|\rho_{k,M}|+|\rho_{k,N}|\big).
	\end{align}
	We first compute the second moments of the two factors on the right.
	Recall that, under $\mu_0$, the Fourier coefficients $\alpha_j$
	are independent centered complex Gaussian
	random variables with variance $\la_j^{-1}$. Expanding the quadratic form in the Fourier basis gives
	\begin{align*}
		\rho_{k,N}
		=
		\sum_{\substack{|j|\le N\\|j-k|\le N}}
		\big(
		\overline{\alpha}_j 	\alpha_{j-k}
		-\delta_{k=0}\la_j^{-1}
		\big).
	\end{align*}
	For $M\ge N$, the cutoff regions are nested, so
	\begin{align*}
		\rho_{k,M}-\rho_{k,N}
		=
		\sum_{\substack{
				|j|\le M,\ |j-k|\le M\\
				\max\{|j|,|j-k|\}>N
		}}
		\big(
		\overline{\alpha}_j \alpha_{j-k}
		-\delta_{k=0}\la_j^{-1}
		\big).
	\end{align*}
	For all $j,\ell,k\in\bbZ^d$, Wick's formula yields
	\begin{align*}
		\mathbb E_{\mu_0} \big[( \overline{\alpha}_j \alpha_{j-k}  -\delta_{k=0} \la_j^{-1}) (\overline{\alpha}_{\ell-k} \alpha_{\ell}-\delta_{k=0} \la_\ell^{-1})\big]  = \la_j^{-1} \la_{j-k}^{-1} \delta_{j=\ell} .
	\end{align*}
	Centering cancels the pairing within each quadratic factor.
	Only the cross-pairing remains, which gives the expression above.
	It follows that
	\begin{align}	\label{eq:classical-density-tail}
		&	\mathbb E_{\mu_0}
		|\rho_{k,M}-\rho_{k,N}|^2=
		\sum_{\substack{
				|j|\le M,\ |j-k|\le M\\
				\max\{|j|,|j-k|\}>N	}}
		\frac1{\la_j\la_{j-k}} \leq 
		\sum_{\substack{j\in\bbZ^d \\ \max\{|j| , |j+k|\} >N }}
		\frac{1}{\lambda_j\lambda_{j+k}}
		\\ & \leq \mathds 1_{\{|k|\leq N/2\}}\Big( \sum_{ j \in \bbZ^d :|j| >N }
		\frac{1}{\langle j\rangle^2 \langle j+k\rangle^2   }+ \sum_{ j \in \bbZ^d:|j+k| >N }
		\frac{1}{\langle j\rangle^2 \langle j+k\rangle^2   }\Big) +  \mathds 1_{\{|k|> N/2\}}  \sum_{j\in \bbZ^d}		  \frac{1}{\langle j\rangle^2 \langle j+k\rangle^2   }. \nonumber
	\end{align}
	If $|k|\leq N/2$, then on the set $ \{|j|\geq N\}$ we have $|j+k|\geq |j| - |k|\geq |j|/2 $, and hence $  \langle j+k\rangle \gtrsim  \langle j\rangle$. Therefore
	\begin{align*}
		\sum_{j \in \bbZ^d: |j| >N }
		\frac{1}{\langle j\rangle^2 \langle j+k\rangle^2   } \lesssim  \sum_{j \in \bbZ^d: |j| >N }
		\frac{1}{\langle j\rangle^4  }\lesssim
		\begin{cases}
			N^{-2}, & d=2
			\\ N^{-1}, &d=3 
		\end{cases} 
		\, \lesssim N^{-1}.
	\end{align*}
	We estimate the sum over $\{|j+k| >N \}$ in the same way,
	since $    \langle j\rangle \gtrsim \langle j+k\rangle $ there.
	Thus the first term on the right-hand side of
	\eqref{eq:classical-density-tail} is at most $CN^{-1}$.
	If $|k|\geq N/2$, Lemma~\ref{discrete:convolution} gives
	\begin{align*}
		\sum_{j\in\bbZ^d}\frac{1}{\langle j\rangle^2\langle j+k\rangle^2}
		\lesssim 
		\begin{cases}
			\frac{\log(2+|k|)}{\langle k\rangle^2} , & d=2\\
			\frac{1}{\langle k\rangle}, & d=3
		\end{cases} 
		\, \lesssim N^{-1}.
	\end{align*}
	Combining the two cases with \eqref{eq:classical-density-tail}, we obtain
	\begin{align}\label{eq:classical-density-tail1}
		\mathbb E_{\mu_0}
		|\rho_{k,M}-\rho_{k,N}|^2 \lesssim N^{-1}.
	\end{align}
	The same convolution estimate gives, uniformly in $N\geq1$ and $k\in\bbZ^d$,
	\begin{align}\label{eq:classical-density-moment}
		\mathbb E_{\mu_0}|\rho_{k,N}|^2=
		\sum_{\substack{|j|\le N\\|j-k|\le N}}
		\frac1{\la_j\la_{j-k}}\lesssim
		\sum_{j\in\bbZ^d}
		\frac1{\lan j\ran^2\lan j-k\ran^2}
		\lesssim \lan k\ran^{-1}.
	\end{align}
	Both $\rho_{k,N}$ and $\rho_{k,M}-\rho_{k,N}$ belong to the
	second homogeneous Wiener chaos. Gaussian hypercontractivity
	therefore extends \eqref{eq:classical-density-tail1} and
	\eqref{eq:classical-density-moment} to higher moments:
	\begin{align*}
		\|\rho_{k,M}-\rho_{k,N}\|_{L^{2q}(\mu_0)}
		\lesssim N^{-1/2},\qquad 
		\|\rho_{k,M}\|_{L^{2q}(\mu_0)}
		+	\|\rho_{k,N}\|_{L^{2q}(\mu_0)}
		\lesssim \lan k\ran^{-1/2}\lesssim 1,
	\end{align*}
	for every $1\le q<\infty$.
	Applying Minkowski's inequality to
	\eqref{eq:classical-interaction-difference}, followed by
	H\"older's inequality, we obtain
	\begin{align}
		\|\cW_M-\cW_N\|_{L^q(\mu_0)}
		&\le \sum_{k\in\bbZ^d}
		\widehat w(k)
		\|\rho_{k,M}-\rho_{k,N}\|_{L^{2q}(\mu_0)}
		\big(
		\|\rho_{k,M}\|_{L^{2q}(\mu_0)}
		+
		\|\rho_{k,N}\|_{L^{2q}(\mu_0)}
		\big)
		\nonumber\\
		&\lesssim 	N^{-1/2}
		\sum_{k\in\bbZ^d}
		\widehat w(k)\lesssim 	N^{-1/2}.
		\label{eq:classical-interaction-weighted}
	\end{align}
	Thus $(\cW_N)_{N\geq1}$ is Cauchy in every finite $L^q(\mu_0)$.
	Uniqueness of the limit in probability shows that these limits
	agree; we denote the common limit by $\cW$.
	Letting $M\to\infty$ in \eqref{eq:classical-interaction-cauchy}
	gives the claimed rate.
	Since $\widehat w\geq0$, each $\cW_N$ is nonnegative.
	Hence $\cW$ is finite and nonnegative almost surely.
	This completes the proof.
\end{proof}
The same argument at $k=0$ constructs the Wick-ordered mass and gives, for every finite $q\geq1$,
\begin{align}\label{eq:classical-mass-wick-order}
	\big\|\normord{\|P_Nu\|_{L^2}^2}-\normord{\|u\|_{L^2}^2}\big\|_{L^q(\mu_0)}\lesssim_q N^{-1/2}.
\end{align}
The Wick mass is defined by this $L^q(\mu_0)$ limit.

We next bound the exponential moments of the focusing interaction.
The cutoff estimate \eqref{uniform:cutoff:bound} suffices to construct
the measure. We prove a stronger estimate with a quadratic mass
penalty, which we also use in the lower-symbol comparison in
Section~\ref{sec:lower bound}.
For more general constructions and variational exponential
estimates, see \cite[Theorem~1.16 \& Remark~1.17]{OOT24}.
Here the Fourier coefficients of the potential are summable,
so we can prove the quadratic-penalty estimate directly.
\begin{proposition}\label{pro:uniform:exponential}
	Suppose that $d\in\{2,3\}$ and $w$ satisfies
	Assumption~\ref{assum:on:w}. Let $P=P_N$ be the spectral projection defined in \eqref{def:spectral:projec} and write $\cW_P=\cW_N$ for the interaction defined in \eqref{def:interaction:WN}.
	For any finite $q\geq 1$, there exists $A=A(q)>0$ such that
	\begin{align}\label{uniform:L2taming:bound}
		\sup_{N\geq 1} \int e^{q	\cW_P(u)-qA|  \normord{\|Pu\|_{L^2}^2}  |^2 } \dif \mu_0 (u)\leq C_q<\infty .
	\end{align}
\end{proposition}
\begin{proof}
	We first prove the classical version of the one-sided fluctuation
	bound in Proposition~\ref{tail:positive:channel4}.
	For a bounded one-body operator $B$, define its renormalized quadratic
	form in $u_N$ by
	\begin{align*}
		\rho_N(B)	=	 \langle u_N,Bu_N\rangle-\mathbb E_{\mu_0}\langle u_N,Bu_N\rangle .
	\end{align*}
	Suppose that $0\leq B\leq a$ for some
	$a>0$. The Gaussian determinant formula
	gives
	\begin{align*}
		\int e^{-\frac{\theta}{a}  \langle u_N,Bu_N\rangle} \dif \mu_0 & =  \frac{\mathrm{det} \mathbf \Lambda}{\mathrm{det}  \big(\mathbf \Lambda +\tfrac{\theta}{a} \mathbf B  \big)} = \frac{1}{\mathrm{det}  \big( \mathbf I +\tfrac{\theta}{a} \mathbf \Lambda^{-\frac12} \mathbf B  \mathbf \Lambda^{-\frac12} \big)}  , 
		\\ \int   \langle u_N,Bu_N\rangle\dif \mu_0  &=     \tr (\mathbf B \mathbf \Lambda^{-1}) ,
	\end{align*}
	where $\mathbf \Lambda= \operatorname{diag}\bigl(\lambda_j\bigr)$, $|j|\le N$ and $(\mathbf B )_{ij}=\lan e_i, B e_j \ran $, $|i|,|j| \leq N$. Let $\{\Lambda_\ell\}_{\ell =1 }^{\tr (P_N)} $ be the eigenvalues of $\mathbf \Lambda^{-\frac12} (\mathbf B/ a)  \mathbf \Lambda^{-\frac12}$, counted with multiplicity.
	The min--max principle then gives, uniformly in $N$,
	\begin{align*}
		\log \Big( \int e^{-\frac{\theta}{a}	\rho_N(B)} \dif \mu_0 \Big) &= \tfrac{\theta }{a}  \tr(\mathbf \Lambda^{-\frac12 } \mathbf B \mathbf \Lambda^{-\frac12 })- \log \mathrm{det}  \big( \mathbf I +\tfrac{\theta}{a} \mathbf \Lambda^{-\frac12} \mathbf B  \mathbf \Lambda^{-\frac12} \big)
		\\ & = \sum_{j} \big[ \theta   \Lambda_j- \log (1+ \theta \Lambda_j) \big]\leq  C \sum_{j }\min \Big\{\theta\Lambda_j,\theta^2 \Lambda_j^2\Big\} \leq C \sum_{j\in\bbZ^d}\min \Big\{\frac\theta{\lambda_j},\frac{\theta^2}{\lambda_j^2}\Big\} .
	\end{align*}
	Here we used $x-\log(1+x)\leq\min\{x,x^2/2\}$ for $x\geq0$.
	For $\theta >1$, we compare the lattice sums with integrals to obtain
	\begin{align}\label{lattice:sum}
		\sum_{j\in\bbZ^d}\min \Big\{\frac\theta{\lambda_j},\frac{\theta^2}{\lambda_j^2}\Big\}  & \leq \sum_{|j| \leq \sqrt{\theta}}  \frac\theta{\lambda_j} + \sum_{|j| \geq \sqrt{\theta}}  \frac{\theta^2}{\lambda_j^2} \lesssim \int_{|x| \leq \sqrt{\theta}}  \frac\theta{1+|x|^2}  \dif x + \int_{|x|> \sqrt{\theta}}  \frac{\theta^2}{(1+|x|^2)^2}  \dif x 
		\\ & \lesssim 
		\begin{cases}
			\displaystyle
			\theta \int_0^{\sqrt{\theta}}
			\frac{r^2}{1+r^2}\dif r
			+\theta^2 \int_{\sqrt{\theta}}^\infty
			\frac{r^2}{(1+r^2)^2}\dif r,
			& d=3	\\
			\displaystyle
			\theta \int_0^{\sqrt{\theta}}
			\frac{r}{1+r^2}\dif r
			+\theta^2 \int_{\sqrt{\theta}}^\infty
			\frac{r}{(1+r^2)^2}\dif r,	& d=2
		\end{cases} \, \lesssim \theta^{3/2}. \nonumber
	\end{align}
	For $0<\theta \leq 1$, the quadratic bound gives $	\sum_{j\in\bbZ^d}\min \Big\{\frac\theta{\lambda_j},\frac{\theta^2}{ \lambda_j^2}\Big\}   \lesssim \theta^2  	\sum_{j\in\bbZ^d} \frac{1}{(1+|j|^2)^2} \lesssim \theta^{3/2}$.
	Combining these bounds, we obtain a constant $C>0$ such that
	\begin{align*}
		\int e^{-\frac{\theta}{a}	\rho_N(B)} \dif \mu_0   \leq e^{C \theta^{3/2}},\qquad \theta>0.
	\end{align*}
	Optimizing exponential Markov's inequality as in the proof of
	Proposition~\ref{tail:positive:channel4} gives a lower-tail bound
	with cubic decay in the exponent. This bound controls the exponential
	moments of the squared negative part: for every finite $q>0$,
	\begin{align}\label{downward:fluctuation}
		\int e^{q|\rho_N(B)_-|^2}\dif\mu_0
		\leq C_{q,a}<\infty,
	\end{align}
	where $C_{q,a}$ is independent of $N$ and of the operator $B$
	satisfying $0\leq B\leq a$.
	We now prove \eqref{uniform:L2taming:bound}.
	Set $c_k(x)=\cos(2\pi k\cdot x)$ and
	$s_k(x)=\sin(2\pi k\cdot x)$.
	The scalar inequality $|a|\leq|m|+(m+a)_-+(m-a)_-$ gives
	\begin{align*}
		| \rho_N(c_k) | \leq |\rho_{0,N}| +\rho_N(1+c_k)_- + \rho_N(1-c_k)_- ,\quad  	| \rho_N(s_k) | \leq |\rho_{0,N}| +\rho_N(1+s_k)_- + \rho_N(1-s_k)_-.
	\end{align*}
	Since $\rho_N(e_k)=\rho_{k,N}$, the Cauchy--Schwarz
	inequality gives
	\begin{align*}
		|\rho_{k,N}|^2=	|\rho_{N}(c_k)|^2 + |\rho_{N}(s_k)|^2 \leq 6|\rho_{0,N}|^2 +  3\sum_{\epsilon\in\{\pm1\}} \big[ |\rho_N(1+\epsilon c_k)_-|^2 +  |\rho_N(1+\epsilon s_k)_-|^2  \big] .
	\end{align*}
The multiplication operators $1\pm c_k$ and $1\pm s_k$ lie between $0$ and $2$.
	H\"older's inequality and \eqref{downward:fluctuation} therefore
	give, for every finite $q>0$,
	\begin{align*}
		&	\sup_{N\geq1,\,k\in\bbZ^d}\int e^{q|\rho_{k,N}|^2-6q|\rho_{0,N}|^2 }\dif\mu_0
		\\ & \qquad \leq 	\sup_{N\geq1,\,k\in\bbZ^d} \prod_{\epsilon\in\{\pm1\}} \bigg[ \int e^{12 q |\rho_N(1+\epsilon c_k)_-|^2  } \dif \mu_0 \int e^{12 q |\rho_N(1+\epsilon s_k)_-|^2  } \dif \mu_0  \bigg]^{1/4} \leq C_q.
	\end{align*}
	Set $L_w=\sum_{k\in\bbZ^d}\widehat w(k)<\infty$.
	If $L_w=0$, the assertion is immediate.
	Otherwise, Jensen's inequality with weights $\widehat w(k)/L_w$ gives
	\begin{align*}
		\int e^{q\cW_N-3qL_w|\rho_{0,N}|^2}\dif\mu_0
		\leq\sum_{k\in\bbZ^d}\frac{\widehat w(k)}{L_w}\int e^{\frac{qL_w}{2} (|\rho_{k,N}|^2-6|\rho_{0,N}|^2 ) } \dif\mu_0 \leq C_{q,w}.
	\end{align*}
	Since $\rho_{0,N}=\normord{\|P_Nu\|_{L^2}^2}$,
	we obtain \eqref{uniform:L2taming:bound} by choosing $A=3L_w$
	or any larger positive value.
\end{proof}

From the elementary inequality
$\mathds1_{\{|x|\leq\cK\}}\leq e^{-qA|x|^2}e^{qA\cK^2}$ and \eqref{uniform:L2taming:bound}, it follows that
\begin{align}\label{uniform:cutoff:bound}
	\sup_{N\geq 1} \int \mathds 1_{\{ |\normord{\|Pu\|_{L^2}^2}|  \leq \cK\}}  e^{q\cW_P(u)} \dif \mu_0  \leq e^{qA\cK^2} \sup_{N\geq 1}  \int e^{q	\cW_P(u)-qA|  \normord{\|Pu\|_{L^2}^2}  |^2 }  \dif \mu_0 <\infty .
\end{align}
Taking any $q>1$ in \eqref{uniform:cutoff:bound} implies that the
cutoff focusing densities are uniformly integrable.
To complete the construction, we combine this bound with
Lemma~\ref{lemma:quantitative:WN-W}.
Let $g$ satisfy Assumption~\ref{assum:cutoff}.
Since $\cW_N$ and the Wick mass converge and $g$ is continuous,
$e^{\cW_N}g(\normord{\|P_Nu\|_{L^2}^2})$ converges in probability
to $e^{\cW}g(\normord{\|u\|_{L^2}^2})$.
For every finite $q \geq1$, \eqref{uniform:cutoff:bound} gives
\begin{align*}
	\sup_{N\geq1}\int e^{q\cW_N}\big|g(\normord{\|P_Nu\|_{L^2}^2})\big|^q \dif\mu_0<\infty. 
\end{align*}
For each finite $r\geq1$, take $q>r$ in this bound. Vitali's theorem then yields
\begin{align}\label{eq:unnormalized:focusing:Lp}
	\big\|e^{\cW_N}g(\normord{\|P_Nu\|_{L^2}^2})-e^{\cW}g(\normord{\|u\|_{L^2}^2})\big\|_{L^r(\mu_0)}\longrightarrow 0.
\end{align}
In particular, the normalizing integrals converge.
Their limit is strictly positive: $\cW\geq0$ almost surely, and
\eqref{lower:bound:for:integral:g(Pu)} gives
$\int g(\normord{\|u\|_{L^2}^2})\dif\mu_0>0$.
Thus, we define the focusing Hartree Gibbs measure by
\begin{align}\label{def:F:focusing:density}
	\dif\mu(u)=\mathscr Z^{-1} e^{\cW(u)}g(\normord{\|u\|_{L^2}^2})\dif\mu_0(u),\qquad 	0<\mathscr Z:=\int e^{\cW(u)}g(\normord{\|u\|_{L^2}^2})\dif\mu_0(u)<\infty.
\end{align}
The normalizing integrals of the truncated densities are positive
for all sufficiently large $N$. The normalized densities converge
in $L^1(\mu_0)$, so the corresponding measures converge in total
variation.

	\par\bigskip
	\noindent\textbf{Acknowledgments.}
	The author thanks Phan Th\`anh Nam and Rongchan Zhu 
	for their continuous support, stimulating discussions, and helpful comments on an earlier version of this paper.
This work was partially supported by the European Research Council
via the ERC Consolidator Grant RAMBAS (Project Nr.~101044249).
	The author also gratefully acknowledges financial support from
	the National Key R\&D Program of China 
	(No. 2022YFA1006300)
	and the NSFC (Nos.~12271030 and~12426205).
	\par\vspace{0.5em}
	\noindent\textbf{AI disclosure.}
After completing a first version of the manuscript, in which all mathematical arguments had been worked out by the author without AI assistance, the author used AI tools to polish the language, check the calculations, and search for relevant literature. During these checks, ChatGPT-6 Pro suggested using the entropy inequality \eqref{eq:entropy:observable} to simplify the proof of Proposition~\ref{prop:high-momentum}. The author then worked out the full proof based on this suggestion, obtaining the present estimate \eqref{control:high-momentum}. The estimate \eqref{eq:second:original} in an earlier version of Proposition~\ref{prop:high-momentum}, developed independently by the author, was already sufficient to establish all the conclusions of the main theorem under the same assumptions (see Remark~\ref{rmk:second:original} for details). The author takes full responsibility for the content of this paper.
	\par\vspace{0.5em}
		\noindent\textbf{Declarations.}
	Data sharing is not applicable to this article as no datasets were generated or analyzed during the current study.
	The author has no competing interests to declare that are relevant to the
	content of this article.
	
	\def\cprime{$'$} \def\ocirc#1{\ifmmode\setbox0=\hbox{$#1$}\dimen0=\ht0
		\advance\dimen0 by1pt\rlap{\hbox to\wd0{\hss\raise\dimen0
				\hbox{\hskip.2em$\scriptscriptstyle\circ$}\hss}}#1\else {\accent"17 #1}\fi}

\end{document}